\documentclass[11pt,a4paper]{article}
\usepackage[T1]{fontenc}
\usepackage{lmodern,amsmath,amssymb,amsthm}
\usepackage{booktabs,array,multirow}
\usepackage{tikz}
\usetikzlibrary{arrows.meta}
\usepackage[hmargin=27mm,vmargin=25mm]{geometry}
\usepackage[numbers,sort&compress]{natbib}
\usepackage[colorlinks=true,linkcolor=blue!55!black,citecolor=green!45!black,urlcolor=blue!55!black]{hyperref}
\usepackage[capitalise]{cleveref}

\newcommand{\hsep}{h_{\mathrm{sep}}}
\newcommand{\ket}[1]{\lvert#1\rangle}
\newcommand{\bra}[1]{\langle#1\rvert}
\newcommand{\mel}[3]{\bra{#1}#2\ket{#3}}
\DeclareMathOperator{\Tr}{Tr}
\DeclareMathOperator{\Sep}{Sep}
\DeclareMathOperator{\hdet}{hdet}
\DeclareMathOperator{\rank}{rank}
\newtheorem{theorem}{Theorem}
\newtheorem{lemma}{Lemma}[section]
\newtheorem{corollary}[lemma]{Corollary}
\newtheorem{proposition}[lemma]{Proposition}
\newtheorem{conjecture}[lemma]{Conjecture}
\crefname{conjecture}{Conjecture}{Conjectures}
\theoremstyle{definition}

\theoremstyle{remark}
\newtheorem*{remark}{Remark}
\usepackage{thmtools}

\newcommand{\pr}[1]{\ket{#1}\!\bra{#1}}
\newcommand{\EF}{E_{\mathrm F}}
\newcommand{\EC}{E_{\mathrm C}}
\newcommand{\ER}{E_{\mathrm R}}
\newcommand{\Fsep}{F_{\mathrm{sep}}}
\newcommand{\Hbin}{H_{\mathrm{bin}}}
\newcommand{\N}{\mathcal N}
\newcommand{\K}{\mathcal K_\beta}
\newcommand{\supp}{\operatorname{supp}}
\begin{document}
\title{Exact multiplicativity under conjugate pairing: $\mathsf{QMA}(k)$ parallel repetition, channel norms, and entanglement}
\author{%
  Naixu Guo\thanks{Centre for Quantum Technologies,
    National University of Singapore.
    \texttt{naixug@u.nus.edu}.}
  \and
  Penghui Yao\thanks{State Key Laboratory of Novel Software Technology,
    Nanjing University.
    \texttt{pyao@nju.edu.cn}.}
  \and
  Haigang Zhou\thanks{State Key Laboratory of Novel Software Technology,
    Nanjing University. \texttt{hgzhou2003@outlook.com}.}
}
\date{}
\maketitle

\begin{abstract}
When unentangled parties repeat a test or a sender reuses a channel, entangling inputs across copies breaks multiplicativity of acceptance probabilities and additivity of output entropies.
Pairing a channel or operator with its complex conjugate yields the strongest known violations, yet we prove that the separable support function $h_{\mathrm{sep}}$, the maximum separable expectation, is multiplicative across conjugate test pairs.
For multipartite tests, this gives weak multiplicativity of $h_{\mathrm{sep}}$ with sharp exponent $1/2$, optimal threshold repetition, and direct $\mathsf{QMA}(k)$ amplification without a product test.
Via integer output moments and interpolation, we settle Montanaro's question by establishing weak multiplicativity of maximum output Schatten $p$-norms and, equivalently, weak superadditivity of minimum output R\'enyi entropies for all $1<p\le\infty$.
On conjugate channel pairs $\mathcal{N} \otimes \overline{\mathcal{N}}$, minimum output R\'enyi entropy is additive at integers $p \ge 2$ and infinity, while at and near $p = 1$ we disprove Hastings' two-letter conjecture with unbounded two-copy violations.

Through complex interpolation, paired multiplicativity gives a lower bound on conditional entanglement of multipartite information (CEMI).
This resolves Lancien and Winter's conjecture for any number of parties, bounding CEMI below by $1/4$ of the squared trace distance to separable states and separating it from squashed entanglement on antisymmetric states by a factor linear in dimension.
Regularizing this bound gives an additive, strongly superadditive measure $B$, non-lockable on bipartite states, between CEMI and half the regularized relative entropy of entanglement.
Random real projectors show that half the binary relative entropy gives both the optimal repetition exponent and the exact minimum of these measures at fixed acceptance.
\end{abstract}

\clearpage
\pdfbookmark[1]{\contentsname}{toc}
{\small\tableofcontents}

\clearpage
\section{Introduction}

A central question in quantum information theory is how much can be gained by using several copies of a resource jointly.
When $k$ unentangled laboratories supply product inputs across repetitions of a joint test, or a sender feeds a channel with product inputs across uses, single-copy bounds extend directly, so the individual success probabilities multiply and minimum output entropies add.
Once each laboratory or transmitter may entangle its own registers across copies, cross-copy interference can break both rules~\cite{ZCH10,Hastings}.

In quantum communication, Shor~\cite{Shor} proved that additivity of the \emph{minimum output von Neumann entropy} $s_1$ is equivalent to three conjectures on the Holevo expression for classical capacity and entanglement of formation.
Amosov, Holevo and Werner~\cite{AHW00} conjectured multiplicativity of the \emph{maximum output Schatten $p$-norm} $\nu_p$, which would imply additivity of $s_1$ through $s_1(\N)=-\lim_{p\to 1+}\tfrac{p}{p-1}\log\nu_p(\N)$.
Another special case is the \emph{separable support function} $\hsep$, which is studied in the context of $\mathsf{QMA}(k)$~\cite{KMY09,HM}.
It can be expressed as $\hsep(VV^\dagger)=\nu_\infty(\N)$ for a Stinespring isometry $V$ of $\N$~\cite[Fact~1]{Mont}, so its exact multiplicativity would follow from that of $\nu_\infty$. However, Hayden and Winter~\cite{HW08} constructed counterexamples to multiplicativity of $\nu_p$ for every \mbox{$1<p\le\infty$}, with the case $p=\infty$ also yielding a violation for $\hsep$.
Shortly thereafter, Hastings~\cite{Hastings} showed that $s_1$ can be strictly subadditive, refuting all four conjectures linked by Shor~\cite{Shor}.

Despite these counterexamples, weaker forms of multiplicativity and additivity may still suffice for many of the same applications.
For instance, in parallel repetition, a constant-factor loss in the decay exponent increases the number of repetitions needed to achieve a given soundness error by only a constant factor.
Such exponential decay bounds for threshold repetition would also allow direct amplification of $\mathsf{QMA}(k)$ protocols. In this spirit, Montanaro~\cite{Mont} asked whether, for each Schatten order above one, entanglement across channel uses can reduce the decay exponent of the maximum output norm by at most a channel-independent factor.
A prominent early effort to establish dimension-free parallel repetition for $\hsep$ was made by Lancien and Winter~\cite{LW17}.
They found that, under their conjecture on dimension-free faithfulness of the \emph{conditional entanglement of multipartite information} (CEMI), they could prove dimension-free exponential decay of $\hsep(M^{\otimes n})$ for bipartite tests with $\hsep(M)<1$.

Surprisingly, in this work, we go in the reverse direction, starting from $\hsep$ to resolve this CEMI conjecture and establish weak multiplicativity and weak superadditivity for a range of quantities, including $\nu_p$ and the \emph{minimum output R\'enyi entropy} $s_p$ for every $1<p\le\infty$. Another astonishing thing is our main technique for \cref{thm:para_hsep}.
As in their earlier work~\cite{Winter07,Hayden07}, Hayden and Winter~\cite{HW08} used conjugate channel pairs $\N\otimes\overline\N$ to break $p$-norm multiplicativity, and Hastings~\cite{Hastings} used the same pairing to break additivity of $s_1$.
We find that $\hsep$ is \emph{exactly multiplicative} under tensor products of conjugate pairs $M_i\otimes\overline{M_i}$.
We use this identity to prove weak multiplicativity of $\hsep$ for the original tests $M_i$.

\subsection{Our main result}

Our central object is the \emph{separable support function} $\hsep$.
Let $\Sep$ denote the set of fully separable states across $k\ge2$ parties.
For a positive semidefinite operator $M\succeq0$, define~\cite{Mont,HM}
\begin{align}
 \hsep(M) &:=\max_{\sigma\in\Sep}\Tr(M\sigma)=\max_{\|x_1\|=\cdots=\|x_k\|=1}\mel{x_1\otimes\cdots\otimes x_k}{M}{x_1\otimes\cdots\otimes x_k}. \nonumber
\end{align}
Without the product constraint on the unit vector, the maximum expectation is the operator norm $\|M\|_\infty$, which is exactly multiplicative under tensor products.
With inputs restricted to separable states, $\hsep(M)$ sets a basic threshold across multipartite quantum information.
In entanglement detection, $\hsep(M)$ is the tight separable bound of an observable $M$~\cite{SV09}, and the maximum of $\Tr(M\rho)-\hsep(M)$ over effects $0\preceq M\preceq I$ equals half the trace-norm distance from a state $\rho$ to $\Sep$.
In quantum complexity, when $0\preceq M\preceq I$ is the acceptance operator of a $\mathsf{QMA}(k)$ verifier, $\hsep(M)$ is its maximum acceptance probability over $k$ unentangled provers~\cite{KMY09,HM}.

Under a tensor product $M=\bigotimes_i M_i$, registers are grouped by party, so the joint input stays separable across the $k$ parties while each party may entangle its own registers across the factors.
This intra-party entanglement obstructs copy-by-copy conditioning arguments~\cite{HM}.
When each party holds registers entangled across copies, contracting one copy with an entangled accepting effect can correlate the remaining copies across parties through entanglement swapping.
If an accepting effect $M$ is itself separable across the parties, contracting one copy preserves separability on the remaining copies and $\hsep$ is exactly multiplicative.
Harrow and Montanaro~\cite{HM} used this property after converting a $\mathsf{QMA}(k)$ verifier via their two-copy product test into a two-prover protocol with a separable accepting effect.
For unmodified tests, two copies of a bipartite projection already break multiplicativity~\cite{ZCH10}, and prior direct bounds on $\hsep(M^{\otimes n})$ for projections $M$ degraded with the rank or local dimension~\cite{LW17}.
Whether direct repetition of general multipartite tests admits a positive decay exponent independent of rank and dimension remained open.

Our main theorem resolves this question affirmatively with the optimal universal exponent $1/2$.

\begin{restatable}{theorem}{SeparableSupportTheorem}
\label{thm:para_hsep}
For any finite family of $k$-party effects $0\preceq M_i\preceq I$ of possibly different local dimensions,
\begin{align}
 \hsep\left(\bigotimes_i M_i\right) &\le \prod_i\hsep(M_i)^{1/2}. \nonumber
\end{align}
More generally, let $M=\bigotimes_i M_i$ with $M_i\succeq0$ and write $\overline M$ for the entrywise conjugate in fixed local bases.
Then
\begin{align}\label{eq:list}
 \hsep(M)^2
 &\le \hsep(M\otimes\overline M)
 =\prod_i\hsep(M_i\otimes\overline{M_i})
 \le\prod_i\hsep(M_i^2).
\end{align}
\end{restatable}

For effects, $M_i^2\preceq M_i$ gives $\hsep(M_i^2)\le\hsep(M_i)$ in equation~\eqref{eq:list} and yields the first inequality of the theorem.
The exponent $1/2$ is sharp already for two copies of the antisymmetric projector $P_-$ on $\mathbb C^d\otimes\mathbb C^d$.
Orthogonal local vectors attain $\hsep(P_-)=1/2$, whereas two parties that each prepare a maximally entangled state across their own two registers form a separable state passing $P_-^{\otimes2}$ with probability $\tfrac12(1-1/d)$~\cite{ZCH10,Mont}.
As $d\to\infty$, two tests pass at nearly the single-copy rate, ruling out any universal exponent above $1/2$.

The proof of \cref{thm:para_hsep}, given in \cref{sec:overview}, turns on \emph{conjugate pairing}.
With $\beta(M):=\sqrt{\hsep(M\otimes\overline M)}$, the middle equality in equation~\eqref{eq:list} states that $\beta$ is \emph{exactly multiplicative} across arbitrary tensor products,
\begin{align}
 \beta\left(\bigotimes_i M_i\right) &= \prod_i\beta(M_i), \nonumber
\end{align}
while $\hsep(M)\le\beta(M)\le\sqrt{\hsep(M^2)}$ controls $\hsep$ up to a square root.
On positive semidefinite operators, $\beta$ is the least nonnegative conjugation-invariant multiplicative majorant of $\hsep$ (\cref{cor:regularized-test}).

\subsection{Applications of the weak multiplicativity of \texorpdfstring{$\hsep$}{hsep}}

Prior work connected $\hsep$ to tensor optimization and multiprover verification as well as channel output norms~\cite{Jung08,HM,Mont,LW17}, and \cref{sec:moments,sec:cemi} establish new reductions to integer output moments and entropic correlation measures.
The power inequality in \cref{thm:para_hsep} governs repeated tests and moment bounds, while exact multiplicativity of $\beta$ in equation~\eqref{eq:list} makes $\log\beta$ additive for logarithmic entanglement tests, together resolving several longstanding open problems across the three areas below.

\paragraph{Tensor inequalities}
\begin{itemize}
\item The \emph{injective norm} $\varepsilon(T)$ is the maximum absolute overlap of $T$ with a unit product vector~\cite{HM} and equals the largest singular value on matrices.
Exact multiplicativity has been known to fail for order $k\ge3$ since Werner and Holevo~\cite{WH02}, and no dimension-free weak-multiplicativity exponent was known on tensors of unit Frobenius norm.
For tensors of the same order and unit Frobenius norm, \cref{cor:tensor} establishes the sharp exponent $1/2$ through the multiplicative majorant norm $\gamma(T)=\sqrt{\varepsilon(T\otimes\overline T)}$.

\item The \emph{geometric entanglement} $G(\psi)=-2\log\varepsilon(\psi)$ quantifies how closely a product state can approximate the pure state $\psi$~\cite{WG03}.
Strict subadditivity of $G$ for $k\ge3$~\cite{WH02,ZCH10} left open whether regularization can collapse $G^\infty(\psi)$ arbitrarily below $G(\psi)$ as local dimensions grow.
\Cref{cor:geom} rules out such collapse with weak superadditivity at the optimal factor $1/2$ and the sharp universal bound $G^\infty(\psi)\ge\tfrac12 G(\psi)$.

\item The \emph{determinant tensor} $D_d$ represents the determinant as a multilinear form on the columns of a $d\times d$ matrix.
\Cref{cor:det-powers} extends the two-copy formula of Zhu, Chen and Hayashi~\cite{ZCH10} to every even tensor power of $D_d$ and general antisymmetric projectors, showing via $D_d/\sqrt{d!}$ as $d\to\infty$ that both preceding bounds are sharp.
Combined with \cref{cor:antisymmetric_multi} on normalized antisymmetric projectors $\alpha_{d,k}$ for $2\le k\le d$, where $G(\rho)=-\log\hsep(\rho)$ extends geometric entanglement to mixed states, this resolves Open Problem~4 of~\cite{ZCH10} by determining $G^\infty$ together with the regularized relative entropy of entanglement $\ER^\infty$ and logarithmic global robustness $R_L^\infty$ on this family.

\item \emph{Cayley's first hyperdeterminant}~\cite{Dobes26} generalizes the determinant to even-order tensors.
For $d\times d$ matrices, Hadamard's inequality~\cite{Hadamard1893} implies $|\det A|\le d^{-d/2}\|A\|_{\mathrm F}^d$, and \cref{cor:cayley} gives the sharp analogue in every even order.
\end{itemize}

\paragraph{Complexity theory}
\begin{itemize}
\item \emph{Threshold repetition} asks how likely a separable input is to pass at least $nx$ of $n$ tests of mean separable value $s<x$.
\Cref{cor:tail} proves the universal upper bound $e^{-nD_{\mathrm{bin}}(x\Vert s)/2}$, which is at most $e^{-n(x-s)^2}$ by Pinsker's inequality and has the exact optimal exponent (\cref{thm:unified-opt}).
Setting $x=1$ settles Montanaro's question~\cite{Mont} on dimension-free exponential decay of $\hsep(M^{\otimes n})$ whenever $\hsep(M)<1$.
For general $s<x\le1$, our bound removes the rank and dimension dependence as well as the CEMI hypothesis of Lancien and Winter~\cite{LW17} and improves their conditional $(x-s)^3$ scaling to $(x-s)^2$.

\item \emph{Direct $\mathsf{QMA}(k)$ amplification} asks whether repeating an unmodified $k$-prover verifier in parallel amplifies soundness exponentially without the Harrow--Montanaro product test~\cite{KMY09,HM,Mont,LW17}.
For completeness $a$ and soundness $s<a$, \cref{cor:qma} resolves this problem for every $k\ge2$ by showing that $n$ parallel runs at acceptance threshold $(a+s)/2$ reduce both errors below $e^{-n(a-s)^2/4}$.
For a constant gap and target error $e^{-t}$ with $t\ge1$, direct repetition increases the total proof length by a factor of $\Theta(t)$, improving upon the quadratic overhead of the Harrow--Montanaro product-test construction~\cite{HM} under imperfect completeness.
This linear dependence on $t$ is optimal for $\mathsf{QMA}(2)$ in the unitary-oracle model.
For protocols with two $m$-qubit proofs, \cref{prop:qma2-proof-length} gives a matching worst-case lower bound of $\Omega(mt)$ total proof qubits for any amplifier that uses $2^{o(m)}$ queries and achieves completeness at least $2/3$ and soundness at most $e^{-t}$ for $1\le t\le 2^{o(m)}$.
\end{itemize}

\paragraph{Quantum information theory}
\begin{itemize}
\item The \emph{maximum output norm} $\nu_p(\N)=\max_\rho\|\N(\rho)\|_p$ measures the highest Schatten $p$-norm attainable at a channel output.
\Cref{thm:moments} settles Montanaro's weak multiplicativity question~\cite{Mont} for every $1<p\le\infty$ across products of arbitrary channels.
At every integer $p\ge2$ and at $p=\infty$, our exponent $1/2$ matches the Hayden--Winter upper bound~\cite{HW08}, and two copies of a single channel already rule out any larger universal exponent (\cref{prop:opt-channel}).

\item The \emph{minimum output R\'enyi entropy} $s_p$ is a positive multiple of $-\log\nu_p$ for $1<p\le\infty$, so \cref{thm:moments} yields weak superadditivity of $s_p$ with optimal factor $1/2$ at integers $p\ge2$ and at $p=\infty$, and \cref{cor:entropy} gives $s_1^\infty(\N)\ge s_\infty^\infty(\N)\ge\tfrac12 s_\infty(\N)$.
On conjugate channel pairs $\Lambda=\N\otimes\overline\N$, \cref{cor:entropy} proves exact additivity $s_p(\Lambda^{\otimes n})=n\,s_p(\Lambda)$ at every integer $p\ge2$ and at $p=\infty$.
Near $p=1$ this additivity fails, and \cref{cor:two-letter} disproves Hastings' two-letter conjecture~\cite{Hastings,FN18} via Wang's construction~\cite{WangDelay} with arbitrarily large two-copy violations for $s_p$ across a fixed interval $1\le p\le1+\delta$ and for Holevo information on the corresponding Weyl-extended pairs.

\item In \emph{entanglement dilution}, \cref{cor:roof} proves weak superadditivity of the conditional R\'enyi entanglement of formation $E_{\mathrm F,p}^{\mathrm c}$~\cite{SBW15} for $1<p<\infty$ across products of bipartite states.
At $p=2$, \cref{cor:dilution} extends single-letter strong-converse LOCC dilution bounds beyond Gaussian states~\cite{GA26} to arbitrary finite-dimensional bipartite products, showing exponential fidelity decay at rates below $\tfrac12\sum_i E_{\mathrm F,2}^{\mathrm c}(\rho_i)$ nats and bounding entanglement cost $\EC(\bigotimes_i\rho_i)$ from below by the same sum.

\item \emph{Conditional entanglement of multipartite information} (CEMI) $E_I$~\cite{YHW08} equals half the infimum over finite-dimensional extensions of the loss of total correlation~\cite{Wat60,Wilde15CEMI} when $k$ parties discard their systems and keep only local extension registers.
\Cref{thm:cemi_faithfulness} proves the Lancien--Winter conjecture~\cite{LW17} for every $k\ge2$ with the sharp dimension-free bound $E_I(\rho)\ge\tfrac14\min_{\sigma\in\Sep}\|\rho-\sigma\|_1^2$, removing the dimension dependence and fourth-root scaling of~\cite{Wilde15CEMI}.
Evaluating $E_I(\alpha_{d,k})$ exactly (\cref{cor:antisymmetric_multi}) also resolves whether $E_I$ strictly exceeds squashed entanglement $E_{\mathrm{sq}}$~\cite{CW04,BT24} by establishing the sharp linear growth $E_I(\alpha_{d,2})/E_{\mathrm{sq}}(\alpha_{d,2})\sim\tfrac{\log 2}{4}d$ (\cref{cor:antisymmetric}), tightening the $\Omega(d/\log d)$ bound of~\cite{QHG26}.
\end{itemize}

\subsection{An additive entanglement measure}

Combining \cref{thm:para_hsep} with complex interpolation in \cref{sec:cemi} yields the logarithmic test bound
\begin{align}
 E_I(\rho) &\ge L_\beta(\rho):=\sup_{M\succ0}\bigl\{\Tr(\rho\log M)-\log\beta(M)\bigr\}. \nonumber
\end{align}
Regularizing $L_\beta$ produces an additive entanglement measure $B(\rho):=\lim_{n\to\infty}\frac1n L_\beta(\rho^{\otimes n})$ that is non-lockable on bipartite states (\cref{sec:ent}).
Existing additive and strongly superadditive measures such as squashed entanglement $E_{\mathrm{sq}}$~\cite{CW04} and $E_I$ can be locked by a single local qubit~\cite{Lock05,CW05Lock,YHW07}, whereas the regularized relative entropy of entanglement $\ER^\infty$~\cite{HHHO09,CSW12} is faithful and non-lockable yet fails additivity on products of distinct states~\cite{SLR26}.
Write $\Fsep(\rho):=\max_{\sigma\in\Sep}\|\sqrt\rho\sqrt\sigma\|_1^2$ for the maximum squared fidelity to $\Sep$, which itself obeys $\Fsep(\bigotimes_i\rho_i)\le\prod_i\Fsep(\rho_i)^{1/2}$.
For any $k$-party state $\Omega$ with marginals $\rho_i$ on disjoint groups of registers, the exact multiplicativity of $\beta$ and convex duality yield the following relations (\cref{thm:joint}).
\begin{align}
 \begin{gathered}
  B(\Omega) \ge \sum_i B(\rho_i) = B\left(\bigotimes_i\rho_i\right), \\
  \tfrac12\max\bigl\{\ER^\infty(\rho),-\log\Fsep(\rho)\bigr\} \le B(\rho) \le \min\bigl\{E_I(\rho),\ER^\infty(\rho)\bigr\}.
 \end{gathered} \nonumber
\end{align}
Consequently, $\ER^\infty(\Omega)\ge\tfrac12\sum_i\ER^\infty(\rho_i)$, with factor $1/2$ sharp in both $\ER^\infty$ comparisons.

On bipartite states, $B$ is an asymptotically continuous, convex, non-lockable LOCC monotone that characterizes the exact Stein hypothesis-testing exponent against tests of exponentially decaying $\beta$.
At key rates above $B(\rho)$, the fidelity of any LOCC secret-key distillation protocol~\cite{HHHO05,HHHO09} decays exponentially in the copy number uniformly in the shield dimensions, giving $K_{\mathrm D}^{\mathrm{LOCC}}(\rho)\le B(\rho)$ (\cref{sec:distill}).
Under bipartite channels $\Lambda$ for which $\Lambda\otimes\overline\Lambda$ preserves separability, $B(\rho)$ equals the optimal Bell and private-state distillation rate without invoking the generalized quantum Stein lemma.
\Cref{tab:entanglement-measures} contrasts $B$ with entanglement cost $\EC$~\cite{HHT}, $\ER^\infty$, $E_{\mathrm{sq}}$, and $E_I$, while three-party antisymmetric states $\alpha_{d,3}$ show that $B$ violates additive monogamy.
Appendix~\ref{app:ratios} determines nearly all extremal pairwise ratios once the single-copy relative entropy of entanglement $\ER$ is adjoined (\cref{tab:ratios}), including two-qubit amplitude-damping states with $\ER^\infty/\ER\to0$ that motivate \cref{conj:single-copy-ree}.

\begin{table}[!ht]
\centering
\small
\caption{Properties of bipartite entanglement measures.}
\label{tab:entanglement-measures}
\smallskip
\newcommand{\Eyes}{\(\checkmark\)}
\newcommand{\Eno}{\(\times\)}
\crefname{theorem}{Thm.}{Thms.}
\crefname{corollary}{Cor.}{Cors.}
\setlength{\tabcolsep}{2pt}
\renewcommand{\arraystretch}{1.17}
\begin{tabular*}{\linewidth}{@{\extracolsep{\fill}}l*{5}{l}@{}}
\toprule
Property & $\EC$ & $\ER^\infty$ & $E_{\mathrm{sq}}$ & $E_I$
 & \textbf{\boldmath$B$ (this work)}\\
\midrule
Dimension-free faithfulness
 & \Eyes~\cref{cor:joint} & \Eyes~\cref{thm:unified-opt}
 & \Eno~\cite{CSW12} & \Eyes~\cref{thm:cemi_faithfulness}, \cite{Yang26}
 & \Eyes~\cref{thm:unified-opt}\\
Non-lockability
 & \Eno~\cite{Lock05} & \Eyes~\cite{Lock05}
 & \Eno~\cite{CW05Lock} & \Eno~\cite{YHW07}
 & \Eyes~\cref{cor:B-nonlocking}\\
Full additivity
 & \Eno~\cite{WangCost26} & \Eno~\cite{SLR26}
 & \Eyes~\cite{CW04} & \Eyes~\cite{YHW08}
 & \Eyes~\cref{thm:joint}\\
Strong superadditivity
 & \Eno~\cite{WangCost26} & \Eno~\cite{SLR26}
 & \Eyes~\cite{CW04} & \Eyes~\cite{YHW08}
 & \Eyes~\cref{thm:joint}\\
Additive monogamy
 & \Eno~\cite{KW04} & \Eno~\cite{Lancien16}
 & \Eyes~\cite{KW04} & \Eno~\cite{QHG26}
 & \Eno~\cref{cor:B-monogamy}\\
\bottomrule
\end{tabular*}
\par\smallskip
\begin{minipage}{\linewidth}
\footnotesize
The first row uses the full trace norm. By \cref{cor:joint,thm:unified-opt},
$\EC(\rho)\ge\ER^\infty(\rho)\ge\tfrac14\operatorname{dist}_1(\rho,\Sep)^2$.
For each of $\EC$ and $\ER^\infty$, strict subadditivity on a product
state also rules out strong superadditivity.
\end{minipage}
\end{table}

\subsection{Unified sharpness}\label{sec:intro-sharpness}

Across \cref{sec:weak,sec:cemi,sec:ent}, half the binary relative entropy $\tfrac12 D_{\mathrm{bin}}(x\Vert s)$ governs both threshold repetition at acceptance fraction $x>s$ and the entanglement lower bounds on $Q\in\{L_\beta,B,E_I,\ER^\infty\}$ for states accepted with probability $x$ by an effect $M$ of separable value $s$.
Both bounds arise from applying equation~\eqref{eq:list} to the tilted operator $A_t=I+(e^t-1)M$ for $t\ge0$, which gives $\log\beta(A_t)\le\tfrac12\log(1-s+se^{2t})$.
On $n$ repetitions with separable input, that estimate bounds the moment generating function $n^{-1}\log\mathbb E e^{tN}\le\log\beta(A_t)$.
For a state with $\Tr(M\rho)=x$, concavity of the logarithm gives $\log A_t\succeq tM$ and hence $L_\beta(\rho)\ge tx-\log\beta(A_t)$, so optimizing over $t$ yields $\tfrac12 D_{\mathrm{bin}}(x\Vert s)$ in both settings.

In \cref{sec:optimality}, we prove that this common curve is sharp at every $0<s<x\le1$.
We adapt the random-subspace construction of Hayden and Winter~\cite{HW08} to the real setting studied by Fukuda and Nechita~\cite{FN18}.
For each $s$, a single family of Haar-random real projectors $P_d$ on $\mathbb C^d\otimes\mathbb C^d$ of relative rank $q_d=\Tr(P_d)/d^2\to s$ suffices for all $x>s$.
Every unit vector of Schmidt rank at most $\lfloor d^{1/4}\rfloor$ has squared overlap at most $s$ with $P_d$, whereas two copies $P_d^{\otimes2}$ accept the product of local maximally entangled states with probability $q_d$.
This construction establishes $\tfrac12 D_{\mathrm{bin}}(x\Vert s)$ simultaneously as the exact asymptotic repetition exponent and as the optimal lower bound on all four entanglement functionals (\cref{thm:unified-opt}).
Minimizing over $s$ determines the exact trace-norm faithfulness curve at every distance $0<\delta<2$, while the Stinespring channels of $P_d$ show that no universal weak-multiplicativity exponent in \cref{thm:moments} exceeds $1/2$ for any $1<p\le\infty$.

\subsection{Related work}

\paragraph{Separable support and parallel repetition.}
The optimization defining $\hsep$ appears in Gurvits' 2003 proof that
deciding bipartite separability is NP-hard~\cite{Gurvits03}.
Sperling and Vogel~\cite[Eq.~(5) and Thm.~1]{SV09} denoted the optimum
by $f_{AB}(M)$ and showed that every entangled bipartite state $\rho$
satisfies $\Tr(M\rho)>f_{AB}(M)$ for some $M\succeq0$.

Kobayashi, Matsumoto and Yamakami~\cite{KMY09} introduced
$\mathsf{QMA}(k)$ and showed that efficient error reduction for
$\mathsf{QMA}(2)$ would allow two provers to simulate many.
Harrow and Montanaro~\cite[Thm.~9 and Lemma~10]{HM} formulated
parallel repetition in terms of $\hsep$ and proved
$\mathsf{QMA}(k)=\mathsf{QMA}(2)$ using a verifier with a separable
accepting effect.
Whereas Marriott and Watrous~\cite{MW05} amplified single-prover $\mathsf{QMA}$ without enlarging the witness, recent unitary and classical oracle separations between $\mathsf{QMA}(2)$ and $\mathsf{QMA}$~\cite{BGH26,GMT26} rule out relativizing simulations that avoid large witnesses.

For general tests, Montanaro~\cite{Mont} asked whether
$\hsep(M^{\otimes n})$ decays exponentially whenever $\hsep(M)<1$.
For the antisymmetric projector in local dimension three, Zhu, Chen
and Hayashi~\cite[Eq.~(66)]{ZCH10} found
$\hsep(P_-^{\otimes2})=1/3>1/4=\hsep(P_-)^2$, attaining their bound
$\hsep(M\otimes\overline M)\ge\Tr(M^2)/D$ for $M\succeq0$ in
dimension $D$~\cite[corrected Prop.~23]{ZCH11}.
Despite this two-copy violation, Christandl, Schuch and
Winter~\cite{CSW12} proved exponential decay for $P_-$ in every
dimension. Montanaro~\cite[Thm.~3]{Mont} established such decay with
high probability for Haar-random projectors in suitable dimensions.

For any nonzero bipartite projector $M$ of rank $R$ and value $s$,
Lancien and Winter~\cite[Thms.~3.3--3.4 and~4.8]{LW17} proved
$\hsep(M^{\otimes n})\le(1-(1-s)^2/(5R))^n$ and derived rank-
or dimension-dependent tail bounds. Assuming their CEMI faithfulness
conjecture, they also derived dimension-free bounds~\cite[Remarks~4.7
and~4.9]{LW17}. In particular, for a bipartite test of value $s$ and
$s<x\le1$, they bounded the probability that a separable input passes
at least $nx$ of $n$ parallel repetitions by $e^{-\Omega(n(x-s)^3)}$.
They noted that this bound would allow error reduction in
$\mathsf{QMA}(2)$ by repeating the original verifier.

\paragraph{Tensor norms, geometric entanglement and hyperdeterminants.}
Wei and Goldbart~\cite[before Eq.~(74)]{WG03} proposed the logarithmic
form of geometric entanglement to study additivity. Jung et al.~\cite[Thm.~1, Eq.~(8)]{Jung08}
showed that any marginal $\rho$ obtained by tracing out one party of
$\psi$ satisfies $\hsep(\rho)=\varepsilon(\psi)^2$. Harrow and
Montanaro~\cite[Sec.~4.2]{HM} gave the reverse reduction from bipartite
operators to three-party tensors.

The determinant tensor illustrates the failure of multiplicativity.
Hadamard's inequality~\cite[Sec.~4, p.~242]{Hadamard1893} gives
$\varepsilon(D_d)=1$, yet Werner and Holevo~\cite[p.~4353]{WH02}
found $\varepsilon(D_3^{\otimes2})>1$. Zhu, Chen and Hayashi~\cite[Thm.~17,
Prop.~21 and open problem~4]{ZCH10} proved strict subadditivity of
$G$ for antisymmetric states of three or more parties. For normalized
antisymmetric projectors $\alpha_{d,k}$ they computed $G$, $\ER$ and
the logarithmic global robustness $R_L$ for one and two copies and
asked for their regularized values. Tensor powers of $D_d$ also
arise in the contraction formula for Cayley's first hyperdeterminant
due to Dobes~\cite{Dobes26} (see also~\cite{DJ}).

\paragraph{Maximum output norms, minimum output R\'enyi entropies and entanglement \mbox{dilution.}}
Werner and Holevo~\cite{WH02} disproved the multiplicativity conjecture
of Amosov, Holevo and Werner~\cite[Eqs.~(8)--(9) in the Russian original]{AHW00}
for $p>4.79$. Winter~\cite{Winter07} extended the range to $p>2$,
and Hayden~\cite{Hayden07} covered $1<p<2$. For every fixed $p>1$,
Hayden and Winter~\cite[Thm.~3.4]{HW08} used random Stinespring
subspaces to construct channels $\N_d$ satisfying
$s_p(\N_d\otimes\overline{\N_d})/(2s_p(\N_d))\to1/2$ as $d\to\infty$.
This rules out any larger universal weak multiplicativity exponent
for $\nu_p$.

Hastings~\cite{Hastings} conjectured that entangling inputs across
conjugate pairs cannot further reduce $s_1$ per pair.
For a random conjugate pair, Collins and Nechita~\cite{CN10} studied
the output spectrum for a Bell input. Collins, Fukuda and
Nechita~\cite{CFN12} compared the output entropies for a wider
class of inputs.
For repeated pairs, Fukuda and Nechita~\cite[Thm.~5.2]{FN14}
proved asymptotic optimality of products of Bell states within a
restricted class of input sequences.
They later studied tensor powers of a single random orthogonal
channel~\cite{FN18}, exploiting the identity $\overline{\N}=\N$.
For general channels, Wang~\cite{WangDelay} showed that additivity of
$s_1$ can first fail at an arbitrarily high tensor power.

Seshadreesan, Berta and Wilde~\cite[Def.~11 and Prop.~12]{SBW15}
expressed $E_{\mathrm F,p}^{\mathrm c}$ in terms of the $p$-norms
of marginals in pure-state decompositions. Gao and
Adesso~\cite[Eqs.~(S52)--(S53)]{GA26} used these norms to bound
the fidelity of one-shot dilution. For finite-energy Gaussian
states, they proved additivity of $E_{\mathrm F,p}^{\mathrm c}$ and
determined the exact decay exponent below the entanglement cost.

\paragraph{CEMI faithfulness and squashed entanglement.}
Yang, Horodecki and Wang~\cite{YHW08} showed that $E_I$ vanishes on
fully separable states. For two parties, the converse follows from
$E_I\ge E_{\mathrm{sq}}$~\cite[Eq.~(101)]{BT24} and faithfulness of
squashed entanglement~\cite{CW04,BCY11}. For arbitrary $k$,
Wilde~\cite[Prop.~5.1]{Wilde15CEMI} combined Fawzi--Renner
recovery~\cite[Thm.~5.1]{FR15} with a finite de~Finetti bound to obtain
$\operatorname{dist}_1(\rho,\Sep)\le C_{d_1,\ldots,d_k}E_I(\rho)^{1/4}$.
Lancien and Winter~\cite[Eq.~(14)]{LW17} conjectured a dimension-free
bound of order $\sqrt{E_I(\rho)}$ for two parties.

Berta and Tomamichel~\cite[Thm.~9, Props.~10 and~13]{BT24} adapted
the variational argument of Berta, Fawzi and Tomamichel~\cite[Lemma~1]{BFT}
to restricted measurements. Using local rotated Petz maps~\cite{Wilde15Recovery},
they proved $E_I\ge\tfrac12 E_{\mathrm{SEP}}^\infty$ and
$E_I\ge\tfrac12 P_{\mathrm{PPT}}^\infty$ for two and three parties.
Both the measurement effects and the comparison states must be separable
in the first bound and have positive partial transpose (PPT) in the second.

A separate question was whether $E_I$ can strictly exceed
$E_{\mathrm{sq}}$~\cite[after Eq.~(101)]{BT24}. For $\alpha_{d,2}$,
Christandl, Schuch and Winter~\cite[Lemma~6]{CSW12} proved
$E_{\mathrm{sq}}=O(1/d)$. Wilde~\cite[Thm.~6.1]{Wilde26} showed that their
upper bound is tight for even $d$. Qiu, Han and Gu~\cite[Thm.~3 and
Cor.~2]{QHG26} obtained $E_I/E_{\mathrm{sq}}=\Omega(d/\log d)$ on
this family and disproved additive monogamy of $E_I$.

\paragraph{Additivity, locking and entanglement distillation.}
Regularizing $\ER\le\EF$~\cite{VP98} gives
$\ER^\infty\le\EF^\infty=\EC$~\cite[Thm.~1]{HHT}.
Discarding one local qubit of a flower state can reduce $\EC$,
$E_{\mathrm{sq}}$ and $E_I$ by an arbitrarily large
amount~\cite{Lock05,CW05Lock,YHW07}. The loss for $\ER$ and hence
$\ER^\infty$ is bounded~\cite{Lock05}.
Sen, Lami and Rubboli~\cite{SLR26} disproved additivity of $\ER^\infty$
using cubic Weyl states. Wang~\cite{WangCost26} disproved additivity
of $\EC$ and exhibited states with unbounded cost but bounded mutual
information.

Horodecki et al.~\cite{HHHO05,HHHO09} proved
$K_{\mathrm D}^{\mathrm{LOCC}}\le\ER^\infty$.
Wilde, Tomamichel and Berta~\cite{WTB} used privacy tests to bound
key distillation. For a key of dimension $K$, any separable state
passes such a test with probability at most $1/K$.
The generalized quantum Stein lemma of Hayashi and
Yamasaki~\cite{HY25} and Lami~\cite{Lami25} identifies
$\ER^\infty(\rho)$ as the optimal type-II error exponent for testing
$\rho^{\otimes n}$ against separable alternatives. It also gives
the distillation rate under asymptotically separability-preserving
operations.

\paragraph{Concurrent work.}
Nilsson~\cite{Nilsson26} independently proved multiplicativity of $\beta$ for any number of parties, obtained exact formulas for even powers of real tests, and derived the threshold bound $e^{-nD_{\mathrm{bin}}(x\Vert s)/2}$ for repeated identical tests.
He also determined the optimal threshold exponent in fixed dimensions over bipartite tests of separable value at most $1/2$ and established weak multiplicativity of $\nu_\infty$ for tensor powers of a single channel.

Building on the bipartite tensor-power case of Nilsson's theorem, Yang~\cite{Yang26} proved dimension-free faithfulness of bipartite CEMI with the optimal constant $1/4$ in nats via a weighted Hilbert--Schmidt inequality and a multi-copy pinching argument.
He also evaluated $E_I$ on $\alpha_{d,2}$ and an interval of Werner states, obtained the asymptotic ratio in \cref{cor:antisymmetric}, and bounded threshold probabilities in terms of the CEMI of the input.

\subsection{Organisation}

\Cref{sec:overview} proves \cref{thm:para_hsep} and derives the resulting bounds on regularized $\hsep$.
\Cref{sec:weak} obtains the consequences for tensor norms, threshold repetition and $\mathsf{QMA}(k)$ amplification, and channel output moments (\cref{thm:moments}).
\Cref{sec:cemi} combines conjugate pairing with complex interpolation to prove dimension-free faithfulness of CEMI (\cref{thm:cemi_faithfulness}).
\Cref{sec:ent} regularizes these logarithmic paired tests to construct the additive entanglement measure $B$, establish non-lockability on bipartite states, and bound secret-key distillation (\cref{thm:joint}).
\Cref{sec:optimality} uses random real projectors to prove optimality of the binary-entropy bounds and upper-bound universal channel exponents (\cref{thm:unified-opt}), and \cref{sec:open} poses two open conjectures.
\Cref{app:cemi} proves the strip-boundary estimate \cref{lem:quarter} used in \cref{sec:cemi}, \cref{app:hastings} disproves Hastings' two-letter conjecture, and \cref{app:ratios} compares six entanglement measures (\cref{tab:ratios}).

\subsection{Notation}\label{sec:notation}

All Hilbert spaces are finite-dimensional, and $\log$ denotes the natural logarithm.
Tensor factors of repeated multipartite systems are grouped by party.
A \emph{state} is a positive semidefinite operator of trace one, an \emph{effect} satisfies $0\preceq M\preceq I$, and a \emph{channel} is a completely positive trace-preserving map.
For a vector $x$ and an operator $X$, we write $\|x\|$ for the Euclidean norm, $\|X\|_p=(\Tr|X|^p)^{1/p}$ for the Schatten $p$-norm with $1\le p<\infty$, and $\|X\|_\infty$ for the operator norm.
The Frobenius norm $\|T\|_{\mathrm F}$ is the Euclidean norm of the tensor entries and coincides with the Hilbert--Schmidt norm $\|T\|_2$ on matrices.
Entrywise conjugation $\overline X$ and $\overline\Phi(Z)=\overline{\Phi(\overline Z)}$ are taken in fixed local orthonormal bases.
We write $\ket{\phi_d}=d^{-1/2}\sum_{j=1}^d\ket{jj}$ for the canonical maximally entangled state and $\Phi_d^+=\pr{\phi_d}$ for its projector.
We denote Shannon entropy by $H(p)$, von Neumann entropy by $S(\rho)=-\Tr(\rho\log\rho)$, and squared fidelity by $F(\rho,\sigma)=\|\sqrt\rho\sqrt\sigma\|_1^2$.
For a state $\rho$ and $\tau\succeq0$, quantum relative entropy is $D(\rho\Vert\tau)=\Tr[\rho(\log\rho-\log\tau)]$ when $\supp\rho\subseteq\supp\tau$ and $D(\rho\Vert\tau)=+\infty$ otherwise.

\section{Proof of the main theorem}\label{sec:overview}

The antisymmetric projector shows that two copies of a test can benefit substantially from entanglement across copies within each party.
Once a $k$-party operator $M\succeq0$ is paired with its entrywise conjugate into a block $K_M:=M\otimes\overline M$ with original and conjugate registers grouped at each party, correlations between different paired blocks yield no further advantage.

A Cauchy--Schwarz inequality on left and right singular bases reduces tensor products of distinct paired blocks to powers $K_M^{\otimes m}$ of a single block.
The main difficulty is that $K_M^{\otimes m}$ is invariant under simultaneous permutations of the $m$ blocks across all parties, yet need not be invariant under independent block permutations at each party.
Averaging a product input over simultaneous permutations can introduce correlations across parties, whereas averaging independently at each party can lower the expectation on $K_M^{\otimes m}$.
We instead exploit several conjugate splittings of $K_M^{\otimes m}$ together with a positive definite reference functional to select one pure product optimizer fixed at every party by conjugate-linear reflections that generate all block swaps.
Local permutation symmetry still allows non-product states inside each party's symmetric subspace, yet Haar averaging bounds any symmetric local state by a polynomial multiple of an integral over tensor-power states, and tensor powering removes that polynomial factor.

\subsection{Polar reconstruction and Cauchy--Schwarz}\label{sec:reconstruction}

To compare a mixed pair $P\otimes\overline Q$ with the self-pairings $K_P$ and $K_Q$, we keep the singular values of each party's two-register input while using either its left or its right singular basis on both sides.
The two resulting product inputs supply the diagonal terms of a Cauchy--Schwarz inequality.

Let $P\succeq0$ act on $A_1\otimes\cdots\otimes A_k$ and $Q\succeq0$ act on $B_1\otimes\cdots\otimes B_k$, where $A_\ell$ and $B_\ell$ may have different dimensions.
In $P\otimes\overline Q$, party $\ell$ holds $A_\ell\otimes B_\ell$, whereas in $K_P$ and $K_Q$ it holds $A_\ell\otimes A'_\ell$ and $B_\ell\otimes B'_\ell$ for copies $A'_\ell$ and $B'_\ell$ of $A_\ell$ and $B_\ell$.
Write $\operatorname{vec}(Y):=\sum_{a,b}Y_{ab}\ket a\otimes\ket b$ in the fixed orthonormal bases.
Given unit vectors $\ket{x_\ell}=\operatorname{vec}(X_\ell)$ on $A_\ell\otimes B_\ell$ for $1\le\ell\le k$, so $\|X_\ell\|_2=\|x_\ell\|=1$, set $\ket{\mathbf x}=\bigotimes_{\ell=1}^k\ket{x_\ell}$ and form the positive semidefinite matrices
\begin{align}
 X_{\ell,L} &:=\sqrt{X_\ell X_\ell^\dagger}, &
 X_{\ell,R} &:=\sqrt{X_\ell^\dagger X_\ell}, \nonumber
\end{align}
on $A_\ell$ and $B_\ell$.
Their vectorizations $\ket{x_{\ell,L}}:=\operatorname{vec}(X_{\ell,L})$ on $A_\ell\otimes A'_\ell$ and $\ket{x_{\ell,R}}:=\operatorname{vec}(X_{\ell,R})$ on $B_\ell\otimes B'_\ell$ have unit norm and assemble into the \emph{left} and \emph{right reconstructions} $\ket{\mathbf x_L}:=\bigotimes_{\ell=1}^k\ket{x_{\ell,L}}$ and $\ket{\mathbf x_R}:=\bigotimes_{\ell=1}^k\ket{x_{\ell,R}}$ of $\ket{\mathbf x}$.

\begin{lemma}\label{lem:reconstruction_bound}
Let $P,Q\succeq0$ act on $k$ parties, possibly with different local dimensions.
For every product input $\ket{\mathbf x}=\bigotimes_{\ell=1}^k\ket{x_\ell}$ with $\|x_\ell\|=1$, let $p$ be the expectation of $P\otimes\overline Q$ on $\ket{\mathbf x}$, and let $p_L$ and $p_R$ be the expectations of $K_P$ and $K_Q$ on $\ket{\mathbf x_L}$ and $\ket{\mathbf x_R}$, respectively.
Then
\begin{align}
 p^2 &\le p_Lp_R, &
 \hsep(P\otimes\overline Q)^2 &\le\hsep(K_P)\,\hsep(K_Q). \nonumber
\end{align}
\end{lemma}

\begin{proof}
Regrouping the first registers of all parties together and the second registers together identifies $\ket{\mathbf x}$ with $\operatorname{vec}(X)$ for $X=\bigotimes_{\ell=1}^k X_\ell$.
Because $Q$ is Hermitian, $\overline{Q_{bb'}}=Q_{b'b}$ and expanding in the fixed product bases gives $p=\Tr(PXQX^\dagger)$.
Take a compact singular value decomposition $X_\ell=U_\ell\Sigma_\ell V_\ell^\dagger$ with $\Sigma_\ell\succ0$ at each party, and set $Y=\bigotimes_{\ell=1}^k U_\ell\Sigma_\ell^{1/2}$ and $Z=\bigotimes_{\ell=1}^k V_\ell\Sigma_\ell^{1/2}$.
Then $X=YZ^\dagger$, while $YY^\dagger=\bigotimes_{\ell=1}^k X_{\ell,L}$ and $ZZ^\dagger=\bigotimes_{\ell=1}^k X_{\ell,R}$ are the regrouped matrices of $\ket{\mathbf x_L}$ and $\ket{\mathbf x_R}$.
Applying the same trace identity to $(P,P,YY^\dagger)$ and $(Q,Q,ZZ^\dagger)$ gives $p_L=\Tr[(Y^\dagger PY)^2]$ and $p_R=\Tr[(Z^\dagger QZ)^2]$.
By the Hilbert--Schmidt Cauchy--Schwarz inequality on the Hermitian operators $Y^\dagger PY$ and $Z^\dagger QZ$,
\begin{align}\label{eq:acceptance_square}
 p^2
 &= \bigl|\Tr\bigl[(Y^\dagger PY)(Z^\dagger QZ)\bigr]\bigr|^2
 \le \Tr\bigl[(Y^\dagger PY)^2\bigr]\,\Tr\bigl[(Z^\dagger QZ)^2\bigr]
 = p_Lp_R.
\end{align}
Since $\ket{\mathbf x_L}$ and $\ket{\mathbf x_R}$ are unit product vectors, $p_L\le\hsep(K_P)$ and $p_R\le\hsep(K_Q)$, and maximizing over $\ket{\mathbf x}$ proves the second inequality.
\end{proof}

When $P=Q$ and $\ket{\mathbf x}$ attains $\hsep(K_P)$, the chain $p^2\le p_Lp_R\le p^2$ forces $p_L=p_R=p$, so both reconstructions remain optimal.

\subsection{Crossed reflections and a symmetric optimizer}\label{sec:reflections}

\begin{lemma}\label{lem:symmetric_optimizer}
For every $M\succeq0$ on $A_1\otimes\cdots\otimes A_k$ and integer $m\ge1$, $\hsep(K_M^{\otimes m})$ is attained by a unit product input $\bigotimes_{\ell=1}^k\ket{x_\ell}$ with $\ket{x_\ell}\in\operatorname{Sym}^m(A_\ell\otimes A'_\ell)$ for every $\ell$, where $A'_\ell$ is a copy of $A_\ell$.
\end{lemma}

To prove \cref{lem:symmetric_optimizer}, write $K=K_M$ and $\mathcal A_\ell=A_\ell\otimes A'_\ell$, and fix $m\ge2$.
For a tuple $\mathbf x=(x_1,\ldots,x_k)$ of unit vectors $x_\ell\in\mathcal A_\ell^{\otimes m}$, set $\ket{\mathbf x}=\bigotimes_{\ell=1}^k\ket{x_\ell}$, and let $\mathcal O$ denote the compact set of tuples attaining $\hsep(K^{\otimes m})$.
Although $K^{\otimes m}$ is invariant under permuting the $m$ blocks simultaneously across all parties, averaging a product state over simultaneous permutations can destroy product structure, whereas permuting blocks at a single party need not preserve $K^{\otimes m}$.

We instead exploit multiple conjugate splittings of $K^{\otimes m}$, indexed by
\begin{align}
 \mathcal I_m &:=\{0\}\cup\{(i,j):1\le i<j\le m\}, \nonumber
\end{align}
where we abbreviate $(i,j)\in\mathcal I_m$ as $ij$.
Label party $\ell$'s two registers in block $t\in\{1,\ldots,m\}$ by $(t,t')$, so that the registers $t$ across the $k$ parties carry the $t$th copy of $M$ and the registers $t'$ carry the $t$th copy of $\overline M$.
Grouping $(1,\ldots,m)$ against $(1',\ldots,m')$ at every party presents $K^{\otimes m}$ as the self-pairing $H_0\otimes\overline{H_0}$ with $H_0=M^{\otimes m}$.
For $1\le i<j\le m$, swapping registers $i'$ and $j'$ and then exchanging $j$ with $i'$ across all $k$ parties sends $(i,j,i',j')$ to $(i,i',j',j)$, placing $(i,i')$ on the left and $(j',j)$ on the right at positions $i$ and $j$.
Because $(M,\overline M)$ on $(i,i')$ is entrywise conjugate to $(\overline M,M)$ on $(j',j)$, every label $\nu\in\mathcal I_m$ identifies $K^{\otimes m}$ after register permutation with $H_\nu\otimes\overline{H_\nu}$, where
\begin{align}\label{eq:H_nu_splitting}
 H_\nu &:=
 \begin{cases}
  M^{\otimes m}, & \nu=0,\\
  M^{\otimes(j-1)}\otimes\overline M\otimes M^{\otimes(m-j)}, & \nu=ij.
 \end{cases}
\end{align}

Fix a party $\ell$ and suppress its index until \cref{lem:reconstruction}, writing $A=A_\ell$, $d=\dim A$, $\mathcal A=A\otimes A'$, and $x=x_\ell$.
For $1\le i<j\le m$, let $S_{ij}$ swap blocks $i$ and $j$ of $\mathcal A^{\otimes m}$, let $\pi_{ij}$ swap positions $i$ and $j$ of a multi-index in $\{1,\ldots,d\}^m$, and let $\tau_{ij}\ket{\alpha}=\ket{\pi_{ij}\alpha}$ swap factors $i$ and $j$ of $A^{\otimes m}$.
In the register order $(1,\ldots,m,1',\ldots,m')$, define the conjugate-linear reflections $F_0$ and $F_{ij}$ on $\mathcal A^{\otimes m}$ for $z\in\mathbb C$ by
\begin{align}
 F_0\bigl(z\ket{\alpha}\otimes\ket{\beta}\bigr) &=\bar z\ket{\beta}\otimes\ket{\alpha}, &
 F_{ij}\bigl(z\ket{\alpha}\otimes\ket{\beta}\bigr) &=\bar z\ket{\pi_{ij}\beta}\otimes\ket{\pi_{ij}\alpha}. \nonumber
\end{align}
Each map is a conjugate-linear involution exchanging the two halves of the splitting $\nu$, and in their composition the two conjugations cancel to generate every block swap,
\begin{align}
 F_{ij}F_0\bigl(z\ket{\alpha}\otimes\ket{\beta}\bigr)
 &=F_{ij}\bigl(\bar z\ket{\beta}\otimes\ket{\alpha}\bigr)
 =z\ket{\pi_{ij}\alpha}\otimes\ket{\pi_{ij}\beta}
 =S_{ij}\bigl(z\ket{\alpha}\otimes\ket{\beta}\bigr). \nonumber
\end{align}
Writing $F_\nu^{(\ell)}$ for $F_\nu$ acting on $\mathcal A_\ell^{\otimes m}$, proving \cref{lem:symmetric_optimizer} reduces to finding a \emph{single} tuple $\mathbf x\in\mathcal O$ such that
\begin{align}\label{eq:common_reflections}
 F_\nu^{(\ell)}\ket{x_\ell} &=\ket{x_\ell} &
 (1\le\ell\le k,\quad \nu\in\mathcal I_m).
\end{align}

To express reflection invariance through matrices, associate to each $\nu\in\mathcal I_m$ the linear matricization $\mathcal R_\nu$ from $\mathcal A^{\otimes m}$ to $d^m\times d^m$ matrices given on registers $(i,j,i',j')$ by \cref{fig:mat_F0,fig:mat_Fij}, while every other block $(t,t')$ contributes $\ket{\alpha_t}\bra{\beta_t}$.
For $\nu=0$, the matrix $X:=\mathcal R_0(\ket{x})$ has entries $\ket{x}=\sum_{\alpha,\beta}X_{\alpha\beta}\ket{\alpha}_{1\cdots m}\otimes\ket{\beta}_{1'\cdots m'}$.
For $\nu=ij$, placing $(i,i')$ in row positions $(i,j)$ and $(j',j)$ in column positions $(i,j)$ gives
\begin{align}
 X_0 &:=\mathcal R_0(\ket{x})=X, &
 X_{ij} &:=\mathcal R_{ij}(\ket{x})=(X\tau_{ij})^{T_j}, \nonumber
\end{align}
where $T_j$ denotes transposition on factor $j$.

\begingroup
\definecolor{ketred}{HTML}{BE2938}
\definecolor{brablue}{HTML}{175FAF}
\newcommand{\registerpairs}[3]{%
  \begin{tikzpicture}[
    baseline={([yshift=-.55ex]current bounding box.center)},
    every node/.style={inner sep=0pt,outer sep=0pt,text height=.8em,text depth=.3em},
    line width=.42pt,>={Latex[length=3.6pt,width=2.8pt]},
    pair/.style={<->,shorten <=1.8pt,shorten >=1.8pt},
    half/.style={->,shorten >=1.8pt}]
    \foreach \pos/\reg/\topval/\botval/\col in
      {0/1/{\alpha_1}/{\beta_1}/black,1.56/i/a/c/#1,
       3.52/j/b/d/#2,5.08/m/{\alpha_m}/{\beta_m}/black} {
      \node (u\reg) at (\pos,1.32) {$\textcolor{\col}{\ket{\topval}}_{\reg}$};
      \node (v\reg) at (\pos,0) {$\textcolor{\col}{\ket{\botval}}_{\reg'}$};
    }
    \foreach \pos in {.78,2.54,4.30} {
      \node at (\pos,1.32) {$\cdots$};
      \node at (\pos,0) {$\cdots$};
    }
    \draw[pair] (u1) -- (v1);
    \draw[pair] (um) -- (vm);
    #3
  \end{tikzpicture}%
}
\begin{figure}[!ht]
  \centering
  \makebox[.45\linewidth][r]{$\displaystyle
    \mathcal R_0\colon\quad \ket{abcd}\longmapsto
      \ket{a}\bra{c}\otimes\ket{b}\bra{d}=\ket{ab}\bra{cd}
  $}\qquad
  \registerpairs{black}{black}{
    \draw[pair] (ui) -- (vi);
    \draw[pair] (uj) -- (vj);
  }
  \caption{Uncrossed matricization $\mathcal R_0(\ket{x})=X_0$ on registers $(i,j,i',j')$, pairing $(i,i')$ and $(j,j')$.}
  \label{fig:mat_F0}
  \medskip
  \makebox[.45\linewidth][r]{$\displaystyle
    \mathcal R_{ij}\colon\quad
      \ket{\textcolor{ketred}{a}\textcolor{brablue}{b}%
           \textcolor{ketred}{c}\textcolor{brablue}{d}}\longmapsto
      \textcolor{ketred}{\ket{a}}\textcolor{brablue}{\bra{d}}\otimes
      \textcolor{ketred}{\ket{c}}\textcolor{brablue}{\bra{b}}
      =\textcolor{ketred}{\ket{ac}}\textcolor{brablue}{\bra{db}}
  $}\qquad
  \registerpairs{ketred}{brablue}{
    \path (ui) -- coordinate (mid) (vj);
    \draw[half,ketred] (mid) -- (ui);
    \draw[half,brablue] (mid) -- (vj);
    \draw[white,line width=2pt,shorten <=2pt,shorten >=2pt] (vi) -- (uj);
    \draw[half,ketred] (mid) -- (vi);
    \draw[half,brablue] (mid) -- (uj);
  }
  \caption{Crossed matricization $\mathcal R_{ij}(\ket{x})=X_{ij}=(X\tau_{ij})^{T_j}$ on registers $(i,j,i',j')$, pairing row registers $(i,i')$ in red against column registers $(j',j)$ in blue.}
  \label{fig:mat_Fij}
\end{figure}
\endgroup

\begin{lemma}\label{lem:reflection_adjoint}
For every $\ket{x}\in\mathcal A^{\otimes m}$ and every $\nu\in\mathcal I_m$, the matricization $X_\nu=\mathcal R_\nu(\ket{x})$ satisfies $\mathcal R_\nu(F_\nu\ket{x})=X_\nu^\dagger$, so $F_\nu\ket{x}=\ket{x}$ holds if and only if $X_\nu=X_\nu^\dagger$.
\end{lemma}

\begin{proof}
In both splittings of \cref{fig:mat_F0,fig:mat_Fij}, $F_\nu$ exchanges each row register with its paired column register and conjugates the amplitudes, which takes $\mathcal R_\nu(\ket{x})$ to its Hermitian adjoint $X_\nu^\dagger$.
\end{proof}

\paragraph{Left and right reconstruction.}
We now restore the party index $\ell\in\{1,\ldots,k\}$ and write $X_\ell:=\mathcal R_0(\ket{x_\ell})$ and $X_{\ell,\nu}:=\mathcal R_\nu(\ket{x_\ell})$ for a tuple $\mathbf x=(x_1,\ldots,x_k)$ and $\nu\in\mathcal I_m$.
Setting $X_{\ell,\nu,L}:=\sqrt{X_{\ell,\nu}X_{\ell,\nu}^\dagger}$ and $X_{\ell,\nu,R}:=\sqrt{X_{\ell,\nu}^\dagger X_{\ell,\nu}}$, define unit vectors $\ket{x_{\ell,\nu,L}}:=\mathcal R_\nu^{-1}(X_{\ell,\nu,L})$ and $\ket{x_{\ell,\nu,R}}:=\mathcal R_\nu^{-1}(X_{\ell,\nu,R})$ and assemble the tuples
\begin{align}
 \mathbf x_{\nu,L} &:=(x_{1,\nu,L},\ldots,x_{k,\nu,L}), &
 \mathbf x_{\nu,R} &:=(x_{1,\nu,R},\ldots,x_{k,\nu,R}). \nonumber
\end{align}

\begin{lemma}\label{lem:reconstruction}
For every $\nu\in\mathcal I_m$, $\mathbf x\in\mathcal O$ implies $\mathbf x_{\nu,L},\mathbf x_{\nu,R}\in\mathcal O$.
\end{lemma}

\begin{proof}
Fix $\mathbf x\in\mathcal O$ and $\nu\in\mathcal I_m$.
Permuting the input and operator registers according to splitting $\nu$ at every party identifies $K^{\otimes m}$ with $H_\nu\otimes\overline{H_\nu}$ from equation~\eqref{eq:H_nu_splitting}, under which $\mathbf x_{\nu,L}$ and $\mathbf x_{\nu,R}$ are the left and right reconstructions of $\mathbf x$.
Applying \cref{lem:reconstruction_bound} with $P=Q=H_\nu$ gives $p^2\le p_Lp_R\le p^2$ for $p=\hsep(K^{\otimes m})$ and the expectations $p_L,p_R$ of $K^{\otimes m}$ on $\mathbf x_{\nu,L}$ and $\mathbf x_{\nu,R}$, forcing $p_L=p_R=p$.
\end{proof}

\paragraph{A common optimal input.}
For any single label $\nu\in\mathcal I_m$, either reconstruction in \cref{lem:reconstruction} produces an optimal tuple fixed by $F_\nu^{(\ell)}$ at every party because $X_{\ell,\nu,L}$ and $X_{\ell,\nu,R}$ are Hermitian, yet repairing one reflection could disturb invariance under another.
If a square matrix $Y$ has compact singular value decomposition $Y=U\Sigma V^\dagger$ with $\Sigma\succ0$, its polar reconstructions $Y_L=U\Sigma U^\dagger$ and $Y_R=V\Sigma V^\dagger$ satisfy
\begin{align}
 Y_L+Y_R-Y-Y^\dagger &= (U-V)\Sigma(U-V)^\dagger\succeq0, \nonumber
\end{align}
with equality if and only if $U=V$, which is equivalent to $Y\succeq0$.
Unless $X_{\ell,\nu}\succeq0$ already holds, averaging $\mathbf x_{\nu,L}$ and $\mathbf x_{\nu,R}$ strictly increases the real Hilbert--Schmidt pairing of $X_{\ell,\nu}$ with any positive definite matrix.
To test all $\nu\in\mathcal I_m$ through one functional on $\mathcal O$, we select
\begin{align}\label{eq:common_functional}
 \mathbf x^* &\in\operatorname*{arg\,max}_{\mathbf x\in\mathcal O} L(\mathbf x), &
 L(\mathbf x) &:=\sum_{\ell=1}^k\operatorname{Re}\Tr(W_\ell^\dagger X_\ell),
\end{align}
where for each party $\ell$ we fix a reference matrix $W_\ell$ on $A_\ell^{\otimes m}$ whose reshufflings are all positive definite,
\begin{align}\label{eq:matrix_rearrangement}
 W_{\ell,0} &:=W_\ell\succ0, &
 W_{\ell,ij} &:=(W_\ell\tau_{ij})^{T_j}\succ0 &
 (1\le i<j\le m).
\end{align}

\begin{lemma}\label{lem:common_optimal_pair}
If the matrices $W_\ell$ satisfy equation~\eqref{eq:matrix_rearrangement}, then every maximizer $\mathbf x$ in equation~\eqref{eq:common_functional} satisfies $X_{\ell,\nu}\succeq0$ and $F_\nu^{(\ell)}\ket{x_\ell}=\ket{x_\ell}$ for every party $\ell$ and every $\nu\in\mathcal I_m$.
\end{lemma}

\begin{proof}
The continuous functional $L$ attains its maximum on the compact set $\mathcal O$.
Fix a maximizer $\mathbf x\in\mathcal O$ and an arbitrary $\nu\in\mathcal I_m$.
Because $\mathcal R_\nu$ permutes the entries of $W_\ell$ and $X_\ell$ identically,
\begin{align}
 L(\mathbf x)
 &=\sum_{\ell=1}^k\operatorname{Re}\Tr(W_\ell^\dagger X_\ell)
 =\sum_{\ell=1}^k\operatorname{Re}\Tr(W_{\ell,\nu}^\dagger X_{\ell,\nu}). \nonumber
\end{align}
For each $\ell$, take a compact singular value decomposition $X_{\ell,\nu}=U_\ell\Sigma_\ell V_\ell^\dagger$ with $\Sigma_\ell\succ0$, so $X_{\ell,\nu,L}=U_\ell\Sigma_\ell U_\ell^\dagger$ and $X_{\ell,\nu,R}=V_\ell\Sigma_\ell V_\ell^\dagger$.
By \cref{lem:reconstruction}, both $\mathbf x_{\nu,L}$ and $\mathbf x_{\nu,R}$ lie in $\mathcal O$, so neither can exceed $L(\mathbf x)$.
Since $W_{\ell,\nu}$ is Hermitian,
\begin{align}\label{eq:matrix_gap}
 0 &\ge L(\mathbf x_{\nu,L})+L(\mathbf x_{\nu,R})-2L(\mathbf x) \nonumber\\
   &=\sum_{\ell=1}^k\Tr\bigl[W_{\ell,\nu}(U_\ell-V_\ell)\Sigma_\ell(U_\ell-V_\ell)^\dagger\bigr] \nonumber\\
   &=\sum_{\ell=1}^k\bigl\|W_{\ell,\nu}^{1/2}(U_\ell-V_\ell)\Sigma_\ell^{1/2}\bigr\|_2^2
    \ge 0.
\end{align}
Every summand vanishes, and $W_{\ell,\nu}\succ0$ together with $\Sigma_\ell\succ0$ forces $U_\ell=V_\ell$ and $X_{\ell,\nu}=U_\ell\Sigma_\ell U_\ell^\dagger\succeq0$ for every $\ell$.
As $\nu\in\mathcal I_m$ was arbitrary, \cref{lem:reflection_adjoint} yields equation~\eqref{eq:common_reflections} for this tuple.
\end{proof}

The naive choice $W_\ell=I$ fails equation~\eqref{eq:matrix_rearrangement} when $d_\ell\ge2$ because $(I\tau_{ij})^{T_j}=d_\ell\Phi_{d_\ell}^+\otimes I$ has rank one on factors $i$ and $j$, whereas without the partial transpose no $W_\ell\succ0$ could make $W_\ell\tau_{ij}$ positive definite against the negative eigenvalues of $\tau_{ij}$.
Replacing $I$ by $R_s^{\otimes m}$ upgrades that rank-one factor to $\pr{\operatorname{vec}(R_s)}$, so summing over a Hermitian operator basis with $R_s\succeq I$ restores full rank on every crossed pair.

\begin{lemma}[Construction of the reference matrices]\label{lem:pos_omega_F}
Fix a party $\ell$ and let $R_1,\ldots,R_N\succeq I$ be Hermitian operators spanning the operator space on $A_\ell$ over $\mathbb C$.
Then $W_\ell:=\sum_{s=1}^N R_s^{\otimes m}$ satisfies equation~\eqref{eq:matrix_rearrangement}.
\end{lemma}

\begin{proof}
Suppress the party index $\ell$ and write $d=\dim A_\ell$.
One concrete spanning family is $I$ together with $2I+D_a$ as $(D_a)_a$ ranges over a real basis of Hermitian matrices with $\|D_a\|_\infty\le1$, which gives $W_0=W\succ0$.

Fix $1\le i<j\le m$, let $U$ be the unitary on $A_\ell^{\otimes m}$ moving factors $i$ and $j$ to positions $1$ and $2$, and let $S$ denote the swap on $A_\ell\otimes A_\ell$.
By the definition of $W_{\ell,ij}$ in equation~\eqref{eq:matrix_rearrangement},
\begin{align}
 UW_{ij}U^\dagger
 &=\sum_{s=1}^N\bigl((R_s\otimes R_s)S\bigr)^{T_2}\otimes R_s^{\otimes(m-2)}. \nonumber
\end{align}
With $e=\sum_a\ket{a}\otimes\ket{a}=\sqrt d\,\ket{\phi_d}$, the swap partial transpose satisfies $S^{T_2}=ee^\dagger=d\Phi_d^+$~\cite[Sec.~II.C]{VW01}, and $r_s:=\operatorname{vec}(R_s)=(R_s\otimes I)e$.
Since $(R_s\otimes R_s)S=(R_s\otimes I)S(R_s\otimes I)$ and $R_s$ is Hermitian,
\begin{align}
 \bigl((R_s\otimes R_s)S\bigr)^{T_2}
 &=(R_s\otimes I)S^{T_2}(R_s\otimes I)
 =(R_s\otimes I)ee^\dagger(R_s\otimes I)
 =r_sr_s^\dagger. \nonumber
\end{align}
Because $R_1,\ldots,R_N$ span the operator space on $A_\ell$, the matrix $V=[r_1\ \cdots\ r_N]$ has full row rank, and $R_s\succeq I$ gives
\begin{align}
 UW_{ij}U^\dagger
 &=\sum_{s=1}^N r_sr_s^\dagger\otimes R_s^{\otimes(m-2)}
 \succeq VV^\dagger\otimes I\succ0. \nonumber
\end{align}
Conjugating by $U^\dagger$ gives $W_{ij}\succ0$.
\end{proof}

Partial transposition in \cref{lem:pos_omega_F} acts solely on the auxiliary reference matrix $W_\ell$.

\begin{proof}[Proof of \cref{lem:symmetric_optimizer}]
For $m=1$ the claim is immediate by compactness of the set of unit product vectors.
For $m\ge2$, \cref{lem:common_optimal_pair,lem:pos_omega_F} yield a tuple $\mathbf x^*\in\mathcal O$ satisfying equation~\eqref{eq:common_reflections}, so $S_{ij}\ket{x_\ell^*}=F_{ij}^{(\ell)}F_0^{(\ell)}\ket{x_\ell^*}=\ket{x_\ell^*}$ holds for every party $\ell$ and all $1\le i<j\le m$.
Since transpositions generate the symmetric group on $m$ elements, $\ket{x_\ell^*}\in\operatorname{Sym}^m(\mathcal A_\ell)$ for every $\ell$.
\end{proof}

\subsection{Symmetric projection and proof of the main theorem}\label{sec:sym-projection}

\begin{lemma}\label{lem:paired_hsep}
For every $k$-party operator $M\succeq0$ and integer $m\ge1$, $\hsep(K_M^{\otimes m})=\hsep(K_M)^m$.
\end{lemma}

\begin{proof}
Write $K=K_M$ and $\mathcal A_\ell=A_\ell\otimes A'_\ell$ with $d_\ell=\dim A_\ell$.
By \cref{lem:symmetric_optimizer}, choose an optimal unit product input $\ket{\mathbf x^*}=\bigotimes_{\ell=1}^k\ket{x_\ell^*}$ for $K^{\otimes m}$ with $\ket{x_\ell^*}\in\operatorname{Sym}^m(\mathcal A_\ell)$ for every $\ell$.
Although $\ket{x_\ell^*}$ need not factor across the $m$ blocks, its projector is bounded by the projector $\Pi_{\ell,m}$ onto $\operatorname{Sym}^m(\mathcal A_\ell)$ of dimension $D_{\ell,m}=\binom{m+d_\ell^2-1}{d_\ell^2-1}$.
The Haar integral formula for the symmetric projector~\cite[Prop.~6, Eq.~(7)]{Harrow13} gives
\begin{align}\label{eq:symmetric_bound}
 \pr{x_\ell^*} &\preceq \Pi_{\ell,m}
 =D_{\ell,m}\int(\pr{u_\ell})^{\otimes m}\,du_\ell,
\end{align}
where $du_\ell$ is Haar probability measure on the unit sphere of $\mathcal A_\ell$.

\smallskip\noindent\textit{Multiplicativity up to a polynomial factor.}
Set $D_m=\prod_{\ell=1}^k D_{\ell,m}$.
Tensoring equation~\eqref{eq:symmetric_bound} over $\ell=1,\ldots,k$, taking the trace against $K^{\otimes m}\succeq0$, and regrouping by copy with $\ket{\mathbf u}=\bigotimes_{\ell=1}^k\ket{u_\ell}$ gives
\begin{align}\label{eq:polynomial_bound}
 \hsep(K^{\otimes m})
 &=\mel{\mathbf x^*}{K^{\otimes m}}{\mathbf x^*} \nonumber\\
 &\le D_m\int \mel{\mathbf u}{K}{\mathbf u}^{m}\,du_1\cdots du_k
 \le D_m\,\hsep(K)^m.
\end{align}

\smallskip\noindent\textit{Exact multiplicativity.}
Fix $m$ and repeat an optimal $m$-block product input independently across $r$ groups of $m$ blocks, while bounding the $mr$-block optimum by equation~\eqref{eq:polynomial_bound} on $mr$ copies,
\begin{align}
 \hsep(K^{\otimes m})^r
 &\le \hsep(K^{\otimes mr})
 \le D_{mr}\,\hsep(K)^{mr}, &
 D_{mr} &=\prod_{\ell=1}^k\binom{mr+d_\ell^2-1}{d_\ell^2-1}. \nonumber
\end{align}
Taking $r$-th roots gives $\hsep(K^{\otimes m})\le D_{mr}^{1/r}\hsep(K)^m$.
For fixed $m,k,d_1,\ldots,d_k$, the factor $D_{mr}$ is a positive polynomial in $r$, so $\lim_{r\to\infty}D_{mr}^{1/r}=1$ and $\hsep(K^{\otimes m})\le\hsep(K)^m$.
Repeating an optimal single-block input independently $m$ times gives the reverse inequality, proving $\hsep(K^{\otimes m})=\hsep(K)^m$.
\end{proof}

\begin{proof}[Proof of \cref{thm:para_hsep}]
For any $k$-party operator $N\succeq0$, swapping the two registers of $K_N=N\otimes\overline N$ at each party is a local unitary across the $k$ parties that identifies $\overline{K_N}$ with $K_N$.
For any $k$-party operators $M,N\succeq0$, this local unitary gives $\hsep(K_M\otimes K_N)=\hsep(K_M\otimes\overline{K_N})$ as well as $\hsep(K_{K_M})=\hsep(K_M^{\otimes2})$ and $\hsep(K_{K_N})=\hsep(K_N^{\otimes2})$.
Applying \cref{lem:reconstruction_bound} with $P=K_M$ and $Q=K_N$, and then \cref{lem:paired_hsep} with $m=2$, yields
\begin{align}
 \hsep(K_M\otimes K_N)^2
 &\le \hsep(K_{K_M})\,\hsep(K_{K_N})
 =\hsep(K_M^{\otimes2})\,\hsep(K_N^{\otimes2})
 =\hsep(K_M)^2\,\hsep(K_N)^2. \nonumber
\end{align}
Taking square roots and comparing with the product of optimal inputs for $K_M$ and $K_N$ gives $\hsep(K_M\otimes K_N)=\hsep(K_M)\hsep(K_N)$.
Reordering the original and conjugate registers within each party identifies $K_{M\otimes N}$ with $K_M\otimes K_N$, so induction over the factors of $M=\bigotimes_i M_i$ proves the middle equality in equation~\eqref{eq:list}.

Pairing an optimal unit product input for $M$ with its entrywise conjugate gives $\hsep(M)^2\le\hsep(K_M)$.
For each factor $M_i\succeq0$, expanding $(M_i\otimes I-I\otimes\overline{M_i})^2\succeq0$ gives
\begin{align}
 2K_{M_i} &\preceq M_i^2\otimes I+I\otimes\overline{M_i^2}. \nonumber
\end{align}
Tracing out either register at every party and applying entrywise conjugation both preserve $\Sep$, so maximizing over $\sigma\in\Sep$ yields $\hsep(K_{M_i})\le\hsep(M_i^2)$ and establishes equation~\eqref{eq:list}.
When $0\preceq M_i\preceq I$, the operator inequality $M_i^2\preceq M_i$ implies $\hsep(M_i^2)\le\hsep(M_i)$, and taking square roots in equation~\eqref{eq:list} gives $\hsep(\bigotimes_i M_i)\le\prod_i\hsep(M_i)^{1/2}$.
\end{proof}

\subsection{Regularization and the conjugate majorant}\label{sec:regularization}

Exact multiplicativity of paired operators bounds the asymptotic growth of $\hsep(M^{\otimes n})^{1/n}$, shows that for real tests two copies already determine the entire regularization, and characterizes $\beta(M)=\sqrt{\hsep(M\otimes\overline M)}$ among multiplicative upper bounds.

\begin{lemma}\label{lem:regularized-product-value}
For every $M\succeq0$ on $A=A_1\otimes\cdots\otimes A_k$, the regularized separable support exists and satisfies
\begin{align}
 h_\infty(M) &:=\lim_{n\to\infty}\hsep(M^{\otimes n})^{1/n}
 =\sup_{n\ge1}\hsep(M^{\otimes n})^{1/n}\le\|M\|_\infty. \nonumber
\end{align}
\end{lemma}

\begin{proof}
Set $a_n=\hsep(M^{\otimes n})$, so tensoring optimal product inputs for $m$ and $n$ copies gives $a_{m+n}\ge a_m a_n$.
If $M=0$, every $a_n$ vanishes.
When $M\ne0$, testing the maximally mixed state on $A$ gives $0<(\Tr M/\dim A)^n\le a_1^n\le a_n\le\|M\|_\infty^n$, and Fekete's lemma~\cite{Fekete1923} applied to $\log a_n$ proves the claim.
\end{proof}

\begin{corollary}\label{cor:regularized-test}\label{cor:all-pass}
For every $M\succeq0$ and integer $n\ge1$,
\begin{align}
 \hsep(M) &\le\hsep(M^{\otimes n})^{1/n}\le h_\infty(M)
 \le\beta(M)\le\sqrt{\hsep(M^2)}\le\sqrt{\|M\|_\infty\hsep(M)}. \nonumber
\end{align}
If $M$ is locally unitarily equivalent to $\overline M$, in particular if $M$ is real in a product basis, then
\begin{align}\label{eq:real}
 \hsep(M^{\otimes 2n}) &=\hsep(M^{\otimes2})^n, &
 h_\infty(M) &=\sqrt{\hsep(M^{\otimes2})}=\beta(M).
\end{align}
On positive semidefinite operators, $\beta$ is the least nonnegative multiplicative majorant of $\hsep$ invariant under complex conjugation.
\end{corollary}

\begin{proof}
The chain of bounds follows from \cref{lem:regularized-product-value}, equation~\eqref{eq:list} with all $M_i=M$, and $M^2\preceq\|M\|_\infty M$.
When $M$ is locally unitarily equivalent to $\overline M$, local unitaries replace every second copy of $M$ by $\overline M$ without changing $\hsep$, so \cref{lem:paired_hsep} gives
\begin{align}
 \hsep(M^{\otimes 2n})
 &=\hsep(K_M^{\otimes n})=\hsep(K_M)^n=\hsep(M^{\otimes2})^n. \nonumber
\end{align}
Taking $2n$th roots and letting $n\to\infty$ proves equation~\eqref{eq:real}.

By equation~\eqref{eq:list}, $\beta$ is a multiplicative majorant of $\hsep$, and local swaps give $\beta(\overline M)=\beta(M)$.
Every nonnegative multiplicative majorant $b$ invariant under complex conjugation satisfies $b(M)^2=b(K_M)\ge\hsep(K_M)=\beta(M)^2$, so $b(M)\ge\beta(M)$.
\end{proof}

\section{Weak multiplicativity, additivity and repetition}\label{sec:weak}

We start with the consequences of \cref{thm:para_hsep} obtained through algebraic and moment reductions.
For tensors of order $k\ge3$, tracing out one party identifies $\varepsilon(T)^2$ with $\hsep(\Tr_j\pr T)$ (\cref{sec:direct}), while applying equation~\eqref{eq:list} to exponentially tilted operators $I+(e^t-1)M_i$ bounds the moment generating function for threshold repetition and yields direct $\mathsf{QMA}(k)$ amplification without a product test (\cref{sec:threshold}).
For quantum channels, representing integer output moments as $2p$-party injective tensor norms yields exact multiplicativity on conjugate pairs and exponent $1/2$ at integers $p\ge2$ and at $p=\infty$, after which concavity of $-p\log\nu_p$ in $p$ interpolates to a positive exponent $\alpha_p\in(0,1/2]$ for every $1<p\le\infty$ (\cref{sec:moments}).
\Cref{tab:sec3-summary} summarizes the resulting bounds.

\begin{table}[!ht]
\centering
\small
\caption{Summary of bounds proved in \cref{sec:weak}.}
\label{tab:sec3-summary}
\smallskip
\crefname{corollary}{Cor.}{Cors.}
\crefname{proposition}{Prop.}{Props.}
\crefname{theorem}{Thm.}{Thms.}
\setlength{\tabcolsep}{3pt}
\renewcommand{\arraystretch}{1.28}
\begin{tabular*}{\linewidth}{@{\extracolsep{\fill}}llll@{}}
\toprule
Area & Application & Bound or identity & Result\\
\midrule
\multirow{4}{*}{\itshape\shortstack[l]{Tensor\\inequalities}}
 & Injective norm
 & $\varepsilon(\bigotimes_i T_i)\le\prod_i\sqrt{\varepsilon(T_i)\,\|T_i\|_{\mathrm F}}$
 & \cref{cor:tensor}\\
 & Geometric entanglement
 & $G(\bigotimes_i\psi_i)\ge\tfrac12\sum_iG(\psi_i)$
 & \cref{cor:geom}\\
 & Determinant tensor
 & $\varepsilon(D_d^{\otimes 2m})=(d!/d^{d/2})^m$
 & \cref{cor:det-powers}\\
 & Cayley's first hyperdeterminant
 & $|\hdet(A)|\le (d!)^{m-1}d^{-md/2}\|A\|_{\mathrm F}^d$
 & \cref{cor:cayley}\\
\midrule
\multirow{3}{*}{\itshape\shortstack[l]{Complexity\\theory}}
 & Threshold repetition ($s<x\le1$)
 & $\Pr\{N\ge nx\}\le e^{-nD_{\mathrm{bin}}(x\Vert s)/2}$
 & \cref{cor:tail}\\
 & $\mathsf{QMA}(k)$ amplification ($x=\tfrac{a+s}{2}$)
 & Both errors $<e^{-n(a-s)^2/4}$
 & \cref{cor:qma}\\
 & Oracle $\mathsf{QMA}(2)$ amplification
 & Proof length $\Omega(mt)$ for $q,t\le 2^{o(m)}$
 & \cref{prop:qma2-proof-length}\\
\midrule
\multirow{7}{*}{\itshape\shortstack[l]{Quantum\\information\\theory}}
 & Maximum output norm
 & $\nu_p(\bigotimes_i\N_i)\le\prod_i\nu_p(\N_i)^{\alpha_p}$
 & \cref{thm:moments}\\
 & Minimum output entropy
 & $s_p(\bigotimes_i\N_i)\ge\alpha_p\sum_i s_p(\N_i)$
 & \cref{thm:moments}\\
 & Conjugate-pair output entropy
 & $s_p(\Lambda^{\otimes n})=n\,s_p(\Lambda)$ ($p\in\mathbb Z_{\ge2}\cup\{\infty\}$)
 & \cref{cor:entropy}\\
 & Regularized output entropy
 & $s_1^\infty(\N)\ge s_\infty^\infty(\N)\ge\tfrac12s_\infty(\N)$
 & \cref{cor:entropy}\\
 & Concave roof $f_p$
 & $f_p(\bigotimes_i\rho_i)\le\prod_i f_p(\rho_i)^{\alpha_p}$
 & \cref{cor:roof}\\
 & R\'enyi entanglement of formation
 & $E_{\mathrm F,p}^{\mathrm c}(\bigotimes_i\rho_i)\ge\alpha_p\sum_i E_{\mathrm F,p}^{\mathrm c}(\rho_i)$ ($p<\infty$)
 & \cref{cor:roof}\\
 & LOCC dilution
 & $F_{\mathrm{dil}}^*(K,\bigotimes_i\rho_i)\le K^{1-1/p}\prod_i f_p(\rho_i)^{\alpha_p}$
 & \cref{cor:dilution}\\
\bottomrule
\end{tabular*}
\par\smallskip
\begin{minipage}{\linewidth}
\footnotesize
Here $A\in(\mathbb C^d)^{\otimes 2m}$ in the first block, $N$ counts successes on a separable input across $n$ tests of mean separable value $s$, and the oracle lower bound holds for $m$-qubit initial proofs with $q$ queries and soundness $e^{-t}$ ($t\ge1$).
In the third block, $\Lambda=\N\otimes\overline\N$, $1<p\le\infty$ with $p<\infty$ for $E_{\mathrm F,p}^{\mathrm c}$, $\alpha_p\in(0,1/2]$ is given in equation~\eqref{eq:alpha} with $\alpha_p=1/2$ on $\mathbb Z_{\ge2}\cup\{\infty\}$, and $K$ is the initial maximally entangled rank.
\end{minipage}
\end{table}

\subsection{Tensor norms, geometric entanglement and hyperdeterminants}\label{sec:direct}

The \emph{injective tensor norm} of $T\in A_1\otimes\cdots\otimes A_k$
($k\ge2$) is~\cite[Sec.~4.2]{HM}
\[
 \varepsilon(T):=\max_{\|x_1\|=\cdots=\|x_k\|=1}
 \bigl|\langle x_1\otimes\cdots\otimes x_k\mid T\rangle\bigr|.
\]
For matrices this is the largest singular value, which is multiplicative.
For higher-order tensors, the optimizing vectors can be entangled across
copies. To bound the resulting increase, we trace out one party and
apply \cref{thm:para_hsep} to the remaining parties.

Define $\gamma(T):=\sqrt{\varepsilon(T\otimes\overline T)}$ and write
$T_{j\mid j^c}$ for the matrix obtained by taking $i_j$ as the row index,
\[
 (T_{j\mid j^c})_{i_j,(i_1,\ldots,\widehat{i_j},\ldots,i_k)}
 =T_{i_1\cdots i_k}.
\]

For a three-party tensor $T$, Harrow and Montanaro~\cite[Sec.~4.2]{HM}
showed that
\[
 \varepsilon(T)^2=\hsep(XX^\dagger)=\hsep(\Tr_3\pr T),
 \qquad X_{(a,b),c}:=T_{abc}.
\]
Conversely, they obtained a three-party tensor from any bipartite
$M\succeq0$ by factoring $M=XX^\dagger$ and setting $T_{abc}=X_{(a,b),c}$.
We can extend this equivalence to any $k\ge3$ by grouping all but one
index of $T$ into the row index of $X$.

\begin{lemma}[Injective tensor norm and separable support]\label{lem:tensor-hsep}
For $k\ge3$, computing $\varepsilon(T)^2$ for a $k$-party tensor is
equivalent to evaluating $\hsep$ on a positive semidefinite operator
on $k-1$ parties. Specifically, for any party $j$, setting
$M=\Tr_j\pr T$ gives
\begin{equation}\label{eq:tensor-hsep}
 \hsep(M)=\varepsilon(T)^2,\qquad
 \beta(M)=\gamma(T)^2,\qquad
 \|M\|_\infty=\|T_{j\mid j^c}\|_\infty^2.
\end{equation}
Conversely, given $M\succeq0$ on $\bigotimes_{\ell\ne j}A_\ell$ and
$\dim A_j\ge\rank M$, there exists a tensor $T$ such that
$M=\Tr_j\pr T$.
\end{lemma}
\begin{proof}
The first identity follows by homogeneity from the reduced-state formula
of Jung et al.~\cite[Thm.~1, Eq.~(8)]{Jung08}. To see it directly, fix a
unit product vector $x_{j^c}=\bigotimes_{\ell\ne j}x_\ell$ on the other
parties. Writing party $j$ first gives
\[
 \max_{\|x_j\|=1}|\langle x_j\otimes x_{j^c}\mid T\rangle|^2
 =\bigl\|(I_{A_j}\otimes\bra{x_{j^c}})\ket T\bigr\|^2
 =\mel{x_{j^c}}{M}{x_{j^c}}.
\]
Maximizing over $x_{j^c}$ gives $\varepsilon(T)^2=\hsep(M)$.
Applying this identity to $T\otimes\overline T$ gives the second equality
in equation~\eqref{eq:tensor-hsep}, since
$\Tr_{j,j'}\pr{T\otimes\overline T}=M\otimes\overline M$.
The third follows from $T_{j\mid j^c}^\dagger T_{j\mid j^c}=M^T$.

For the converse, let $r=\rank M$ and choose orthonormal vectors
$\{\ket a_j\}_{a=1}^r$ in $A_j$. A spectral decomposition of $M$ gives
\[
 M=\sum_{a=1}^r\lambda_a\pr{u_a}
 \quad\Longrightarrow\quad
 \ket T=\sum_{a=1}^r\sqrt{\lambda_a}\ket a_j\otimes\ket{u_a}.
\]
Orthonormality gives $\Tr_j\pr T=M$, as required.
\end{proof}

\begin{corollary}[Injective tensor norms]\label{cor:tensor}
The functional $\gamma$ is a norm. For tensors $T_i$ of the same
order $k\ge2$,
\begin{equation}\label{eq:tensor-bound}
 \varepsilon\Bigl(\bigotimes_i T_i\Bigr)
 \le\gamma\Bigl(\bigotimes_i T_i\Bigr)
 =\prod_i\gamma(T_i)
 \le\prod_i\sqrt{\varepsilon(T_i)\min_j\|(T_i)_{j\mid j^c}\|_\infty}.
\end{equation}
If $\|T_i\|_{\mathrm F}=1$ for every $i$, then
$\varepsilon(\bigotimes_i T_i)\le\prod_i\varepsilon(T_i)^{1/2}$.
The exponent $1/2$ is optimal.
\end{corollary}
\begin{proof}
For $k\ge3$, use equation~\eqref{eq:tensor-hsep} with $M_i=\Tr_j\pr{T_i}$.
Taking fourth roots of the first three terms in equation~\eqref{eq:list}
gives the first inequality and the equality in equation~\eqref{eq:tensor-bound}.
Since $M_i^2\preceq\|M_i\|_\infty M_i$, the last inequality in equation~\eqref{eq:list} gives
\[
 \gamma(T_i)^2=\beta(M_i)
 \le\sqrt{\hsep(M_i)\|M_i\|_\infty}
 =\varepsilon(T_i)\|(T_i)_{j\mid j^c}\|_\infty.
\]
Minimize over $j$ separately for each $i$. For $k=2$ the tensor bounds
are equalities by multiplicativity of the largest singular value.

To verify the triangle inequality for $\gamma$, note that
$\varepsilon(T\otimes\overline U)\le\gamma(T)\gamma(U)$ since
$\gamma(\overline U)=\gamma(U)$. Expanding $(T+U)\otimes\overline{(T+U)}$
and using the triangle inequality for $\varepsilon$ gives
$\gamma(T+U)^2\le(\gamma(T)+\gamma(U))^2$.
Absolute homogeneity is immediate, and $\gamma\ge\varepsilon$.

For unit tensors use $\|(T_i)_{j\mid j^c}\|_\infty\le\|T_i\|_{\mathrm F}=1$.
The determinant tensors in \cref{cor:det-powers} prove sharpness.
\end{proof}

For a unit vector $\psi\in A_1\otimes\cdots\otimes A_k$, define the
logarithmic geometric measure of entanglement~\cite[before Eq.~(74)]{WG03}
and single-party min-entropy by
\[
 G(\psi):=-2\log\varepsilon(\psi)=-\log\hsep(\pr\psi),\qquad
 H_\infty(\rho):=-\log\|\rho\|_\infty .
\]
Tensoring individual maximizers gives
$\varepsilon(\bigotimes_i\psi_i)\ge\prod_i\varepsilon(\psi_i)$ and hence
$G(\bigotimes_i\psi_i)\le\sum_i G(\psi_i)$. For $M\succeq0$, write
$h_\infty(M):=\lim_{n\to\infty}\hsep(M^{\otimes n})^{1/n}$
(\cref{lem:regularized-product-value}). Then
$G^\infty(\psi):=\lim_{n\to\infty}G(\psi^{\otimes n})/n=-\log h_\infty(\pr\psi)$.

\pagebreak[2]
\begin{corollary}[Geometric entanglement]\label{cor:geom}
For unit vectors $\psi_i$ on $k$ parties with one-party marginals
$\rho_{ij}$,
\begin{equation}\label{eq:geom-bound}
 G\Bigl(\bigotimes_i\psi_i\Bigr)
 \ge\tfrac12\sum_i\bigl[G(\psi_i)+\max_j H_\infty(\rho_{ij})\bigr]
 \ge\tfrac12\sum_i G(\psi_i).
\end{equation}
In particular, $G^\infty(\psi)\ge\tfrac12G(\psi)$.
The factor $1/2$ is optimal both for products and for regularization.
\end{corollary}
\begin{proof}
For each $i,j$, the identity
$\|(\psi_i)_{j\mid j^c}\|_\infty^2=\|\rho_{ij}\|_\infty$ gives
\[
 -2\log\min_j\|(\psi_i)_{j\mid j^c}\|_\infty
 =\max_j H_\infty(\rho_{ij}).
\]
Taking $-2\log$ in equation~\eqref{eq:tensor-bound} proves equation~\eqref{eq:geom-bound}.
Applying it to $\psi^{\otimes n}$ and dividing by $n$ gives the
regularized bound in the limit. See \cref{cor:det-powers} for sharpness.
\end{proof}

For $2\le k\le d$, let $P_{d,k}$ project onto the antisymmetric subspace $\bigwedge^k\mathbb C^d$, so $P_{d,2}=P_-$. When $k=d$ this space is spanned
by the determinant tensor
\[
 D_d=\sum_{\pi\in S_d}\operatorname{sgn}(\pi)
          \ket{\pi(1),\ldots,\pi(d)},\qquad
 \psi_d=\frac{D_d}{\sqrt{d!}},\qquad P_{d,d}=\pr{\psi_d}.
\]
For a matrix $A=[a_1\ \cdots\ a_d]\in\mathbb C^{d\times d}$, expansion
by permutations gives
\[
 \langle D_d\mid a_1\otimes\cdots\otimes a_d\rangle
 =\sum_{\pi\in S_d}\operatorname{sgn}(\pi)\prod_{j=1}^d A_{\pi(j),j}
 =\det A.
\]
For unit columns, Hadamard's inequality gives $|\det A|\le1$, with
equality at $A=I_d$. Thus $\varepsilon(D_d)=1$.

\begin{corollary}[Even powers of antisymmetric projectors and determinant tensors]\label{cor:det-powers}
For every $2\le k\le d$ and $m\ge1$,
\begin{equation}\label{eq:antisym-even-powers}
 \hsep(P_{d,k}^{\otimes 2m})=\left(\frac{\binom dk}{d^k}\right)^m,
\end{equation}
\begin{equation}\label{eq:det-powers}
 \varepsilon(D_d^{\otimes 2m})=\left(\frac{d!}{d^{d/2}}\right)^m .
\end{equation}
Consequently, $G(\psi_d)=\log(d!)$, $G^\infty(\psi_d)=\tfrac d2\log d$,
and
\[
 \frac{G(\psi_d^{\otimes 2})}{2G(\psi_d)}
 =\frac{G^\infty(\psi_d)}{G(\psi_d)}
 \xrightarrow[d\to\infty]{}\frac12 .
\]
Thus the factor $1/2$ in \cref{cor:tensor,cor:geom} is sharp already
for two identical factors.
\end{corollary}
\begin{proof}
Zhu, Chen and Hayashi~\cite[Eq.~(66)]{ZCH10} computed the two-copy
value. Since $P_{d,k}$ is real, \cref{lem:paired_hsep} gives
\[ \hsep(P_{d,k}^{\otimes 2m})=\hsep(P_{d,k}^{\otimes 2})^m=\left(\frac{\binom dk}{d^k}\right)^m \qquad(m\ge1), \]
which establishes equation~\eqref{eq:antisym-even-powers}.

For $k=d$, the first identity gives
$\varepsilon(\psi_d^{\otimes 2m})^2
 =\hsep(P_{d,d}^{\otimes 2m})=d^{-dm}$.
Taking square roots and restoring the factor $(d!)^m$ proves
equation~\eqref{eq:det-powers}. Since $\varepsilon(D_d)=1$, we have
$G(\psi_d)=\log(d!)$, while dividing $G(\psi_d^{\otimes 2m})=dm\log d$
by $2m$ gives $G^\infty(\psi_d)$. The ratio follows from Stirling's formula.

Since $G=-2\log\varepsilon$ on unit tensors, the two-copy ratio
also rules out every exponent greater than $1/2$ in the bound on
$\varepsilon$ for unit tensors.
\end{proof}

For $d=3$, the Werner--Holevo example~\cite{WH02} gives
\[
 \varepsilon(D_3^{\otimes 2})=\frac{2}{\sqrt3}>1=\varepsilon(D_3)^2,
 \qquad G(\psi_3^{\otimes 2})=\log 27<2\log 6=2G(\psi_3).
\]

For a $d\times d$ matrix $A=[a_1\ \cdots\ a_d]$, Hadamard's
inequality~\cite[Sec.~4, p.~242]{Hadamard1893} and the arithmetic--geometric
mean inequality give the sharp bound
\[
 |\det A|\le\prod_{j=1}^d\|a_j\|
 \le\left(\frac1d\sum_{j=1}^d\|a_j\|^2\right)^{d/2}
 =d^{-d/2}\|A\|_{\mathrm F}^d.
\]
Equality holds for $A=I_d/\sqrt d$. We extend this bound to tensors
of every even order and determine the optimal constant.

For $A\in(\mathbb C^d)^{\otimes 2m}$, Cayley's first hyperdeterminant
is given by~\cite[p.~399]{Dobes26} (see also~\cite[Eqs.~(4)--(5)]{DJ})
\[
 \hdet(A):=\sum_{\pi_2,\ldots,\pi_{2m}\in S_d}
 \left(\prod_{\ell=2}^{2m}\operatorname{sgn}(\pi_\ell)\right)
 \prod_{j=1}^d A_{j,\pi_2(j),\ldots,\pi_{2m}(j)}.
\]
For $m=1$ this is the ordinary determinant.

\begin{corollary}[Cayley's first hyperdeterminant]\label{cor:cayley}
For integers $d\ge2$, $m\ge1$ and $A\in(\mathbb C^d)^{\otimes 2m}$,
\begin{equation}\label{eq:cayley}
 |\hdet(A)|\le\frac{(d!)^{m-1}}{d^{md/2}}\,\|A\|_{\mathrm F}^d ,
\end{equation}
where $\|A\|_{\mathrm F}^2=\sum_{i_1,\ldots,i_{2m}}|A_{i_1,\ldots,i_{2m}}|^2$.
Equality holds for $A=(I_d/\sqrt d)^{\otimes m}$.
\end{corollary}
\begin{proof}
In the contraction formula of Dobes~\cite[Lemma~3.1 and Thm.~3.1]{Dobes26},
each of the $2m$ copies of $D_d$ supplies one index to each of the $d$
copies of $A$. On basis vectors this regrouping is
\[
 \bigotimes_{\ell=1}^{2m}\ket{\pi_\ell(1),\ldots,\pi_\ell(d)}
 \ \longmapsto\
 \bigotimes_{j=1}^d\ket{\pi_1(j),\ldots,\pi_{2m}(j)}.
\]
Since $\langle i_1,\ldots,i_{2m}\mid A\rangle=A_{i_1,\ldots,i_{2m}}$,
expanding the $2m$ copies of $D_d$ gives
\[
 \begin{aligned}
 \langle D_d^{\otimes 2m}\mid A^{\otimes d}\rangle
 &=\sum_{\pi_1,\ldots,\pi_{2m}\in S_d}
   \left(\prod_{\ell=1}^{2m}\operatorname{sgn}(\pi_\ell)\right)
   \prod_{j=1}^d A_{\pi_1(j),\ldots,\pi_{2m}(j)}\\
 &=d!\,\hdet(A).
 \end{aligned}
\]
For fixed $\pi_1$, the substitution $j'=\pi_1(j)$ replaces each $\pi_\ell$
by $\pi_\ell\circ\pi_1^{-1}$. This sets the first permutation to the
identity and preserves the product of signs since $2m$ is even.
Each of the $d!$ choices of $\pi_1$ therefore contributes $\hdet(A)$.

In the grouping above, $A^{\otimes d}$ is a product of $d$ vectors
of norm $\|A\|_{\mathrm F}$. The injective norm bound and equation~\eqref{eq:det-powers} give
\[
 |\hdet(A)|
 \le\frac{\varepsilon(D_d^{\otimes 2m})}{d!}\,\|A\|_{\mathrm F}^d
 =\frac{1}{d!}\left(\frac{d!}{d^{d/2}}\right)^m\|A\|_{\mathrm F}^d .
\]
For $A=(I_d/\sqrt d)^{\otimes m}$, we have $\|A\|_{\mathrm F}=1$ and
\[
 A_{i_1,\ldots,i_{2m}}=d^{-m/2}\prod_{s=1}^m\delta_{i_{2s-1},i_{2s}}.
\]
Thus a term in the defining sum for $\hdet(A)$ is nonzero precisely when
$\pi_2=\mathrm{id}$ and $\pi_{2s-1}=\pi_{2s}$ for $2\le s\le m$.
Each of the $(d!)^{m-1}$ such terms equals $d^{-md/2}$, proving equality.
\end{proof}

\subsection{Threshold repetition and \texorpdfstring{$\mathsf{QMA}(k)$}{QMA(k)} amplification}\label{sec:threshold}

For binary tests, the square bound in equation~\eqref{eq:list} controls the moment generating function of the number of successes.
Write $D_{\mathrm{bin}}(x\Vert s)=x\log(x/s)+(1-x)\log((1-x)/(1-s))$, with $0\log(0/q)=0$ for $q\ge0$ and $p\log(p/0)=+\infty$ for $p>0$.

\begin{corollary}[Threshold repetition]\label{cor:tail}
Let $N$ count successes of $n$ binary effects $0\preceq M_i\preceq I$
on separate registers, and set $s:=n^{-1}\sum_{i=1}^n\hsep(M_i)$. For
any state fully separable across the $k$ laboratories and any
$s<x\le1$,
\begin{equation}\label{eq:tail}
 \Pr\{N\ge nx\}\le\exp[-nD_{\mathrm{bin}}(x\Vert s)/2].
\end{equation}
For $0<s<x\le1$, the exponent $\tfrac12D_{\mathrm{bin}}(x\Vert s)$
is optimal even for identical bipartite tests.
\end{corollary}
\begin{proof}
For $t\ge0$ put $A_i(t)=I+(e^t-1)M_i$. Since $M_i^2\preceq M_i$,
we have $A_i(t)^2\preceq A_i(2t)$. Hence
\[
 \mathbb E e^{tN}\le\hsep\Bigl(\bigotimes_i A_i(t)\Bigr)
 \le\prod_i\sqrt{1+(e^{2t}-1)\hsep(M_i)}
 \le [1+(e^{2t}-1)s]^{n/2}.
\]
The first bound uses the product measurement and the second follows by taking square roots in equation~\eqref{eq:list}.
The last bound is the arithmetic--geometric mean inequality.
Markov's inequality and the substitution $u=2t$ give
\[
 \Pr\{N\ge nx\}
 \le\exp\!\left[-\frac n2\sup_{u\ge0}
 \{ux-\log(1-s+se^u)\}\right].
\]
The supremum equals $D_{\mathrm{bin}}(x\Vert s)$, with $u\to\infty$
when $x=1$ or $s=0$. For sharpness see \cref{prop:opt-threshold}.
\end{proof}

For identical tests with $0<s<1$, setting $x=1$ in equation~\eqref{eq:tail}
recovers the bound $s^{n/2}$ of \cref{thm:para_hsep}. The exponent
$-\tfrac12\log s$ is asymptotic to $(1-s)/2$ as $s\uparrow1$ and
diverges as $s\downarrow0$.

\begin{corollary}[Direct $\mathsf{QMA}(k)$ amplification]\label{cor:qma}
Let a $\mathsf{QMA}(k)$ verifier have completeness $a$ and soundness
$s<a$. For $t>0$, repeat the verifier $n=\lceil 4t/(a-s)^2\rceil$
times and accept if at least a fraction $(a+s)/2$ of the tests pass.
Both errors are below $e^{-t}$, and each proof is $n$ times as long.
\end{corollary}
\begin{proof}
Put $x=(a+s)/2$. On yes instances, independent honest proofs give
a rejection probability at most $e^{-nD_{\mathrm{bin}}(x\Vert a)}$ by the
binomial lower-tail bound. On no instances each prover may entangle
its registers across repetitions~\cite{HM,Mont}. The single-copy
separable value is at most $s$, so \cref{cor:tail} bounds the
acceptance probability by $e^{-nD_{\mathrm{bin}}(x\Vert s)/2}$.
For $y\in\{a,s\}$, the binary Pinsker inequality is strict since
$x\ne y$. Thus both errors are below $e^{-n(a-s)^2/4}\le e^{-t}$.
\end{proof}

In single-prover $\mathsf{QMA}$, Marriott and Watrous~\cite{MW05} reduced error exponentially without enlarging the witness, whereas for $t\ge1$ direct repetition in \cref{cor:qma} multiplies the proof length by $n=\Theta(t/(a-s)^2)$, and the Harrow--Montanaro product-test construction~\cite[Lemmas~6--8 and Thm.~9]{HM} multiplies it by $\Theta(t^2)$ at constant gap and imperfect completeness.
Witness growth under amplification connects directly to $\mathsf{QMA}(2)$ versus $\mathsf{QMA}$ through random-pair testing.
Given a two-prover effect $M$ on $A\otimes B$, a single-prover verifier can request $L$ registers of each type and apply $M$ to a uniformly random pair $(A_i,B_j)$, while \cref{thm:para_hsep} limits the advantage from entangling the $2L$ registers.

\begin{lemma}[Random-pair cheating bound]\label{lem:random-pair}
Let $0\preceq M\preceq I$ act on $A\otimes B$ with $w:=\log_2(\dim A\dim B)$ and $\hsep(M)\le s$ for $0\le s<1$.
If a state on $A_1\cdots A_LB_1\cdots B_L$ with $L\ge1$ passes $M$ on a uniformly and independently chosen pair $(A_i,B_j)$ with probability $p>s$, then
\begin{align}\label{eq:random-pair}
 \lfloor\log_2 L\rfloor\,D_{\mathrm{bin}}(p\Vert s) &\le 2w\log 2.
\end{align}
\end{lemma}

\begin{proof}
When $s=0$, every product basis vector has zero expectation under $M\succeq0$, which forces $\Tr(M)=0$ and rules out $p>0$.
Assume $0<s<p\le1$ and $L\ge2$, since equation~\eqref{eq:random-pair} holds trivially at $L=1$.
Averaging the state over uniform independent permutations of $(A_1,\ldots,A_L)$ and of $(B_1,\ldots,B_L)$ preserves the mean acceptance probability $p$ and gives every pair $(A_i,B_j)$ expectation $p$ under $M$.
Put $C_i:=A_iB_i$ and write $S_r$ for the von Neumann entropy of any $r$ composite registers.

Fix an integer $r\ge1$ with $2r\le L$ and split $C_1\cdots C_{2r}$ into $U=C_1\cdots C_r$ and $V=C_{r+1}\cdots C_{2r}$.
Define $2r$ disjoint cross-block effects across $U:V$ by setting $M_j:=M$ on $A_j\otimes B_{r+j}$ and $M_{r+j}:=FMF^\dagger$ on $B_j\otimes A_{r+j}$ for $1\le j\le r$, where $F\colon A\otimes B\to B\otimes A$ swaps the two factors.
Each $M_j$ satisfies $\hsep(M_j)=\hsep(M)\le s$.
Let $N\in\{0,\ldots,2r\}$ count the acceptances of these $2r$ commuting binary measurements.
On the block marginal $\rho_{UV}$ we have $\mathbb E_{\rho_{UV}}[N]=2rp$, whereas $\rho_U\otimes\rho_V$ is separable across $U:V$.
For $u>0$, each operator $X_j:=I+(e^u-1)M_j$ satisfies $X_j^2\preceq I+(e^{2u}-1)M_j$, so equation~\eqref{eq:list} gives
\begin{align}
 \mathbb E_{\rho_U\otimes\rho_V}\bigl[e^{uN}\bigr]
 &\le \hsep\left(\bigotimes_{j=1}^{2r} X_j\right)
 \le \prod_{j=1}^{2r}\sqrt{\hsep(X_j^2)}
 \le \bigl(1+s(e^{2u}-1)\bigr)^r. \nonumber
\end{align}
Because $\supp\rho_{UV}\subseteq\supp(\rho_U\otimes\rho_V)$, data processing of relative entropy under measuring $N$ and the Gibbs variational inequality yield
\begin{align}
 2S_r-S_{2r}
 &= D(\rho_{UV}\Vert\rho_U\otimes\rho_V)
 \ge u\,\mathbb E_{\rho_{UV}}[N]-\log\mathbb E_{\rho_U\otimes\rho_V}\bigl[e^{uN}\bigr]
 \ge r\bigl[2up-\log(1-s+se^{2u})\bigr]. \nonumber
\end{align}
Taking the supremum over $u>0$, including the limit $u\to\infty$ when $p=1$, gives $2S_r-S_{2r}\ge r\,D_{\mathrm{bin}}(p\Vert s)$ and hence $S_r/r-S_{2r}/(2r)\ge\tfrac12 D_{\mathrm{bin}}(p\Vert s)$.
Summing over $r=1,2,4,\ldots,2^{\ell-1}$ for $\ell=\lfloor\log_2 L\rfloor$ and using $S_1\le\log(\dim A\dim B)=w\log 2$ and $S_{2^\ell}\ge0$ gives equation~\eqref{eq:random-pair}.
\end{proof}

On the antisymmetric projector $P_-$ of local dimension $d$ we have $\hsep(P_-)=1/2$, yet the totally antisymmetric state on $2L\le d$ registers passes every pair with certainty, so $L$ can enter equation~\eqref{eq:random-pair} only logarithmically.
For a uniform $\mathsf{QMA}(2)$ protocol on input size $N$ with completeness $a$, soundness $0<s<a$, polynomial witness length, and $a-s\ge 1/\operatorname{poly}(N)$, compressing both witnesses to $w=O\bigl(D_{\mathrm{bin}}((a+s)/2\Vert s)\log N\bigr)$ total qubits would place the problem in $\mathsf{QMA}$ by choosing a polynomial $L$ in \cref{lem:random-pair}.
Any general compression reaching $w=O(t\log N)$ at constant completeness and soundness $e^{-t}$ must therefore fail to relativize to classical oracles~\cite{GMT26}.

In the unitary-oracle model, Bostanci et al.~\cite[Def.~5.2, Prop.~5.3 and Thm.~5.4]{BGH26} introduced the antisymmetric entangled subspace problem on local dimension $2^m$.
For all sufficiently large $m$, their problem admits a one-query $\mathsf{QMA}(2)$ verifier with $m$ qubits per witness, completeness $1$, and soundness at most $1/3$, while every constant-gap single-witness verifier with $Q$ queries and $W$ proof qubits obeys $Q^2(W+1)=\Omega(2^{m/2})$.

\begin{proposition}[Proof-length lower bound for oracle $\mathsf{QMA}(2)$ amplification]\label{prop:qma2-proof-length}
For all sufficiently large $m$, every two-prover verifier for the $m$-qubit antisymmetric entangled subspace oracle problem with completeness at least $2/3$, soundness at most $e^{-t}$ for $t\ge1$, $q$ oracle queries, and $w$ total proof qubits satisfies $q\ge1$ and
\begin{align}\label{eq:qma2-proof-length}
 \frac{2w\log 2}{D_{\mathrm{bin}}(7/12\Vert e^{-t})}+2\log_2 q+\log_2(w+1) &\ge \frac{m}{2}-O(1),
\end{align}
with an absolute implied constant.
Whenever $q=2^{o(m)}$ and $1\le t\le 2^{o(m)}$, every such verifier requires $w=\Omega(mt)$ total proof qubits, matching the $O(mt)$ proof length of direct repetition (\cref{cor:qma}).
\end{proposition}

\begin{proof}
Let the two witness registers of the verifier have $w_A$ and $w_B$ qubits with $w_A+w_B=w$.
Set $\gamma:=D_{\mathrm{bin}}(7/12\Vert e^{-t})$, which is positive since $e^{-t}\le e^{-1}<7/12$ for $t\ge1$, and put $L:=2^\ell$ with $\ell:=\lfloor 2w(\log 2)/\gamma\rfloor+1>2w(\log 2)/\gamma$.
Form a single-witness oracle verifier that receives $L$ registers of $w_A$ qubits and $L$ registers of $w_B$ qubits, totaling $W=Lw$ proof qubits, samples $(i,j)\in\{1,\ldots,L\}^2$ uniformly, and runs the two-prover verifier once on $(A_i,B_j)$ using $Q=q$ oracle queries.
On yes instances, $L$ independent copies of an honest product witness pass with probability at least $2/3$.
For each fixed no instance, the two-prover verifier induces an acceptance effect $0\preceq M\preceq I$ on $A\otimes B$ with $\hsep(M)\le e^{-t}$.
If a single-witness state passed with probability $p\ge7/12$, monotonicity of $x\mapsto D_{\mathrm{bin}}(x\Vert e^{-t})$ on $[e^{-t},1]$ and \cref{lem:random-pair} would give $\ell\gamma\le\ell\,D_{\mathrm{bin}}(p\Vert e^{-t})\le 2w\log 2$, contradicting $\ell>2w(\log 2)/\gamma$.

Consequently, the single-witness verifier decides the oracle problem with completeness at least $2/3$ and soundness at most $7/12$.
By~\cite[Thm.~5.4]{BGH26}, there exists an absolute constant $C>0$ such that $q^2(Lw+1)\ge C\,2^{m/2}$ for all sufficiently large $m$, which forces $q\ge1$.
Since $Lw+1\le L(w+1)\le 2^{2w(\log 2)/\gamma+1}(w+1)$, taking base-$2$ logarithms yields equation~\eqref{eq:qma2-proof-length}.
For $t\ge1$, the quantity $\gamma=\tfrac{7}{12}t-\Hbin(7/12)-\tfrac{5}{12}\log(1-e^{-t})$ increases with $t$ and satisfies $D_{\mathrm{bin}}(7/12\Vert e^{-1})\le\gamma<\tfrac{7}{12}t$, so $\gamma=\Theta(t)$ uniformly in $t\ge1$.
When $q=2^{o(m)}$ and $1\le t\le 2^{o(m)}$, either $w\ge mt$ holds directly or $w<mt=2^{o(m)}$, in which case $2\log_2 q+\log_2(w+1)=o(m)$ and equation~\eqref{eq:qma2-proof-length} gives $w=\Omega(m\gamma)=\Omega(mt)$.
\end{proof}

Because \cref{prop:qma2-proof-length} holds in the black-box oracle model, it rules out subexponential-query relativizing amplifiers of worst-case proof growth $o(mt)$ for $1\le t\le 2^{o(m)}$, while leaving open whether non-black-box transformations of explicit verifier circuits can compress witnesses.

\subsection{Maximum output norms and R\'enyi entanglement of formation}\label{sec:moments}

For a completely positive map $\Phi$ and $1\le p\le\infty$, set
\[
 \nu_p(\Phi):=\max_{\rho\ \mathrm{state}}\|\Phi(\rho)\|_p,\qquad
 \beta_p(\Phi):=\sqrt{\nu_p(\Phi\otimes\overline\Phi)}.
\]
For a channel $\N$, the minimum output R\'enyi entropy satisfies
$s_p(\N)=-\tfrac{p}{p-1}\log\nu_p(\N)$ for $1<p<\infty$ and
$s_\infty(\N)=-\log\nu_\infty(\N)$.
We derive the following bounds from the tensor inequality in \cref{cor:tensor}.

\pagebreak[2]
\begin{theorem}
\label{thm:moments}
For any finite family of quantum channels $\N_i$ and $1<p\le\infty$,
\begin{align}
 \nu_p\left(\bigotimes_i\N_i\right)
 &\le\prod_i\nu_p(\N_i)^{\alpha_p},\label{eq:norm-list}\\
 s_p\left(\bigotimes_i\N_i\right)
 &\ge\alpha_p\sum_i s_p(\N_i),\label{eq:entropy-list}
\end{align}
where
\begin{align}\label{eq:alpha}
 \alpha_p &=\frac12\left(1-\frac{\theta(1-\theta)}{p(p-1)}\right)
 \quad(\theta=p-\lfloor p\rfloor,\ 1<p<\infty),\qquad \alpha_\infty=\frac12 .
\end{align}
The optimal universal exponent $c_p^*$ in equation~\eqref{eq:norm-list} satisfies $\alpha_p\le c_p^*\le1/2$.
Both bounds coincide at every integer $p\ge2$ and at $p=\infty$.
Two copies of one channel suffice for the upper bound (\cref{prop:opt-channel}).

For every positive integer $p$ and for $p=\infty$, arbitrary completely positive maps $\Phi_i$ satisfy
\begin{align}\label{eq:moment-list}
 \nu_p\left(\bigotimes_i\Phi_i\right)
 &\le\beta_p\left(\bigotimes_i\Phi_i\right)
 =\prod_i\beta_p(\Phi_i)
 \le\prod_i\sqrt{\nu_p(\Phi_i)\nu_1(\Phi_i)}.
\end{align}
\end{theorem}

Let $V\colon D\to B\otimes E$ be an isometry, $P=VV^\dagger$, and
$\N(\tau)=\Tr_E V\tau V^\dagger$. Maximizing over the input $x$
or over the environment vector $e$ first gives the familiar
identity~\cite[Fact~1]{Mont} (see also~\cite{LW17})
\begin{equation}\label{eq:stine}
 \hsep(P)=\max_{\|b\|=\|e\|=\|x\|=1}
 |\langle b\otimes e\mid Vx\rangle|^2
 =\max_\tau\|\N(\tau)\|_\infty=\nu_\infty(\N).
\end{equation}
The tensor product of the isometries dilates the product channel.
Thus $\beta_\infty(\N)=\beta(P)$. Every
nonzero projection is the range projection of such an isometry.
Choosing the antisymmetric subspace shows that the exponent $1/2$
is sharp.

Let $\Gamma$ denote partial transpose on the environment. Since every
separable state is PPT, Montanaro's bound for PPT states~\cite[Prop.~4]{Mont}
implies $\hsep(Q)\le\|Q^\Gamma\|_\infty$. Applying it to
$Q=P\otimes\overline P$ with both environments transposed gives
\[
 \beta(P)^2=\hsep(P\otimes\overline P)
 \le\|P^\Gamma\otimes\overline{P^\Gamma}\|_\infty
 =\|P^\Gamma\|_\infty^2.
\]

\paragraph{Integer moments and conjugate pairs.}
For a positive integer $p$, the expression $\Tr[\Phi(\pr x)^p]$
contains $p$ copies of $\ket x$ and $p$ copies of $\bra x$.
Allowing these $2p$ vectors to vary independently gives an injective
tensor norm. The following lemma shows that the maximum stays the same.

\begin{lemma}[Tensor representation of output moments]\label{lem:moment-tensor}
Let $\Phi$ be a completely positive map with input space $A$ and
let $p\ge1$ be an integer.
In a fixed orthonormal basis of $A$, define $T_{\Phi,p}\in A^{\otimes 2p}$ by
\[
 (T_{\Phi,p})_{i_1j_1\cdots i_pj_p}
 :=\Tr\!\left[\Phi(\ket{i_1}\bra{j_1})\cdots
              \Phi(\ket{i_p}\bra{j_p})\right].
\]
Then
\[
 \varepsilon(T_{\Phi,p})=\nu_p(\Phi)^p,\qquad
 \gamma(T_{\Phi,p})=\beta_p(\Phi)^p.
\]
\end{lemma}
\begin{proof}
For unit vectors $x_\ell,y_\ell\in A$, contracting the tensor gives
\[
 \left(\bigotimes_{\ell=1}^p
     \bigl(\bra{\bar x_\ell}\otimes\bra{y_\ell}\bigr)\right)\ket{T_{\Phi,p}}
 =\Tr\!\left[\prod_{\ell=1}^p\Phi(\ket{x_\ell}\bra{y_\ell})\right].
\]
The maximum absolute value over these vectors is $\varepsilon(T_{\Phi,p})$.
Setting all $x_\ell=y_\ell=x$ for a maximizing input $x$ gives
$\varepsilon(T_{\Phi,p})\ge\nu_p(\Phi)^p$.

For the reverse inequality, write $\Phi(Z)=\sum_{a=1}^r K_a ZK_a^\dagger$
and let $V_x$ be the matrix with columns $K_1\ket x,\ldots,K_r\ket x$.
For unit $x,y$, Schatten H\"older's inequality gives
\[
 \begin{aligned}
 \|\Phi(\ket x\bra y)\|_p
 &=\|V_xV_y^\dagger\|_p
 \le\|V_x\|_{2p}\|V_y\|_{2p}\\
 &=\|\Phi(\pr x)\|_p^{1/2}\|\Phi(\pr y)\|_p^{1/2}
 \le\nu_p(\Phi).
 \end{aligned}
\]
Applying H\"older's inequality to the trace gives
\[
 \left|\Tr\!\left[\prod_{\ell=1}^p\Phi(\ket{x_\ell}\bra{y_\ell})\right]\right|
 \le\prod_{\ell=1}^p\|\Phi(\ket{x_\ell}\bra{y_\ell})\|_p
 \le\nu_p(\Phi)^p .
\]
This proves the first identity.

Since the trace factors over tensor products, grouping corresponding
indices gives
\begin{equation}\label{eq:moment-tensor-product}
 T_{\Phi\otimes\Psi,p}\cong T_{\Phi,p}\otimes T_{\Psi,p},
 \qquad T_{\overline\Phi,p}=\overline{T_{\Phi,p}} .
\end{equation}
Thus
\[
 \gamma(T_{\Phi,p})^2
 =\varepsilon(T_{\Phi,p}\otimes\overline{T_{\Phi,p}})
 =\nu_p(\Phi\otimes\overline\Phi)^p
 =\beta_p(\Phi)^{2p}. \qedhere
\]
\end{proof}

\begin{corollary}\label{lem:paired-moments}
For every positive integer $p$ and for $p=\infty$, completely positive
maps $\Phi_i$ satisfy
\[
 \nu_p\Bigl(\bigotimes_i\Phi_i\Bigr)
 \le\beta_p\Bigl(\bigotimes_i\Phi_i\Bigr)
 =\prod_i\beta_p(\Phi_i).
\]
In particular, for $\Lambda=\Phi\otimes\overline\Phi$ and every $m\ge1$,
\begin{equation}\label{eq:moment-pair}
 \nu_p(\Lambda^{\otimes m})=\nu_p(\Lambda)^m .
\end{equation}
\end{corollary}
\begin{proof}
For a positive integer $p$, set $T_i=T_{\Phi_i,p}$. By
\cref{lem:moment-tensor}, equation~\eqref{eq:moment-tensor-product} and
\cref{cor:tensor},
\[
 \begin{aligned}
 \nu_p\Bigl(\bigotimes_i\Phi_i\Bigr)^p
 &=\varepsilon\Bigl(\bigotimes_i T_i\Bigr)\\
 &\le\gamma\Bigl(\bigotimes_i T_i\Bigr)
 =\prod_i\gamma(T_i)
 =\prod_i\beta_p(\Phi_i)^p .
 \end{aligned}
\]
Here $\gamma(\bigotimes_i T_i)=\beta_p(\bigotimes_i\Phi_i)^p$.
For output dimension $b$ we have
$\nu_\infty(\Phi)\le\nu_p(\Phi)\le b^{1/p}\nu_\infty(\Phi)$,
so the claim extends to $p=\infty$ by taking the limit through integers.
Regrouping conjugate factors now gives
\[
 \nu_p(\Lambda^{\otimes m})
 =\beta_p(\Phi^{\otimes m})^2
 =\beta_p(\Phi)^{2m}
 =\nu_p(\Lambda)^m . \qedhere
\]
\end{proof}

For integer $p$, one can also prove equation~\eqref{eq:moment-pair} directly by applying the reflection argument of \cref{sec:reflections} to the expansion of the $p$th output moment.

\begin{lemma}\label{lem:discard-factor}
For completely positive maps $\Phi,\Psi$ and $1\le p\le\infty$,
\[
  \nu_p(\Phi\otimes\Psi)\le\nu_p(\Phi)\nu_1(\Psi).
\]
\end{lemma}
\begin{proof}
Let $A,B$ be the input and output spaces of $\Phi$, and $C,D$ those of
$\Psi$. A Stinespring dilation $W\colon A\to B\otimes E$ gives $\Phi$ and its
complementary map $\Phi^c$ by
\[
  \Phi(Z)=\Tr_E(WZW^\dagger),\qquad
  \Phi^c(Z)=\Tr_B(WZW^\dagger).
\]
Here $W^\dagger W=\Phi^\dagger(I_B)$, which need not equal $I_A$.
For a unit input $\ket u$ the two outputs are the marginals of
$W\ket u$ and have the same nonzero eigenvalues. Maximizing over $u$
gives $\nu_p(\Phi^c)=\nu_p(\Phi)$.

Write $\Psi(Z)=\sum_j K_j ZK_j^\dagger$ with $K_j\colon C\to D$.
For a unit input $x\in A\otimes C$, put
\[
  \ket{y_j}=(I_A\otimes K_j)\ket x,\qquad
  \ket{z_j}=(W\otimes I_D)\ket{y_j},\qquad
  \rho_j=\Tr_D\pr{y_j}.
\]
The two marginals of $\ket{z_j}$ across $BD:E$ have the same nonzero
eigenvalues. Thus
\[
  \begin{aligned}
    \|(\Phi\otimes\Psi)(\pr x)\|_p
      &=\Bigl\|\sum_j\Tr_E\pr{z_j}\Bigr\|_p
       \le\sum_j\|\Tr_E\pr{z_j}\|_p\\
      &=\sum_j\|\Tr_{BD}\pr{z_j}\|_p
       =\sum_j\|\Phi^c(\rho_j)\|_p\\
      &\le\nu_p(\Phi)\sum_j\Tr\rho_j .
  \end{aligned}
\]
The last step uses homogeneity and $\nu_p(\Phi^c)=\nu_p(\Phi)$.
Since $\sum_j\Tr\rho_j=\Tr[\Psi(\Tr_A\pr x)]\le\nu_1(\Psi)$,
maximizing over $x$ proves the claim.
\end{proof}

\paragraph{Interpolation across Schatten orders.}
The following lemma derives the exponent $\alpha_p$ in equation~\eqref{eq:alpha}
from the bounds at consecutive integer orders.

\begin{lemma}\label{lem:interpolation}
Suppose $q_p(Z)>0$ for $1\le p<\infty$, $q_1(Z)=1$, and
$\varphi_p(Z)=-p\log q_p(Z)$ is concave in $p$ with $\varphi_p(Z)/p$
nondecreasing.
If $q_m(\bigotimes_i Z_i)\le\prod_i q_m(Z_i)^{1/2}$
for every finite family $(Z_i)$ and every integer $m\ge2$,
then $q_p(\bigotimes_i Z_i)\le\prod_i q_p(Z_i)^{\alpha_p}$
for every $1<p<\infty$.
\end{lemma}
\begin{proof}
Write $Z_*=\bigotimes_i Z_i$, $m=\lfloor p\rfloor$ and $\theta=p-m$. By
concavity and $\varphi_1=0$ we have $\varphi_m\ge(m-1)\varphi_p/(p-1)$, while
monotonicity gives $\varphi_{m+1}\ge(m+1)\varphi_p/p$. Using the hypothesis at
integer orders (and $\varphi_1=0$ when $m=1$) in the second step below yields
\begin{align*}
 \varphi_p(Z_*)&\ge (1-\theta)\varphi_m(Z_*)+\theta\varphi_{m+1}(Z_*)\\
 &\ge\tfrac12\sum_i[(1-\theta)\varphi_m(Z_i)+\theta\varphi_{m+1}(Z_i)]\\
 &\ge\tfrac12\left[(1-\theta)\frac{m-1}{p-1}
           +\theta\frac{m+1}{p}\right]\sum_i \varphi_p(Z_i).
\end{align*}
The last coefficient equals $\alpha_p$ by equation~\eqref{eq:alpha}.
\end{proof}

\begin{proof}[Proof of \cref{thm:moments}]
By \cref{lem:paired-moments}, it remains to prove the last
inequality in equation~\eqref{eq:moment-list} at integer orders and infinity.
Applying \cref{lem:discard-factor} to each conjugate pair gives
\[
 \beta_p(\Phi_i)^2
 =\nu_p(\Phi_i\otimes\overline{\Phi_i})
 \le\nu_p(\Phi_i)\nu_1(\overline{\Phi_i})
 =\nu_p(\Phi_i)\nu_1(\Phi_i).
\]

Since $\nu_1(\N)=1$ for channels, equation~\eqref{eq:moment-list} proves equation~\eqref{eq:norm-list} at integer orders and infinity.
For finite $p$, write $\varphi_p=-p\log\nu_p$.
For each input, the negative logarithm of the output $p$th moment is concave in $p$ by H\"older's inequality.
The infimum over inputs preserves concavity.
Also $\varphi_p/p$ is nondecreasing by monotonicity of Schatten norms.
Apply \cref{lem:interpolation} to obtain equation~\eqref{eq:norm-list}.
Taking negative logarithms and multiplying by $p/(p-1)$ (by $1$ at infinity) gives equation~\eqref{eq:entropy-list}.
The upper bound $c_p^*\le1/2$ for the universal exponent
is proved in \cref{prop:opt-channel}.
\end{proof}

\begin{corollary}\label{cor:cp-normalized}
For nonzero completely positive maps $\Phi_i$ and $1<p\le\infty$,
equation~\eqref{eq:norm-list} holds with $\nu_p$ replaced by $\nu_p/\nu_1$.
\end{corollary}
\begin{proof}
Since $\nu_1(\Phi)=\|\Phi^\dagger(I)\|_\infty$ is multiplicative,
the same proof applies to the maps $\Phi_i/\nu_1(\Phi_i)$.
\end{proof}

\paragraph{Regularized minimum output entropy.}
Write $s_1(\N)=\min_\tau S(\N(\tau))$ for the minimum output von Neumann
entropy. For $1\le p\le\infty$, $s_p(\N)$ is the least R\'enyi
entanglement of a pure state in the range of a Stinespring isometry
for $\N$. The limit
$s_p^\infty(\N)=\lim_{n\to\infty} s_p(\N^{\otimes n})/n$ exists by subadditivity.
For $1<p<2$, $\alpha_p=(p-1)/p$ tends to zero as $p\downarrow1$.
A lower bound on $s_1^\infty$ follows instead from the case $p=\infty$.

\begin{corollary}\label{cor:entropy}
Let $P_i$ be the range projection of a Stinespring isometry
for the channel $\N_i$. Then
\begin{equation}\label{eq:subspace}
 s_\infty\Bigl(\bigotimes_i\N_i\Bigr)
 \ge -\sum_i\log\beta(P_i)\ge\tfrac12\sum_i s_\infty(\N_i),
 \qquad
 s_1^\infty(\N)\ge s_\infty^\infty(\N)\ge\tfrac12 s_\infty(\N).
\end{equation}
In particular, $s_1^\infty(\N)=0$ if and only if $\N$ admits a pure
output. For every conjugate pair $\Lambda=\N\otimes\overline\N$,
\begin{equation}\label{eq:paired-entropy}
 s_p(\Lambda^{\otimes n})=n\,s_p(\Lambda)
 \qquad(n\ge1,\quad p\in\{2,3,\ldots\}\cup\{\infty\}).
\end{equation}
\end{corollary}
\begin{proof}
Apply $x\mapsto-\tfrac12\log x$ to equation~\eqref{eq:list} with $M_i=P_i$
and use equation~\eqref{eq:stine} to obtain the first bound in equation~\eqref{eq:subspace}.
For identical channels, divide by the number of copies and take the
limit, using $s_1\ge s_\infty$ on each power. If $s_1^\infty=0$, then
$s_\infty=0$, so a maximizing output has eigenvalue one. Conversely,
a pure output can be repeated independently. Finally,
equation~\eqref{eq:moment-pair} gives equation~\eqref{eq:paired-entropy}.
\end{proof}

Hastings' two-letter conjecture~\cite{Hastings,FN18} asks whether equation~\eqref{eq:paired-entropy} extends to $p=1$.
In Appendix~\ref{app:hastings}, \cref{cor:two-letter} gives arbitrarily large violations for two copies, simultaneously throughout an interval $1\le p\le1+\delta$.

\paragraph{R\'enyi entanglement of formation.}
For a bipartite state $\rho$ and $1\le p\le\infty$, define
\[
 f_p(\rho):=\max_{\rho=\sum_j a_j\pr{\psi_j}}
             \sum_j a_j\|\Tr_B\pr{\psi_j}\|_p.
\]
For $1<p<\infty$, the conditional R\'enyi entanglement of
formation~\cite[Prop.~12, Eq.~(4.38)]{SBW15} is
$E_{\mathrm F,p}^{\mathrm c}(\rho)=-\tfrac{p}{p-1}\log f_p(\rho)$.

\begin{corollary}\label{cor:roof}
For bipartite states $\rho_1,\ldots,\rho_m$ with
$\omega=\bigotimes_{i=1}^m\rho_i$ and $1<p\le\infty$,
\begin{equation}\label{eq:roof-list}
 f_p(\omega)\le\prod_{i=1}^m f_p(\rho_i)^{\alpha_p},\qquad
 E_{\mathrm F,p}^{\mathrm c}(\omega)
 \ge\alpha_p\sum_{i=1}^m E_{\mathrm F,p}^{\mathrm c}(\rho_i)
 \quad(p<\infty).
\end{equation}
Here $\alpha_p$ is the exponent in \cref{thm:moments}.
\end{corollary}
\begin{proof}
For $Z\succeq0$ set $\Phi_Z(D)=\Tr_B(\sqrt Z D\sqrt Z)$ and
$g_p(Z)=\nu_p(\Phi_Z)$. By compactness of the convex hull of the
pure-state graph, $f_p$ is the infimum of its affine majorants.
The functional $\Tr(\rho X)$ dominates all pure-state values precisely
when $\|\Tr_B\pr v\|_p\le\mel{v}{X}{v}$ for every $v$. This forces $X\succ0$.
Substituting $v=X^{-1/2}u$ gives
\begin{equation}\label{eq:roof-dual}
 f_p(\rho)=\inf_{X\succ0:\,g_p(X^{-1})\le1}\Tr(\rho X).
\end{equation}
Schatten duality gives $g_p(Z)=\max_{Y\succeq0,\,\|Y\|_{p'}\le1}
\|(\sqrt Y\otimes I)Z(\sqrt Y\otimes I)\|_\infty$, where $1/p+1/p'=1$.
Thus $g_p$ is convex and monotone. By \cref{lem:discard-factor} and product inputs,
$g_p(Z\otimes I)=g_p(Z)$.

For feasible $X_i$ put $Z_i=X_i^{-1}$. Since
$\sqrt Z\otimes\sqrt{\overline Z}\preceq(Z\otimes I+I\otimes\overline Z)/2$
and $g_p(\overline Z)=g_p(Z)$, we have
$g_p(\sqrt{Z_i}\otimes\sqrt{\overline{Z_i}})\le1$.
The map $Z\mapsto\Phi_Z$ respects tensor products and conjugation,
so at integer orders and infinity equation~\eqref{eq:moment-list} yields
\[
 g_p\Bigl(\bigotimes_i\sqrt{Z_i}\Bigr)
 \le\prod_i\sqrt{g_p(\sqrt{Z_i}\otimes\sqrt{\overline{Z_i}})}\le1.
\]
Thus $\bigotimes_i\sqrt{X_i}$ is feasible in equation~\eqref{eq:roof-dual}, giving
$f_p(\bigotimes_i\rho_i)\le\prod_i\Tr(\rho_i\sqrt{X_i})
\le\prod_i\sqrt{\Tr(\rho_i X_i)}$.
Taking infima proves equation~\eqref{eq:roof-list} at these orders.

For intermediate orders apply \cref{lem:interpolation}. Indeed $f_1=1$,
$f_p$ is nonincreasing, and H\"older's inequality on eigenvalues and then
on ensemble weights gives log convexity in $1/p$ for each ensemble average.
The maximum preserves this property, so $-p\log f_p$ is concave in $p$.
Taking logarithms yields the entanglement bound for finite $p$.
\end{proof}

\paragraph{LOCC dilution.}
Let $F_{\mathrm{dil}}^*(K,\omega)$ be the supremum of $F(\sigma,\omega)$ over states $\sigma$ prepared by LOCC from $\Phi_K^+$, and let $\EC$ be the entanglement cost in nats per copy.

\begin{corollary}\label{cor:dilution}
Let $\omega=\bigotimes_{i=1}^m\rho_i$ for bipartite states $\rho_i$.
For every integer $K\ge1$ and $1<p\le\infty$,
\begin{equation}\label{eq:dilution}
 F_{\mathrm{dil}}^*(K,\omega)
 \le K^{1-1/p}f_p(\omega)
 \le K^{1-1/p}\prod_{i=1}^m f_p(\rho_i)^{\alpha_p}.
\end{equation}
At $p=2$, if integers $K_n\ge1$ satisfy $\log K_n\le nR$ for $R\ge0$,
then
\[
 F_{\mathrm{dil}}^*(K_n,\omega^{\otimes n})
 \le\exp\Bigl[-\tfrac n2\Bigl(\sum_{i=1}^m[-\log f_2(\rho_i)]-R\Bigr)\Bigr],
 \qquad \EC(\omega)\ge\sum_{i=1}^m[-\log f_2(\rho_i)].
\]
For every bipartite state $\rho$,
$-\log f_2(\rho)\le 2Q(\rho)$ with optimal factor $2$ for each
$Q\in\{E_I,B,\ER^\infty\}$.
\end{corollary}
\begin{proof}
Fix an LOCC protocol preparing $\sigma$ from a maximally entangled
state of Schmidt rank $K$.
The product Kraus operators give an output ensemble $\{b_j,\xi_j\}$
in which each $\xi_j$ has Schmidt rank at most $K$. By Uhlmann's theorem
there is a matching ensemble $\{a_j,\psi_j\}$ of $\omega$ attaining the
fidelity, after padding with zeros if necessary. As in~\cite[Eq.~(S52) and the
argument preceding Eq.~(S53)]{GA26}, Cauchy--Schwarz, Schmidt truncation
and H\"older's inequality give
\[
 \Bigl|\sum_j\sqrt{a_j b_j}\langle\xi_j|\psi_j\rangle\Bigr|^2
 \le\sum_j a_j\sum_{r=1}^K\lambda_r^\downarrow(\Tr_B\pr{\psi_j})
 \le K^{1-1/p}f_p(\omega).
\]
Apply equation~\eqref{eq:roof-list} to obtain equation~\eqref{eq:dilution}.
Taking $p=2$ on all $mn$ factors of $\omega^{\otimes n}$ gives the exponential bound since $\alpha_2=1/2$.
The fidelity tends to zero for $R<\sum_i[-\log f_2(\rho_i)]$,
proving the cost bound.
The sharp comparison with $Q$ follows from \cref{cor:sharp-regularized}.
\end{proof}

\section{Dimension-free faithfulness of CEMI}\label{sec:cemi}

In \cref{sec:weak}, bounds at positive powers controlled tensor norms, repetition probabilities, and output moments.
Entropic correlation measures require logarithms instead, which we obtain by differentiating an analytic family at zero and bounding its strip boundary through $\beta$.

Let $A=A_1\cdots A_k$ and let $\Sep$ denote the fully separable states on $A$.
The total correlation of a state $\sigma$ is $I(B_1:\cdots:B_k)_\sigma=\sum_\ell S(\sigma_{B_\ell})-S(\sigma)$.
With local memories $X_1,\ldots,X_k$ and $X=X_1\cdots X_k$, the conditional entanglement of multipartite information (CEMI)~\cite[before Prop.~3]{YHW08} is
\begin{align}
 E_I(\rho) &:=\tfrac12\inf_{\omega:\,\Tr_X\omega=\rho}\Delta_\omega, &
 \Delta_\omega &:=I(A_1X_1:\cdots:A_kX_k)_\omega-I(X_1:\cdots:X_k)_\omega, \nonumber
\end{align}
where the infimum runs over all finite-dimensional extensions $\omega_{AX}$.
For $g\in\{\hsep,\beta\}$, define the logarithmic test functional
\begin{align}\label{eq:log-tests}
 L_g(\rho) &:=\sup_{M\succ0}\bigl\{\Tr(\rho\log M)-\log g(M)\bigr\}.
\end{align}
Equation~\eqref{eq:list} implies $\tfrac12 L_{\hsep}(\rho)\le L_\beta(\rho)\le L_{\hsep}(\rho)$, so replacing $\hsep$ by $\beta$ loses at most a factor of two while making the penalty $\log\beta$ additive across tensor products.

\begin{theorem}
\label{thm:cemi_faithfulness}
For every state $\rho$ on $k\ge2$ parties,
\begin{align}
 E_I(\rho) &\ge L_\beta(\rho)
 \ge \tfrac14\operatorname{dist}_1(\rho,\Sep)^2, \nonumber
\end{align}
where $\operatorname{dist}_1(\rho,\Sep)=\min_{\sigma\in\Sep}\|\rho-\sigma\|_1$.
The constant $1/4$ is sharp for every fixed $k\ge2$.
\end{theorem}

For the first inequality, we apply Hadamard's three-lines theorem to an analytic function whose derivative at zero contains $\Delta_\omega$.
Tilting a binary test that separates $\rho$ from $\Sep$ gives the second inequality, and \cref{thm:unified-opt} in \cref{sec:optimality} proves sharpness.

\subsection{The logarithmic bound by complex interpolation}

\begin{lemma}[Hadamard's three-lines theorem {\cite{Beigi13}}]
\label{lem:three_lines}
Let $g$ be a bounded continuous function on $0\leq\operatorname{Re}w\leq1$,
holomorphic in the interior. If $|g(it)|\leq C_0$ and $|g(1+it)|\leq C_1$
for every $t\in\mathbb R$, then
\[
  |g(\theta)|\leq C_0^{1-\theta}C_1^\theta
  \qquad(0<\theta<1).
\]
\end{lemma}

Fix a full-rank state $\omega_{AX}$ with marginal $\rho_A=\Tr_X\omega_{AX}$, and set
\[
  \eta:=\omega_X,\qquad
  P:=\bigotimes_{\ell=1}^k\omega_{A_\ell X_\ell},\qquad
  R:=\bigotimes_{\ell=1}^k\omega_{X_\ell}=\Tr_A P.
\]
The relative-entropy convention in \cref{sec:notation} gives
\[
 I(B_1:\cdots:B_k)_\sigma
 =D\Bigl(\sigma\,\Big\|\,\bigotimes_{\ell=1}^k\sigma_{B_\ell}\Bigr),
 \qquad
 \Delta_\omega=D(\omega\Vert P)-D(\eta\Vert R).
\]
For $z\in\mathbb C$, set $V(z):=(I_A\otimes R^{-z})P^z$.
The following estimate controls the right boundary of the strip
$0\leq\operatorname{Re}z\leq1/4$. Its proof in \cref{app:cemi} applies
\cref{lem:paired_hsep} to tensor powers of the conjugate pair
$M\otimes\overline M$.

\begin{lemma}\label{lem:quarter}
  For $\operatorname{Re}z=1/4$ and $M\succeq0$,
  \[
    \Tr\!\left[(M\otimes\sqrt\eta)\,V(z)\sqrt\omega\,V(z)^\dagger\right]
    \leq \beta(M).
  \]
\end{lemma}

Combining \cref{lem:three_lines,lem:quarter} gives the logarithmic bound.

\begin{lemma}\label{lem:cemi_log}
For every state $\rho$ on $A$ and every $M\succ0$,
\begin{equation}\label{eq:cemi_log}
 E_I(\rho)\ge\Tr(\rho\log M)-\log\beta(M).
\end{equation}
Equivalently, $E_I(\rho)\ge L_\beta(\rho)$.
\end{lemma}
\begin{proof}
First assume $\omega$ is a full-rank extension (so $\rho=\Tr_X\omega$ is
full rank), and adapt Wilde's
analytic family~\cite[before Eq.~(3.14)]{Wilde15Recovery} by inserting $M^{2z}$ on $A$.
Consider the scalar function
\begin{equation}\label{eq:cemi_strip}
  f_M(z):=\Tr\!\left[\omega^{1-z}(M^{2z}\otimes\eta^z)V(z)\right].
\end{equation}
By spectral calculus, $f_M$ is entire and bounded on every vertical
strip of finite width. We have $f_M(0)=1$ and
\begin{align*}
  f_M'(0)
    &=2\Tr(\rho\log M)+\Tr[\omega(\log P-\log\omega)]
       +\Tr[\eta(\log\eta-\log R)]\\
    &=2\Tr(\rho\log M)-\Delta_\omega .
\end{align*}

On the line $\operatorname{Re}z=0$, all imaginary powers are unitary,
so $|f_M(it)|\leq\|\omega\|_1=1$. For $z=1/4+it$, cyclicity of the trace,
Cauchy--Schwarz and \cref{lem:quarter} give
\begin{align*}
  |f_M(z)|^2
    &=\left|\Tr\!\left[\omega^{1/2-it}
       (M^{2z}\otimes\eta^z)V(z)\omega^{1/4}\right]\right|^2\\
    &\leq\|\omega^{1/2-it}\|_2^2\,
       \left\|(M^{2z}\otimes\eta^z)V(z)\omega^{1/4}\right\|_2^2\\
    &=\Tr\!\left[(M\otimes\sqrt\eta)V(z)\sqrt\omega\,V(z)^\dagger\right]
      \leq\beta(M).
\end{align*}
Here $\|\omega^{1/2-it}\|_2=1$ and $z+\bar z=1/2$.
Applying \cref{lem:three_lines} to $g(w)=f_M(w/4)$ at $\theta=4s$ yields
\[
  |f_M(s)|\leq 1^{1-4s}\bigl(\sqrt{\beta(M)}\bigr)^{4s}
  =\beta(M)^{2s}\qquad(0<s<1/4).
\]
Since $f_M(0)=1$ and $f_M'(0)\in\mathbb R$, we have
$|f_M(s)|=1+s f_M'(0)+o(s)$ as $s\downarrow0$. Comparing the linear
terms gives $f_M'(0)\leq 2\log\beta(M)$, or equivalently,
\begin{equation}\label{eq:cemi_extension}
  \tfrac12\Delta_\omega\geq\Tr(\rho\log M)-\log\beta(M).
\end{equation}
For a singular extension, apply equation~\eqref{eq:cemi_extension} to
$(1-\epsilon)\omega+\epsilon I/\dim(AX)$ and its $A$ marginal.
Let $\epsilon\downarrow0$ by continuity of entropy, then take the
infimum over all extensions of $\rho$.
\end{proof}

\subsection{Binary tests and trace-norm faithfulness}

\begin{proof}[Proof of \cref{thm:cemi_faithfulness}]
The first inequality follows from \cref{lem:cemi_log}. For $M\succ0$,
equation~\eqref{eq:list} gives $\beta(\sqrt M)^2\le\hsep(M)$ and
$\hsep(M)\le\beta(M)$. Taking $\sqrt M$ and $M$, respectively, as
tests in the definition of $L_\beta$ gives
\begin{equation}\label{eq:cemi_single}
 \tfrac12 L_{\hsep}(\rho)\le L_\beta(\rho)\le L_{\hsep}(\rho).
\end{equation}
Now let $M$ be an effect with $s=\hsep(M)$, $x=\Tr(M\rho)$ and
$0<s<x\le1$.
As in the proof of \cref{cor:tail}, set $A(t)=I+(e^t-1)M$ for $t\ge0$. By scalar
concavity of the logarithm and spectral calculus, $\log A(t)\succeq tM$,
and $\hsep(A(t))=1-s+se^t$. Hence
\begin{equation}\label{eq:binary-lower}
 2L_\beta(\rho)\ge L_{\hsep}(\rho)
 \ge\sup_{t\ge0}\{tx-\log(1-s+se^t)\}=D_{\mathrm{bin}}(x\Vert s).
\end{equation}
For $x<1$ the maximum occurs at $e^t=\frac{x(1-s)}{s(1-x)}$.
For $x=1$ take $t\to\infty$.

By trace-norm duality and Sion's minimax theorem~\cite{Sion},
\begin{equation}\label{eq:sep-distance}
 \tfrac12\operatorname{dist}_1(\rho,\Sep)
 =\min_{\sigma\in\Sep}\max_{0\preceq M\preceq I}\Tr\bigl(M(\rho-\sigma)\bigr)
 =\max_{0\preceq M\preceq I}\bigl[\Tr(M\rho)-\hsep(M)\bigr].
\end{equation}
If $\rho\notin\Sep$, a maximizing $M$ has $x>s$ and $s>0$ since
the maximally mixed state is separable. By equation~\eqref{eq:binary-lower}
and the binary Pinsker inequality,
\[
 L_\beta(\rho)\ge\tfrac12 D_{\mathrm{bin}}(x\Vert s)
 \ge(x-s)^2=\tfrac14\operatorname{dist}_1(\rho,\Sep)^2.
\]
For $\rho\in\Sep$, the test $I$ gives $L_\beta(\rho)\ge0$. Giving each party a copy of the classical label in a product-state
decomposition yields $\Delta_\omega=0$, since the systems are
independent given that label. Thus $E_I(\rho)=L_\beta(\rho)=0$.
\end{proof}

Optimality of the constant $1/4$, as well as the exact infima of $E_I$ and $L_\beta$ at any fixed test probability or trace-norm distance to $\Sep$, is proved in \cref{sec:optimality} (\cref{thm:unified-opt}).

\subsection{Antisymmetric states and separation from squashed entanglement}\label{sec:antisym}

For $2\le k\le d$, let $\alpha_{d,k}=P_{d,k}/\binom dk$ be the normalized antisymmetric projector from \cref{cor:det-powers}.
Following Zhu, Chen and Hayashi~\cite[Eqs.~(2)--(3)]{ZCH10}, we extend $G$ to mixed states by $G(\rho):=-\log\hsep(\rho)$, which agrees with $G(\psi)$ on $\rho=\pr\psi$ though it need not vanish on mixed separable states.
We take both the relative entropy of entanglement $\ER(\rho)=\min_{\sigma\in\Sep}D(\rho\Vert\sigma)$ and the logarithmic global robustness $R_L(\rho)=\log\min\{t\ge1:\rho\preceq t\sigma,\ \sigma\in\Sep\}$ relative to full separability.
For each quantity $Q$, write $Q^\infty(\rho)=\lim_{n\to\infty}Q(\rho^{\otimes n})/n$.

\begin{corollary}\label{cor:antisymmetric_multi}
  The trivial extension is optimal for $\alpha_{d,k}$, and
  \[
    E_I(\alpha_{d,k})=\ER^\infty(\alpha_{d,k})
    =R_L^\infty(\alpha_{d,k})
    =G^\infty(\alpha_{d,k})-\log\binom dk
    =\tfrac12\log\frac{d^k}{\binom dk}.
  \]
\end{corollary}

\begin{proof}
Every one-party marginal is $I/d$ by unitary invariance, and
$S(\alpha_{d,k})=\log\binom dk$. Trivial memories therefore give
\[
 E_I(\alpha_{d,k})\le\tfrac12 I(A_1:\cdots:A_k)_{\alpha_{d,k}}
 =\tfrac12\log\frac{d^k}{\binom dk}.
\]
For the reverse bound, use
$M=P_{d,k}+\epsilon I$ in \cref{lem:cemi_log}. Since
$\Tr(\alpha_{d,k}\log M)=\log(1+\epsilon)$, letting
$\epsilon\downarrow0$ yields
\[
 E_I(\alpha_{d,k})\ge L_\beta(\alpha_{d,k})\ge-\log\beta(P_{d,k}).
\]
Since $P_{d,k}$ is real, equation~\eqref{eq:antisym-even-powers} with $m=1$ gives
\[
  \beta(P_{d,k})^2=\hsep(P_{d,k}^{\otimes2})=\frac{\binom dk}{d^k},
\]
which proves equality.

For these states, Zhu, Chen and Hayashi~\cite[Prop.~19, Eq.~(62)]{ZCH10} showed that
\[
  \ER(\alpha_{d,k}^{\otimes n})=R_L(\alpha_{d,k}^{\otimes n})
  =G(\alpha_{d,k}^{\otimes n})-n\log\binom dk
  =-\log\hsep(P_{d,k}^{\otimes n}).
\]
Dividing by $n$ and taking the limit gives the common value
\[
 -\log h_\infty(P_{d,k})=-\log\beta(P_{d,k})=E_I(\alpha_{d,k}),
\]
where the first equality follows from equation~\eqref{eq:real}.
\end{proof}

We now specialize to two parties $A,B$ with memories $X,Y$.
Squashed entanglement~\cite[p.~829]{CW04} is defined by
\[
  E_{\mathrm{sq}}(\rho_{AB})
  :=\tfrac12\inf_{\omega_{ABE}:\,\omega_{AB}=\rho_{AB}} I(A:B\mid E)_\omega .
\]
The chain rule gives $\Delta_\omega\ge I(A:B\mid XY)_\omega$, so
$E_I(\rho)\ge E_{\mathrm{sq}}(\rho)$. We compare the two quantities on the
antisymmetric state $\alpha_{d,2}=(I-S_{AB})/[d(d-1)]$, where $S_{AB}$
swaps the two factors of $\mathbb C^d\otimes\mathbb C^d$.

\begin{corollary}\label{cor:antisymmetric}
  For $d\ge2$, the trivial extension is optimal for $\alpha_{d,2}$ and gives
  \[
    E_I(\alpha_{d,2})=\tfrac12 I(A:B)_{\alpha_{d,2}}
    =\tfrac12\log\frac{2d}{d-1}.
  \]
  For $d\ge4$, $E_{\mathrm{sq}}(\alpha_{d,2})<E_I(\alpha_{d,2})$.
  Moreover,
  \[
    \frac{E_I(\alpha_{d,2})}{E_{\mathrm{sq}}(\alpha_{d,2})}
    \ge\frac{\log 2}{4}(d-1)
    \quad(d\ge2),\qquad
    \frac{E_I(\alpha_{d,2})}{E_{\mathrm{sq}}(\alpha_{d,2})}
    \sim\frac{\log 2}{4}\,d
    \quad(d\to\infty).
  \]
\end{corollary}

\begin{proof}
The CEMI formula follows from \cref{cor:antisymmetric_multi}.
For squashed entanglement, Christandl, Schuch and Winter~\cite[Lemma~6]{CSW12}
use the normalized projector onto $\bigwedge^s\mathbb C^d$ with
$s=\lfloor d/2\rfloor+1$, taking the last $s-2$ particles as $E$. They obtain
\[
  E_{\mathrm{sq}}(\alpha_{d,2})\le
  \begin{cases}
    \log\dfrac{d+2}{d} & \text{if $d$ is even},\\[6pt]
    \tfrac12\log\dfrac{d+3}{d-1} & \text{if $d$ is odd}.
  \end{cases}
\]
Since $(d+2)^2(d-1)=d^2(d+3)-4$, both bounds are at most
$\tfrac12\log\frac{d+3}{d-1}$. This is strictly below $E_I(\alpha_{d,2})$
whenever $d+3<2d$, i.e., for $d\ge4$. Moreover,
\[
  E_{\mathrm{sq}}(\alpha_{d,2})
  \le\tfrac12\log\!\left(1+\frac{4}{d-1}\right)
  \le\frac{2}{d-1},
\]
while $E_I(\alpha_{d,2})\ge\tfrac12\log 2$.
Wilde~\cite[Thm.~6.1, Eqs.~(6.4)--(6.6)]{Wilde26} proves the lower
bound $E_{\mathrm{sq}}(\alpha_{d,2})\ge\log(1+2/d)>0$ for every $d\ge2$,
with equality in even dimensions. Dividing the bounds gives the
claimed lower bound on the ratio. For both parities,
$\log(1+2/d)$ and $\tfrac12\log(1+4/(d-1))$ equal $2/d+O(d^{-2})$.
Thus $E_{\mathrm{sq}}(\alpha_{d,2})=2/d+O(d^{-2})$, whereas
$E_I(\alpha_{d,2})=\tfrac12\log 2+O(d^{-1})$. This gives the stated
asymptotic ratio.
\end{proof}

\section{An additive entanglement measure from paired tests}\label{sec:ent}

Exact multiplicativity of $\beta$ makes $\log\beta$ additive on product tests, so equation~\eqref{eq:log-tests} immediately yields $L_\beta(\Omega)\ge\sum_i L_\beta(\rho_i)$ across disjoint groups of registers.
Establishing the reverse inequality on product states requires showing that joint multi-register tests give no asymptotic advantage after regularization in
\begin{align}
 B(\rho) &:=\lim_{n\to\infty}\frac{1}{n}L_\beta(\rho^{\otimes n}). \nonumber
\end{align}
To prove subadditivity on products, we identify $\beta$ as the support function of a tensor-product-closed compact convex set $\K$ containing $\Sep$.
Minimax duality equates single-copy $L_\beta$ to a measured relative entropy against $\K$, while multi-copy permutation averaging and pinching equate $B(\rho)$ to the regularized relative entropy against $\K$, yielding full additivity, strong superadditivity, the comparison $\tfrac12\ER^\infty\le B\le\min\{E_I,\ER^\infty\}$, and non-lockability on bipartite states.

\subsection{The convex set associated with paired tests}
We return to $k$ parties and group the registers of each party across
all copies. Let $\Sep$ denote the fully separable states.
Define
\[
 \K=\{\tau\succeq0:\Tr(\tau M)\le\beta(M)\ \text{for all }M\succeq0\}.
\]
This compact set contains $\Sep$, and $\Tr\tau\le1$ follows by using
$M=I$. For a product state $\sigma=\bigotimes_\ell\sigma_\ell$, define
$\tau_{\sigma,Z}=\sigma^{1/4}Z\sigma^{1/4}$ for $Z\succeq0$, $\|Z\|_2\le1$.

\begin{lemma}\label{lem:polar}
For $M\succeq0$,
\begin{equation}\label{eq:polar}
 \beta(M)=\max_{\sigma\ \mathrm{product}}\|\sigma^{1/4}M\sigma^{1/4}\|_2
         =\max_{\tau\in\K}\Tr(\tau M).
\end{equation}
The set $\K$ is closed under tensor products across the parties,
and its trace-one elements are exactly the fully separable states.
\end{lemma}
\begin{proof}
Vectorizing the local inputs to $M\otimes\overline M$ gives
\[
 \beta(M)^2=\max_{X=\bigotimes_\ell X_\ell,\ \|X_\ell\|_2=1}
                \Tr(MXMX^\dagger).
\]
By polar decomposition and Hilbert--Schmidt Cauchy--Schwarz,
\[
 \bigl[\Tr(MXMX^\dagger)\bigr]^2
 \le \Tr(M|X|M|X|)\Tr(M|X^\dagger|M|X^\dagger|).
\]
Both absolute values are products. We can therefore take $X=\sqrt\sigma$
for a product state $\sigma$. This proves the first equality.
By Hilbert--Schmidt duality for positive matrices,
$\beta(M)=\max_{\sigma,Z}\Tr(M\tau_{\sigma,Z})$. Thus each generator
belongs to $\K$ and the second equality follows.

In fact $\K$ consists of the positive operators dominated by convex
combinations of the generators. The convex hull is compact, and
subtracting the positive cone gives a closed convex set. Any separating
functional with finite upper bound on this set has a positive
semidefinite coefficient matrix.
Separation of an element of $\K$ would therefore contradict equation~\eqref{eq:polar}.
Products of generators are generators, which proves the claimed closure.

We already have $\Sep\subseteq\K$. Conversely, for $\tau\in\K$
with unit trace and $M\succeq0$, \cref{thm:para_hsep} gives
\[
 1+t\Tr(\tau M)\le\beta(I+tM)
 \le\sqrt{1+2t\hsep(M)+t^2\|M\|_\infty^2}
 \qquad(t>0).
\]
Letting $t\downarrow0$ gives all the support inequalities for $\Sep$,
since any Hermitian separator can be shifted by a scalar identity.
\end{proof}

\subsection{Fidelity to fully separable states}\label{sec:fidelity}
Define the maximum squared fidelity to fully separable states by $\Fsep(\rho)=\max_{\sigma\in\Sep}F(\rho,\sigma)$.

\begin{lemma}\label{lem:fidelity-dual}
For every $k$-party state $\rho$,
\begin{equation}\label{eq:fidelity-dual}
 \Fsep(\rho)=\inf_{X\succ0:\,\hsep(X^{-1})\le1}\Tr(\rho X).
\end{equation}
\end{lemma}
\begin{proof}
We use $2\sqrt{F(\rho,\sigma)}=\inf_{X\succ0}
[\Tr(\rho X)+\Tr(\sigma X^{-1})]$.
The lower bound on the infimum follows from trace norm duality and
Cauchy--Schwarz. For positive definite inputs equality holds at the
positive solution of $X\rho X=\sigma$. Adding $\epsilon I$ to both
inputs and taking a limit gives the general case.

By operator convexity of inversion and compactness of $\Sep$, Sion's
minimax theorem~\cite{Sion} gives
\[
 2\sqrt{\Fsep(\rho)}
 =\inf_{X\succ0}\bigl[\Tr(\rho X)+\hsep(X^{-1})\bigr].
\]
Optimizing over positive scalar multiples of $X$ yields
$\Fsep(\rho)=\inf_{X\succ0}\Tr(\rho X)\hsep(X^{-1})$.
Rescaling to $\hsep(X^{-1})=1$ gives equation~\eqref{eq:fidelity-dual}.
\end{proof}

For bipartite states, $g_\infty=\hsep$ in the proof of \cref{cor:roof}, so $\Fsep=f_\infty$ by equation~\eqref{eq:roof-dual}.

\begin{corollary}\label{cor:fidelity}
For states $\rho_1,\ldots,\rho_m$ shared by the same $k\ge2$ parties,
\[
 \Fsep\Bigl(\bigotimes_i\rho_i\Bigr)\le\prod_i\sqrt{\Fsep(\rho_i)}.
\]
\end{corollary}
\begin{proof}
Let $X_i\succ0$ satisfy $\hsep(X_i^{-1})\le1$. By \cref{thm:para_hsep},
\[
 \hsep\Bigl(\bigotimes_i X_i^{-1/2}\Bigr)
 \le\prod_i\sqrt{\hsep(X_i^{-1})}\le1.
\]
Thus $\bigotimes_i\sqrt{X_i}$ is feasible in equation~\eqref{eq:fidelity-dual}, so
\[
 \Fsep\Bigl(\bigotimes_i\rho_i\Bigr)
 \le\prod_i\Tr(\rho_i\sqrt{X_i})
 \le\prod_i\sqrt{\Tr(\rho_i X_i)}
\]
by Cauchy--Schwarz. Taking the infimum over each $X_i$ proves the claim.
\end{proof}

\subsection{Logarithmic tests and regularization}\label{sec:variational}
A product test also gives information about a state with correlated
marginals. Its logarithm is a sum of local operators, and
multiplicativity of $\beta$ makes the logarithm of the paired bound
additive as well.

For $(\mathcal C,g)=(\Sep,\hsep)$ or $(\K,\beta)$, we compare
$L_g$ from equation~\eqref{eq:log-tests} with
\[
 R_{\mathcal C}(\rho):=\min_{\tau\in\mathcal C}D(\rho\Vert\tau).
\]
Here $R_{\Sep}=\ER$.
On $n$ copies, $\mathcal C$ and $g$ refer to the full grouped spaces.

\begin{lemma}\label{lem:pinch}
For every state $\rho$ on $k$ parties, let $\rho_n=\rho^{\otimes n}$ and
let $D$ be the dimension of a single copy. Then
\[
 R_{\mathcal C}(\rho_n)-\log\binom{n+D^2-1}{D^2-1}
 \le L_g(\rho_n)\le R_{\mathcal C}(\rho_n).
\]
\end{lemma}
\begin{proof}
Optimizing the scale of $M$ and applying Sion's theorem to
$1+\Tr(\rho\log M)-\Tr(\tau M)$ gives
\[
 L_g(\rho)=\min_{\tau\in\mathcal C}\sup_{M\succ0}
       \{\Tr(\rho\log M)-\log\Tr(\tau M)\}.
\]
The expression before rescaling is concave in $M$ and affine in $\tau$.
Diagonalizing $M$ and optimizing its eigenvalues gives the
projective measurement formula~\cite[Lemma~1]{BFT}
\begin{equation}\label{eq:measured-variational}
 L_g(\rho)=\min_{\tau\in\mathcal C}\sup_{\Pi}
 D\bigl(\Pi(\rho)\Vert\Pi(\tau)\bigr),
\end{equation}
where $\Pi(\xi)=(\Tr\Pi_j\xi)_j$ for a projective measurement
$\{\Pi_j\}_j$. Data processing gives the upper bound, also for
subnormalized $\tau$ by rescaling.

Take a minimizing $\tau$ for this last minimization on $n$ copies.
We may average $\tau$ over simultaneous permutations, since
$\mathcal C$ is invariant, $\rho_n$ is unchanged, and the objective
is convex in $\tau$. All powers of the resulting operator lie in the
symmetric subspace of the $n$-fold operator space. Hence the number
$v$ of distinct eigenvalues is at most $\binom{n+D^2-1}{D^2-1}$ by
linear independence of the first $v$ powers starting at the identity.
Pinch $\rho_n$ in the eigenspaces of $\tau$ to obtain $\widehat\rho_n$.
The pinching averages $v$ unitaries and increases entropy by at most
$\log v$. A joint eigenbasis of $\widehat\rho_n$ and $\tau$ therefore gives
\[
 L_g(\rho_n)\ge D(\widehat\rho_n\Vert\tau)
 \ge D(\rho_n\Vert\tau)-\log v\ge R_{\mathcal C}(\rho_n)-\log v .
\]
\end{proof}

Tensor closure makes $R_{\mathcal C}$ subadditive on products.
By \cref{lem:pinch} the following limits exist and satisfy
\begin{equation}\label{eq:B-limit}
 \begin{aligned}
 \ER^\infty(\rho)&=\lim_{n\to\infty}\frac{\ER(\rho^{\otimes n})}{n}
                 =\lim_{n\to\infty}\frac{L_{\hsep}(\rho^{\otimes n})}{n},\\
 B(\rho)&=\lim_{n\to\infty}\frac{R_{\K}(\rho^{\otimes n})}{n}
                 =\lim_{n\to\infty}\frac{L_\beta(\rho^{\otimes n})}{n}.
 \end{aligned}
\end{equation}

\subsection{Additivity and basic properties of \texorpdfstring{$B$}{B}}

\begin{theorem}
\label{thm:joint}
Let $\Omega$ be a joint state of $m$ groups of registers shared by the same $k$ parties, with marginal $\rho_i$ on group $i$.
Grouping the registers by party, we have
\begin{align}\label{eq:comparison-B}
 \begin{gathered}
 B(\Omega)\ge\sum_i B(\rho_i)=B\left(\bigotimes_i\rho_i\right),\\
 \tfrac12\max\{\ER^\infty(\rho),-\log\Fsep(\rho)\}
 \le B(\rho)\le\ER^\infty(\rho)
 \quad\text{for every state $\rho$.}
 \end{gathered}
\end{align}
\end{theorem}
\begin{proof}
Multiplicativity of $\beta$ allows independent positive definite
tests $M_i$ for the marginals, since
\[
 \Tr\Bigl(\Omega\log\bigotimes_i M_i\Bigr)
 -\log\beta\Bigl(\bigotimes_i M_i\Bigr)
 =\sum_i[\Tr(\rho_i\log M_i)-\log\beta(M_i)] .
\]
Thus $L_\beta(\Omega)\ge\sum_i L_\beta(\rho_i)$.
Apply this to $\Omega^{\otimes n}$ regrouped by $i$, divide by $n$, and use equation~\eqref{eq:B-limit}.
On products the reverse inequality follows from tensor closure of $\K$.

Taking $\Omega=\rho^{\otimes n}$ in the inequality for $L_\beta$
and passing to the limit gives $B(\rho)\ge L_\beta(\rho)$.
Applying equation~\eqref{eq:cemi_single} to $\rho^{\otimes n}$ and using
equation~\eqref{eq:B-limit} gives $\tfrac12\ER^\infty(\rho)\le B(\rho)\le\ER^\infty(\rho)$.
For any $X$ feasible in equation~\eqref{eq:fidelity-dual}, taking $M=X^{-1}$ gives
\[
 L_{\hsep}(\rho)\ge-\Tr(\rho\log X)\ge-\log\Tr(\rho X).
\]
Optimizing gives $B\ge L_\beta\ge\tfrac12 L_{\hsep}\ge-\tfrac12\log\Fsep$.
\end{proof}

\pagebreak[2]
\begin{corollary}\label{cor:joint}
For the marginals in \cref{thm:joint},
\begin{equation}\label{eq:joint}
 \ER^\infty(\Omega)\ge B(\Omega)\ge\sum_i B(\rho_i)
 \ge\tfrac12\sum_i\max\{\ER^\infty(\rho_i),-\log\Fsep(\rho_i)\}.
\end{equation}
The factor $1/2$ in $\ER^\infty(\Omega)\ge\tfrac12\sum_i\ER^\infty(\rho_i)$
is optimal for every fixed number of parties $k\ge2$ and marginals
$m\ge2$, even on product states with genuinely $k$-party entangled
marginals (\cref{prop:sharp-ree}).
For $\rho_i=\Omega_{A_iB_i}$, the entanglement of formation $\EF$ and
the entanglement cost $\EC$ satisfy
\begin{equation}\label{eq:comparison}
 \EF(\Omega)\ge\EC(\Omega)\ge\ER^\infty(\Omega)
 \ge B(\Omega)\ge\sum_i B(\rho_i).
\end{equation}
For any multipartite state $\rho$ supported on the range of a projector $P$,
\begin{equation}\label{eq:support-state}
 B(\rho)\ge L_\beta(\rho)\ge-\log\beta(P)\ge-\tfrac12\log\hsep(P).
\end{equation}
\end{corollary}
\begin{proof}
Apply equation~\eqref{eq:comparison-B} to $\Omega$ and its marginals and use strong superadditivity to obtain inequality~\eqref{eq:joint}.
Convexity of $\ER$ and comparison with the Schmidt diagonal state on each pure component give $\ER\le\EF$ by minimizing the average entanglement over pure-state ensembles.
Now use $\ER^\infty\le\EF^\infty=\EC\le\EF$~\cite[Thm.~1]{HHT} in inequality~\eqref{eq:joint}.
For inequality~\eqref{eq:support-state}, use $M=P+\epsilon I$ in equation~\eqref{eq:log-tests}, let $\epsilon\downarrow0$, and apply $\beta(P)^2\le\hsep(P^2)=\hsep(P)$.
\end{proof}

The remaining properties in this subsection specialize to bipartite states, where local classical flags and Schmidt decompositions are available.

\begin{lemma}\label{lem:flags}
For bipartite states, $B$ is invariant under local isometries and nonincreasing
under separable channels. For a local classical flag and a bipartite
pure state it satisfies
\[
 B\Bigl(\sum_j p_j\pr j\otimes\rho_j\Bigr)=\sum_j p_jB(\rho_j),
 \qquad B(\pr\psi)=S(\Tr_B\pr\psi).
\]
\end{lemma}
\begin{proof}
If $\Lambda$ has product Kraus operators, then
$\Lambda\otimes\overline\Lambda$ preserves separability across the
two laboratories. Thus $\beta(\Lambda^\dagger M)\le\beta(M)$ and
$\Lambda(\K)\subseteq\K$. Apply data processing to $R_{\K}$ on all
powers. A local isometry has a local channel as left inverse.

For a local direct sum, $\beta(\bigoplus_j M_j)=\max_j\beta(M_j)$.
The doubled test has blocks $M_i\otimes\overline{M_j}$, with product
values at most $\beta(M_i)\beta(M_j)$ by equation~\eqref{eq:list}, and a
diagonal block attains the bound. Let $\zeta$ denote the flagged
state. For each label string in $n$ copies let $n_j$ be its counts.
Use in that block a product of nearly optimal tests for the
$\rho_j^{\otimes n_j}$, each scaled to have paired value one. For
the reverse bound embed a product of minimizing alternatives in
$\K$ in the same block and mix with the original string probabilities.
By the direct sum identity, \cref{lem:polar} and convexity of $\K$,
\[
 \mathbb E\sum_j L_\beta(\rho_j^{\otimes n_j})
 \le L_\beta(\zeta^{\otimes n})
 \le R_{\K}(\zeta^{\otimes n})
 \le\mathbb E\sum_j R_{\K}(\rho_j^{\otimes n_j}).
\]
Zero counts contribute zero. Divide by $n$ and use $n_j/n\to p_j$
and bounded convergence, since a maximally mixed alternative bounds
each term by the logarithm of its dimension.

Finally, for a pure state with Schmidt probabilities $p$, equation~\eqref{eq:comparison} gives $B\le H(p)$.
Keep Schmidt strings of probability at most $e^{-n(H(p)-\epsilon)}$ in $\psi^{\otimes n}$ and normalize.
Their mass $a_n$ tends to one by the law of large
numbers. For the resulting rank-one projector $P_n$, the product rule
for Schmidt probabilities gives
$\beta(P_n)=\hsep(P_n)\le e^{-n(H(p)-\epsilon)}/a_n$.
Measuring $P_n$ against any $\tau\in\K$ yields
$D(\pr{\psi}^{\otimes n}\Vert\tau)\ge
a_n\log(1/\beta(P_n))-\log 2$ by the binary entropy bound.
Divide by $n$ and send $n\to\infty$ and then $\epsilon\downarrow0$.
\end{proof}

\begin{corollary}[Monotonicity on average]\label{cor:B-average}
Let $\{\Lambda_j\}_j$ be a finite bipartite instrument in which each
map admits product Kraus operators. For a state $\rho$, put
$p_j=\Tr\Lambda_j(\rho)$ and $\rho_j=\Lambda_j(\rho)/p_j$ whenever
$p_j>0$. Then
\[
 \sum_{j:p_j>0}p_j B(\rho_j)\le B(\rho).
\]
In particular, $B$ is monotone on average under LOCC.
\end{corollary}
\begin{proof}
Recording the outcome in a classical register $X$ held by Alice gives
the separable channel
$\Lambda(\rho)=\sum_j\pr j_X\otimes\Lambda_j(\rho)$.
The local flag identity and monotonicity in \cref{lem:flags} give
$\sum_{j:p_j>0}p_j B(\rho_j)=B(\Lambda(\rho))\le B(\rho)$.
\end{proof}

\begin{corollary}[Non-lockability]\label{cor:B-nonlocking}
For every state $\omega_{XA_1A_2}$ with $X$ held by the first party, writing $B(XA_1:A_2)_\omega$ for $B$ across the indicated bipartition,
\[
 0\le B(XA_1:A_2)_\omega-B(A_1:A_2)_\omega
 \le I(X:A_1A_2)_\omega\le 2\log\dim X.
\]
\end{corollary}
\begin{proof}
The lower bound follows from \cref{lem:flags} by discarding $X$.
For the upper bound, let $\tau_n$ attain $R_{\K}(\omega_{A_1A_2}^{\otimes n})$.
Since $\omega_X^{\otimes n}$ is local to the first party, tensor closure
(\cref{lem:polar}) gives $\omega_X^{\otimes n}\otimes\tau_n\in\K$
across $X^nA_1^n:A_2^n$. Hence
\[
 \begin{aligned}
 R_{\K}(\omega_{XA_1A_2}^{\otimes n})
 &\le D(\omega_{XA_1A_2}^{\otimes n}\Vert\omega_X^{\otimes n}\otimes\tau_n)\\
 &=n I(X:A_1A_2)_\omega+R_{\K}(\omega_{A_1A_2}^{\otimes n}).
 \end{aligned}
\]
Divide by $n$ and use equation~\eqref{eq:B-limit} and
$I(X:A_1A_2)_\omega\le 2S(\omega_X)\le 2\log\dim X$.
\end{proof}

\begin{corollary}[Convexity and loss under mixing]\label{cor:B-mixing}
For a finite ensemble $\{p_j,\rho_j\}_j$ of bipartite states with $\rho=\sum_jp_j\rho_j$,
\[
 0\le\sum_jp_j B(\rho_j)-B(\rho)
 \le S(\rho)-\sum_jp_j S(\rho_j)\le H(p).
\]
\end{corollary}
\begin{proof}
Apply \cref{cor:B-nonlocking} to
$\omega_{XA_1A_2}=\sum_jp_j\pr j_X\otimes\rho_j$.
By \cref{lem:flags}, $B(XA_1:A_2)_\omega=\sum_jp_j B(\rho_j)$.
Since $X$ is classical, $I(X:A_1A_2)_\omega=S(\rho)-\sum_jp_jS(\rho_j)
\le H(p)$.
\end{proof}

\begin{corollary}[Asymptotic continuity]\label{cor:B-continuity}
For states $\rho,\sigma$ on $A_1\otimes A_2$, put
$t=\tfrac12\|\rho-\sigma\|_1$ and $d=\min\{\dim A_1,\dim A_2\}$. Then
\[
 |B(\rho)-B(\sigma)|\le t\log d+(1+t)\Hbin\!\left(\frac{t}{1+t}\right),
\]
where $\Hbin(u)=-u\log u-(1-u)\log(1-u)$ is the binary entropy in nats.
\end{corollary}
\begin{proof}
Assume $t>0$ and write $\rho-\sigma=t(\omega_+-\omega_-)$ using
the normalized positive and negative parts. Following the mixing
argument of~\cite[Lemma~7]{Winter16}, consider the two decompositions
\[
 \gamma=\frac{\rho+t\omega_-}{1+t}
        =\frac{\sigma+t\omega_+}{1+t}.
\]
Applying \cref{cor:B-mixing} to each gives
\[
 B(\rho)+tB(\omega_-)-(1+t)\Hbin\!\left(\frac{t}{1+t}\right)
 \le (1+t)B(\gamma)\le B(\sigma)+tB(\omega_+).
\]
By convexity and \cref{lem:flags}, $0\le B(\omega_\pm)\le\log d$.
Interchanging $\rho$ and $\sigma$ gives the other direction.
\end{proof}

\subsection{Comparison with CEMI}\label{sec:compare-cemi}
\begin{corollary}\label{cor:cemi-regularized}
For every multipartite state,
\[
 E_I(\rho)\ge B(\rho)\ge\tfrac12\ER^\infty(\rho).
\]
The factor $1/2$ is optimal for both $B$ and $E_I$, even on bipartite
states (\cref{prop:sharp-ree}), whereas the ratio $E_I/B$ is unbounded
(\cref{prop:flower-separation}).
\end{corollary}
\begin{proof}
Products of extensions give $E_I(\rho^{\otimes n})\le nE_I(\rho)$
because both total correlations are additive on products. By
\cref{lem:cemi_log},
\[
 E_I(\rho)\ge\frac1n E_I(\rho^{\otimes n})
 \ge\frac1n L_\beta(\rho^{\otimes n}).
\]
Use equation~\eqref{eq:B-limit} to pass to the limit, then apply
equation~\eqref{eq:comparison-B}.
\end{proof}

\pagebreak[3]
\begin{corollary}\label{cor:B-monogamy}
For $d\ge4$, let $\rho_{A_1A_2A_3}=\alpha_{d,3}$ be the normalized
projector onto $\bigwedge^3\mathbb C^d$. Then
\[
 B(A_1:A_2A_3)_\rho
 \le \tfrac12\log\frac{3d}{d-2}
 < \log\frac{2d}{d-1}
 = B(A_1:A_2)_\rho+B(A_1:A_3)_\rho .
\]
\end{corollary}
\begin{proof}
Tracing out one particle from a normalized antisymmetric basis vector
on three distinct labels gives weight $1/3$ to each of its three
antisymmetric pairs. Each pair occurs in $d-2$ triples, so
\[
 \rho_{A_1}=I/d,\qquad
 \rho_{A_1A_2}=\rho_{A_1A_3}=\rho_{A_2A_3}
 =\frac{d-2}{3\binom d3}P_{d,2}=\alpha_{d,2}.
\]
By equation~\eqref{eq:support-state},
\cref{cor:cemi-regularized} and the proof of \cref{cor:antisymmetric_multi},
\[
 \tfrac12\log\frac{2d}{d-1}
 =-\log\beta(P_{d,2})\le B(\alpha_{d,2})
 \le E_I(\alpha_{d,2})=\tfrac12\log\frac{2d}{d-1}.
\]
Across $A_1:A_2A_3$, the trivial extension in the definition of CEMI gives
\[
 B(A_1:A_2A_3)_\rho\le E_I(A_1:A_2A_3)_\rho\le\tfrac12 I(A_1:A_2A_3)_\rho
 =\tfrac12\log\frac{d\binom d2}{\binom d3}
 =\tfrac12\log\frac{3d}{d-2}.
\]
The strict inequality follows from $4d(d-2)-3(d-1)^2=(d-3)(d+1)>0$.
\end{proof}

The sharp binary and trace-distance bounds for $B$ and $\ER^\infty$,
together with the tight comparison between $-\log f_2$ and
$\{E_I,B,\ER^\infty\}$, are established in \cref{sec:optimality}
(\cref{thm:unified-opt,cor:sharp-regularized}).

\subsection{Hypothesis testing and key distillation}\label{sec:distill}
We now specialize to bipartite states. The variational limits in
equation~\eqref{eq:B-limit} give $B(\rho)$ direct operational interpretations
in hypothesis testing and in Bell and private-state distillation,
without invoking the generalized quantum Stein lemma.

\begin{lemma}\label{lem:stein}
Fix a bipartite state $\rho$. For a test $0\preceq T_n\preceq I$ on
$n$ copies across $A^n:B^n$, let $p_n=\Tr(\rho^{\otimes n}T_n)$.
\begin{enumerate}
\item For every $0<r<B(\rho)$ there exist tests $0\preceq T_n\preceq I$
with $\beta(T_n)\le e^{-nr}$ for all sufficiently large $n$ and
$1-p_n$ decaying exponentially in $n$.
\item For every $r>B(\rho)$, every sequence of tests with
$\beta(T_n)\le e^{-nr}$ has $p_n$ decaying exponentially in $n$.
\end{enumerate}
\end{lemma}
\begin{proof}
For the direct part, use equation~\eqref{eq:B-limit} to choose a block length
$m$ and $M\succ0$ with $\beta(M)=1$ and
$\mu:=\Tr(\rho^{\otimes m}\log M)>mr$. Measure $\log M$ independently
on $k=\lfloor n/m\rfloor$ blocks and ignore the remaining copies.
Accept when the sum of the outcomes is at least $ka$, where
$mr<a<\mu$. Since the outcomes are bounded and independent under
$\rho^{\otimes n}$, Hoeffding's inequality makes $1-p_n$ decay
exponentially in $n$. By spectral calculus the corresponding test
satisfies $T_n\preceq e^{-ka}M^{\otimes k}\otimes I$, so
equation~\eqref{eq:list} gives $\beta(T_n)\le e^{-ka}\le e^{-nr}$ for all
sufficiently large $n$.

For the strong converse, use equation~\eqref{eq:B-limit} to choose $m$ and
$\tau\in\K$ on $m$ copies with $D(\rho^{\otimes m}\Vert\tau)<mr$.
Mixing in a small multiple of the maximally mixed state $\pi^{\otimes m}$
preserves membership in $\K$ and yields $\tau\succ0$ with the same
strict inequality.
For $\alpha>1$ set the Petz R\'enyi divergence $D_\alpha(U\Vert V)=(\alpha-1)^{-1}\log\Tr(U^\alpha V^{1-\alpha})$.
Since $\tau\succ0$, differentiating at $\alpha=1$ gives
$\lim_{\alpha\downarrow1}D_\alpha(\rho^{\otimes m}\Vert\tau)
=D(\rho^{\otimes m}\Vert\tau)$, so we may fix $\alpha>1$ with
$D_\alpha(\rho^{\otimes m}\Vert\tau)<mr$.

Put $U=\rho^{\otimes n}$ and $V=\tau^{\otimes k}\otimes\pi^{\otimes(n-mk)}$,
where $k=\lfloor n/m\rfloor$. By \cref{lem:polar}, $V\in\K$ on $n$ copies.
The number $v$ of distinct eigenvalues of $V$ grows at most polynomially
in $n$. Pinching $U$ in the eigenspaces of $V$ gives $U'\succeq U/v$.
In a joint eigenbasis of $U'$ and $V$, H\"older's inequality applied
to the diagonal entries of $T_n$ gives
\[
 p_n\le v\Tr(U'T_n)
 \le v\bigl(\Tr(VT_n)\bigr)^{1-1/\alpha}
       \bigl(\Tr[(U')^\alpha V^{1-\alpha}]\bigr)^{1/\alpha}.
\]
Since $x\mapsto x^\alpha$ is convex on $[0,\infty)$, Jensen's inequality
on each eigenspace of $V$ gives
$\Tr[(U')^\alpha V^{1-\alpha}]\le\Tr(U^\alpha V^{1-\alpha})$.
Because $V\in\K$, we have $\Tr(VT_n)\le\beta(T_n)\le e^{-nr}$, while
$D_\alpha(U\Vert V)=k D_\alpha(\rho^{\otimes m}\Vert\tau)+O(1)$.
Hence $\log p_n\le\log v-(1-1/\alpha)[nr-kD_\alpha(\rho^{\otimes m}\Vert\tau)-O(1)]$,
which gives exponential decay of $p_n$.
\end{proof}

Call a bipartite channel $\Lambda$ \emph{pair-separability preserving}
if $\Lambda\otimes\overline\Lambda$ preserves separability across the
two laboratories. Every separable channel, and in particular every
LOCC channel, has this property. For any $P\succeq0$,
\begin{equation}\label{eq:pair-sep-monotone}
 \beta(\Lambda^\dagger P)^2
 =\hsep\bigl((\Lambda\otimes\overline\Lambda)^\dagger(P\otimes\overline P)\bigr)
 \le\hsep(P\otimes\overline P)=\beta(P)^2 .
\end{equation}
A \emph{private state} of key dimension $d$ has the form $\gamma_d=U(\Phi_d^+\otimes\theta)U^\dagger$,
where $\theta$ is a shield state and $U$ is a twisting unitary on the
shield controlled by the key registers; its privacy test~\cite{WTB}
is $P=U(\Phi_d^+\otimes I)U^\dagger$.

\begin{corollary}\label{cor:distill-converse}
Let $\Lambda_n$ be pair-separability preserving channels (for instance,
LOCC protocols) and let $\gamma_{d_n}$ be private states of key dimension
$d_n$ (in particular, Bell states $\Phi_{d_n}^+$). If
$\liminf_{n\to\infty}n^{-1}\log d_n>B(\rho)$, then the squared fidelity
$F(\Lambda_n(\rho^{\otimes n}),\gamma_{d_n})$ decays exponentially in $n$,
uniformly in the shield dimensions. In particular, the LOCC distillable
entanglement and distillable key satisfy
\[
 E_{\mathrm D}^{\mathrm{LOCC}}(\rho)
 \le K_{\mathrm D}^{\mathrm{LOCC}}(\rho)
 \le B(\rho)\le \ER^\infty(\rho).
\]
\end{corollary}
\begin{proof}
For a privacy test $P=U(\Phi_d^+\otimes I)U^\dagger$ and any unit product
vector $\ket{x}\otimes\ket{y}$ with $\ket{x}=\sum_j\ket j\otimes\ket{a_j}$
and $\ket{y}=\sum_j\ket j\otimes\ket{b_j}$, writing $U_{jj}$ for the
shield block on $\ket{jj}$ gives
\[
 \mel{x\otimes y}{P}{x\otimes y}
 =\frac1d\Bigl\|\sum_{j=1}^d U_{jj}^\dagger(\ket{a_j}\otimes\ket{b_j})\Bigr\|^2
 \le\frac1d\Bigl(\sum_{j=1}^d\|a_j\|\|b_j\|\Bigr)^2\le\frac1d ,
\]
with equality when only one key label is populated. Since
$P\otimes\overline P$ is a privacy test of key dimension $d^2$,
we obtain $\beta(P)=1/d$.
Set $T_n=\Lambda_n^\dagger(P_n)$ for the privacy test $P_n$ of $\gamma_{d_n}$.
By equation~\eqref{eq:pair-sep-monotone}, $\beta(T_n)\le\beta(P_n)=1/d_n$.
Since $\Tr(P_n\gamma_{d_n})=1$,
data processing of fidelity under the binary measurement $\{P_n,I-P_n\}$
gives $F(\Lambda_n(\rho^{\otimes n}),\gamma_{d_n})
\le\Tr(P_n\Lambda_n(\rho^{\otimes n}))=\Tr(\rho^{\otimes n}T_n)$,
which decays exponentially by \cref{lem:stein}.
\end{proof}

\begin{proposition}\label{prop:distill-rate}
Under pair-separability preserving channels, the optimal asymptotic
rate of Bell distillation from $\rho$ equals $B(\rho)$ in nats per copy.
The same holds for private-state distillation.
\end{proposition}
\begin{proof}
The converse is \cref{cor:distill-converse}. If $B(\rho)=0$, the claim
follows immediately from this converse. Otherwise, fix $0<r<s<B(\rho)$
and let $d=\lfloor e^{nr}\rfloor$. For all sufficiently
large $n$, \cref{lem:stein} gives a test $0\preceq T_n\preceq I$ with
$\beta(T_n)\le e^{-ns}\le1/(8d)$ and $1-\Tr(\rho^{\otimes n}T_n)$
exponentially small. For $x\in[0,1]$ define the isotropic state
\[
 J_x=x\Phi_d^++(1-x)\frac{I-\Phi_d^+}{d^2-1}.
\]
Both $J_0$ and $J_{1/d}$ are separable, being the $V\otimes\overline V$-twirls
of $\pr{12}$ and $\pr{11}$ over Haar unitaries $V$. Define the channel
\[
 \Lambda_n(\omega)=\Tr(T_n\omega)\Phi_d^++\bigl(1-\Tr(T_n\omega)\bigr)J_c,
 \qquad c=\frac{1}{4d}.
\]
Then $F(\Lambda_n(\rho^{\otimes n}),\Phi_d^+)\ge\Tr(T_n\rho^{\otimes n})\to1$
exponentially fast.

To verify that $\Lambda_n$ is pair-separability preserving, take any
input $\sigma$ separable across $A^nA'^n:B^nB'^n$ and let $a,b\in\{0,1\}$
be the outcomes of measuring $\{T_n,I-T_n\}$ and $\{\overline{T_n},I-\overline{T_n}\}$.
Then $\Pr(a=1),\Pr(b=1)\le\hsep(T_n)\le\beta(T_n)\le1/(8d)$ and
$\Pr(a=1,b=1)\le\beta(T_n)^2\le1/(64d^2)$. Conditioned on $(a,b)$,
the two outputs are independent isotropic states with Bell weights
$c+(1-c)a$ and $c+(1-c)b$. Their marginal Bell probabilities $u,v$ and
joint Bell probability $w$ therefore satisfy
\[
 \frac{1}{4d}\le u,v\le\frac{3}{8d},\qquad
 0\le w\le c^2+\frac{2c}{8d}+\frac{1}{64d^2}=\frac{9}{64d^2}.
\]
Any convex combination of products of two isotropic states is determined
by $(u,v,w)$, and expands on $J_{i/d}\otimes J_{j/d}$ ($i,j\in\{0,1\}$)
with coefficients
\[
 d^2w,\qquad du-d^2w,\qquad dv-d^2w,\qquad 1-du-dv+d^2w .
\]
All four are nonnegative and sum to one, so $(\Lambda_n\otimes\overline{\Lambda_n})(\sigma)$
is separable. Since $\Phi_d^+$ is a private state with trivial shield, the
same rate is achievable for private states.
\end{proof}

\section{Random real projectors and optimality}\label{sec:optimality}

The antisymmetric projector proves sharpness of the exponent $1/2$ only at single-copy separable value $s=1/2$.
To establish sharpness at every prescribed $s\in(0,1)$, we adapt the random-subspace construction of Hayden and Winter~\cite{HW08} for conjugate channel pairs.
As in the study of random orthogonal channels by Fukuda and Nechita~\cite{FN18}, we use real subspaces so that conjugate pairing gives two copies of the same test.

Specifically, we construct real orthogonal projectors $P_d$ on $\mathbb C^d\otimes\mathbb C^d$ of relative rank $q_d=\Tr(P_d)/d^2\to s$ whose squared overlap with every unit vector of Schmidt rank at most $\lfloor d^{1/4}\rfloor$ is bounded above by $s$.
Because $P_d$ is real symmetric, two copies $P_d^{\otimes2}$ accept the product of local maximally entangled states with probability $q_d$, giving $q_d\le\hsep(P_d^{\otimes2})\le\hsep(P_d)\le s$.
Adding a vanishing multiple of $I-P_d$ fixes the separable value at $s$ and yields simultaneous sharp examples for threshold repetition and for the lower bounds on $L_\beta$, $B$, $E_I$, and $\ER^\infty$, while the Stinespring channels of $P_d$ rule out universal weak-multiplicativity exponents above $1/2$ in \cref{thm:moments} for every $1<p\le\infty$.

\subsection{Random real projectors}

\begin{lemma}\label{lem:real-proj}
Fix $s\in(0,1)$. For each $d\ge2$, set $D=d^2$, $u=d^{-1/4}$,
$r=\lfloor(s-2u)D\rfloor$, $q_d=r/D$ and $\ell=\lfloor d^{1/4}\rfloor$.
For all sufficiently large $d$, there exists a real orthogonal projector
$P_d$ of rank $r$ on $\mathbb C^d\otimes\mathbb C^d$ such that
\begin{equation}\label{eq:real-proj}
 q_d\le\hsep(P_d)\le
 \max_{\|v\|=1,\,\operatorname{SR}(v)\le\ell}\mel{v}{P_d}{v}\le s,
 \qquad q_d\to s,
\end{equation}
where $\operatorname{SR}(v)$ denotes the complex Schmidt rank of $\ket v$.
\end{lemma}
\begin{proof}
The lower bound $\hsep(P_d)\ge\Tr(P_d)/D=q_d$ holds for every rank-$r$
projector by testing the maximally mixed product state.

For the upper bound, let $P_d$ project onto a Haar-random real
$r$-dimensional subspace of $\mathbb R^D\subset\mathbb C^D$.
For a fixed real unit vector $v\in\mathbb R^D$, $\mel{v}{P_d}{v}$ has
the distribution of $U/(U+V)$, where $U\sim\chi^2_r$ and
$V\sim\chi^2_{D-r}$ are independent. For $q_d<w<1$, taking the
exponential moment of $(1-w)U-wV$ at $\lambda=(w-q_d)/[2w(1-w)]$ yields
\[
 \Pr\{\mel{v}{P_d}{v}\ge w\}
 \le\bigl(1-2\lambda(1-w)\bigr)^{-r/2}(1+2\lambda w)^{-(D-r)/2}
 =e^{-(D/2)D_{\mathrm{bin}}(q_d\Vert w)}
 \le e^{-D(w-q_d)^2}.
\]
For a complex unit vector $v=a+ib$ ($a,b\in\mathbb R^D$), since $P_d$
is real symmetric, $\mel{v}{P_d}{v}=\mel{a}{P_d}{a}+\mel{b}{P_d}{b}$
is a convex combination of the values on the normalized real and
imaginary parts, so $\Pr\{\mel{v}{P_d}{v}\ge w\}\le 2e^{-D(w-q_d)^2}$.

Every unit vector $\ket v$ with $\operatorname{SR}(v)\le\ell$ admits a
Schmidt decomposition $\sum_{j=1}^\ell c_j\ket{a_j}\otimes\ket{b_j}$
with unit vectors $a_j,b_j\in\mathbb C^d$ and $\|c\|_2=1$ (hence
$\|c\|_1\le\sqrt\ell$). Covering the $2\ell$ unit spheres in
$\mathbb C^d$ and the unit sphere in $\mathbb C^\ell$ by nets of
Euclidean radius $d^{-2}$ and choosing one actual unit vector per
nonempty cell yields a net $\mathcal V_d$ of unit vectors such that
every $\ket v$ with $\operatorname{SR}(v)\le\ell$ lies within distance
$6\sqrt\ell\,d^{-2}=o(u)$ of some $\ket{v'}\in\mathcal V_d$, while
$\log|\mathcal V_d|=O(d\ell\log d)=O(d^{5/4}\log d)=o(Du^2)$.
Taking a union bound over $\mathcal V_d$ at $w=q_d+u$ and using
$|\mel{v}{P_d}{v}-\mel{v'}{P_d}{v'}|\le2\|v-v'\|$ gives equation~\eqref{eq:real-proj}
for all sufficiently large $d$.
\end{proof}

\subsection{Optimal threshold repetition exponent}\label{sec:opt-threshold}

Fix $k\ge2$ and $0<s<x\le1$. Let $P_n^*(s,x)$ be the supremum of
$\Pr\{N\ge nx\}$ over $k$-party effects $M$ with $\hsep(M)=s$
and inputs fully separable across the $k$ parties, allowing arbitrary
finite local dimensions. Here $N$ counts the successes of $n$ copies of $M$.

\begin{corollary}\label{prop:opt-threshold}
For every fixed $k\ge2$ and $0<s<x\le1$,
\begin{equation}\label{eq:opt-threshold}
 \lim_{n\to\infty}-\frac1n\log P_n^*(s,x)
 =\frac12 D_{\mathrm{bin}}(x\Vert s).
\end{equation}
The same limit holds for heterogeneous tests of average separable
value $s$.
\end{corollary}
\begin{proof}
Inequality \eqref{eq:tail} gives $\liminf_{n\to\infty}-n^{-1}\log P_n^*(s,x)
\ge\tfrac12 D_{\mathrm{bin}}(x\Vert s)$. For the reverse bound, take
$P_d$ from \cref{lem:real-proj}, write $h_d=\hsep(P_d)\in[q_d,s]$ and
$\eta_d=(s-h_d)/(1-h_d)\to0$, and set $M_d=P_d+\eta_d(I-P_d)$. Then
$0\preceq M_d\preceq I$ and $\hsep(M_d)=s$.

On two copies of $M_d$, let Alice and Bob each prepare $\ket{\phi_d}$ on their own two registers. This is a product state across $A^2:B^2$.
Since $M_d$ is real symmetric, the probability that both tests pass is
\[
 b_d:=\frac{\Tr(M_d^2)}{D}=q_d+(1-q_d)\eta_d^2\longrightarrow s .
\]
For $n=2m$, preparing $m$ independent such pairs passes at least $2mx$
tests whenever at least $\lceil mx\rceil$ pairs pass both tests. Letting
$d\to\infty$ at fixed $m$ gives
$P_{2m}^*(s,x)\ge\Pr\{\mathrm{Bin}(m,s)\ge\lceil mx\rceil\}$.
For $n=2m+1$, appending one optimal single-copy product input (passing
with probability $s$) gives
$P_{2m+1}^*(s,x)\ge s\Pr\{\mathrm{Bin}(m,s)\ge\lceil mx\rceil\}$, since
$2\lceil mx\rceil+1\ge(2m+1)x$. By Stirling's formula (and directly
$s^m$ when $x=1$), both even and odd subsequences satisfy
$\limsup_{n\to\infty}-n^{-1}\log P_n^*(s,x)\le\tfrac12 D_{\mathrm{bin}}(x\Vert s)$.
Appending trivial parties extends the lower bound to any $k\ge2$.
The heterogeneous case follows because equation~\eqref{eq:tail} only uses
the average separable value, and identical tests are admissible.
\end{proof}

\subsection{Upper bound on the optimal channel exponents}\label{sec:opt-channel}

\begin{corollary}\label{prop:opt-channel}
For every $1<p\le\infty$, the optimal universal weak multiplicativity
exponent $c_p^*$ in equation~\eqref{eq:norm-list} satisfies $c_p^*\le1/2$,
already for two copies of a single channel. In particular,
$c_p^*=1/2$ at every integer $p\ge2$ and at $p=\infty$, while
$\alpha_p\le c_p^*\le1/2$ for all non-integer $p>1$.
\end{corollary}
\begin{proof}
Fix $0<s<1$, take $P_d$ from \cref{lem:real-proj}, and let $\N_d$ be the channel
whose Stinespring isometry $V_d$ has range projector $P_d$. For every
unit vector $\ket\psi\in\operatorname{ran}P_d$, the sum of its $\ell$
largest Schmidt probabilities equals its maximum squared overlap with a
vector of Schmidt rank at most $\ell$, hence is at most $s$ by
equation~\eqref{eq:real-proj}. Every remaining Schmidt probability is at most
$(\ell+1)^{-1}$. Thus for every fixed $1<p<\infty$,
\[
 \|\Tr_E\pr\psi\|_p^p\le s^p+(\ell+1)^{1-p},
 \qquad \nu_p(\N_d)\ge\nu_\infty(\N_d)=\hsep(P_d)\ge q_d,
\]
so $\nu_p(\N_d)\to s$, and at $p=\infty$ we have directly
$q_d\le\nu_\infty(\N_d)=\hsep(P_d)\le s$, hence $\nu_\infty(\N_d)\to s$.
Since $P_d$ is real, the two-copy input from the proof of
\cref{prop:opt-threshold} passes both $P_d$ tests with probability
$\Tr(P_d^2)/d^2=q_d$. Thus
$\nu_p(\N_d^{\otimes2})\ge\nu_\infty(\N_d^{\otimes2})=\hsep(P_d^{\otimes2})\ge q_d\to s$.
Any universal exponent $c$ in equation~\eqref{eq:norm-list} must satisfy
$\nu_p(\N_d^{\otimes2})\le\nu_p(\N_d)^{2c}$.
Letting $d\to\infty$ gives $s\le s^{2c}$, hence $c\le1/2$.
The lower bound $c_p^*\ge\alpha_p$ follows from equation~\eqref{eq:norm-list}, with
$\alpha_p=1/2$ at integer orders $p\ge2$ and at infinity.
\end{proof}

\subsection{Optimality of the entanglement bounds}\label{sec:opt-entanglement}

Two entropy bounds will also be used in \cref{sec:opt-unified}.
For any bipartite state $\gamma$ of total dimension $D$, the trivial
extension in the definition of CEMI and \cref{cor:cemi-regularized} give
\begin{equation}\label{eq:cemi-trivial-upper}
 2L_\beta(\gamma)\le 2B(\gamma)\le 2E_I(\gamma)
 \le I(A:B)_\gamma\le\log D-S(\gamma).
\end{equation}
For $\gamma$ real in a product basis, additivity on identical
copies and~\cite[Thm.~3]{SLR26} give
\begin{equation}\label{eq:ree-real-upper}
 2\ER^\infty(\gamma)=\ER^\infty(\gamma\otimes\overline\gamma)
 \le\log D-S(\gamma).
\end{equation}

\begin{corollary}\label{cor:sharp-regularized}
For every bipartite state $\rho$ and each $Q\in\{E_I,B,\ER^\infty\}$,
the entanglement cost bound in \cref{cor:dilution} satisfies
\begin{equation}\label{eq:dilution-ratio}
 -\log f_2(\rho)\le 2L_\beta(\rho)\le 2Q(\rho),\qquad
 \sup_{\rho:\,Q(\rho)>0}\frac{-\log f_2(\rho)}{Q(\rho)}=2.
\end{equation}
\end{corollary}
\begin{proof}
Restricting $Y$ to rank-one projectors in the dual formula for $g_2$ in
the proof of \cref{cor:roof} gives
\[
 g_2(Z)\ge\max_{\|a\|=1}
 \|(\bra a\otimes I)Z(\ket a\otimes I)\|_\infty=\hsep(Z).
\]
Thus every feasible $X$ in equation~\eqref{eq:roof-dual} at $p=2$ satisfies
$\hsep(X^{-1})\le1$. Using $X^{-1}$ in equation~\eqref{eq:log-tests} gives
$-\log\Tr(\rho X)\le-\Tr(\rho\log X)\le L_{\hsep}(\rho)$.
Optimizing over $X$ and applying equation~\eqref{eq:cemi_single} yields
\[
 -\log f_2(\rho)\le L_{\hsep}(\rho)\le 2L_\beta(\rho)\le 2Q(\rho).
\]

For sharpness, fix $0<s<1$ and let $\rho_d=P_d/r$ be the normalized
projector from \cref{lem:real-proj}. Since $S(\rho_d)=\log r$,
equations~\eqref{eq:cemi-trivial-upper} and~\eqref{eq:ree-real-upper} give
$2Q(\rho_d)\le-\log q_d$ for all three choices of $Q$.
Every pure component of $\rho_d$ lies in
$\operatorname{ran}P_d$, so the Schmidt probability estimate in the
proof of \cref{prop:opt-channel} gives
\[
 q_d\le e^{-2Q(\rho_d)}\le f_2(\rho_d)
 \le\sqrt{s^2+(\ell+1)^{-1}}\longrightarrow s .
\]
Since $q_d\to s$, both $-\log f_2(\rho_d)$ and $2Q(\rho_d)$ tend to
$-\log s>0$, proving equation~\eqref{eq:dilution-ratio}.
\end{proof}

\subsection{A common optimal function}\label{sec:opt-unified}

For a test of separable value $s$, we now fix the acceptance probability
$x$ and minimize the entanglement of the input. The resulting function
coincides with the optimal repetition exponent in \cref{prop:opt-threshold}.

\begin{theorem}
\label{thm:unified-opt}
Fix $k\ge2$ and $0<s<x\le1$, allowing arbitrary finite local dimensions.
Let $P_n^*(s,x)$ be the supremum of the probability of passing at least $\lceil nx\rceil$ of $n$ parallel repetitions of a test $M$, over all $k$-party effects $M$ with $\hsep(M)=s$ and all inputs fully separable across the $k$ parties.
For each $Q\in\{L_\beta,B,E_I,\ER^\infty\}$, set
\begin{align}
 Q_\ast(s,x) &=\inf_{\rho,M}\bigl\{Q(\rho):0\preceq M\preceq I,\quad
    \hsep(M)=s,\ \Tr(M\rho)=x\bigr\}. \nonumber
\end{align}
Then
\begin{align}\label{eq:unified-opt}
 \lim_{n\to\infty}-\frac1n\log P_n^*(s,x)
 &= Q_\ast(s,x)
 = \frac12 D_{\mathrm{bin}}(x\Vert s)
 = \frac12\left[x\log\frac{x}{s}+(1-x)\log\frac{1-x}{1-s}\right].
\end{align}
Here $0\log 0=0$.
For $0<\delta<2$,
\begin{align}\label{eq:cemi-exact-faith}
 \inf_{\operatorname{dist}_1(\rho,\Sep)=\delta} Q(\rho)
 &=\frac12\min_{0<s\le1-\delta/2}D_{\mathrm{bin}}(s+\delta/2\Vert s),
 \qquad
 \inf_{\rho\notin\Sep}\frac{Q(\rho)}{\operatorname{dist}_1(\rho,\Sep)^2}
 =\frac14 .
\end{align}
\end{theorem}
\begin{proof}
\Cref{prop:opt-threshold} proves the repetition limit in
equation~\eqref{eq:unified-opt}. For the entanglement quantities,
\cref{lem:cemi_log}, equation~\eqref{eq:binary-lower}, \cref{thm:joint} and
\cref{cor:cemi-regularized} give
$L_\beta\le B\le\min\{E_I,\ER^\infty\}$ and hence the lower bound
$Q_\ast(s,x)\ge\tfrac12 D_{\mathrm{bin}}(x\Vert s)$ for every
$Q\in\{L_\beta,B,E_I,\ER^\infty\}$.

For the reverse bound, take $D=d^2$ and the rank-$r$ projector $P_d$
from \cref{lem:real-proj}.
Use $M_d=P_d+\eta_d(I-P_d)$ with $\hsep(M_d)=s$ and $\eta_d\to0$ as in
\cref{prop:opt-threshold}. For sufficiently large $d$, set $p_d=(x-\eta_d)/(1-\eta_d)\in[0,1]$ and
\[
 \rho_{d,x}=p_d\frac{P_d}{r}+(1-p_d)\frac{I-P_d}{D-r}.
\]
Then $\rho_{d,x}$ is real in a product basis, $\Tr(M_d\rho_{d,x})=x$, and
\[
 \log D-S(\rho_{d,x})=D(\rho_{d,x}\Vert I/D)=D_{\mathrm{bin}}(p_d\Vert q_d)
 \longrightarrow D_{\mathrm{bin}}(x\Vert s).
\]
Thus equations~\eqref{eq:cemi-trivial-upper} and~\eqref{eq:ree-real-upper} give
the matching upper bound $Q_\ast(s,x)\le\tfrac12 D_{\mathrm{bin}}(x\Vert s)$
for all four quantities $Q$. Appending trivial one-dimensional parties
leaves both the test probabilities and all four quantities unchanged,
extending equation~\eqref{eq:unified-opt} to every fixed $k\ge2$.

For $\operatorname{dist}_1(\rho,\Sep)=\delta$, set $a=\delta/2$. A
maximizing effect in equation~\eqref{eq:sep-distance} has $x=s+a$, so
equation~\eqref{eq:unified-opt} gives the lower bound in the first identity of
equation~\eqref{eq:cemi-exact-faith}. The minimum over $0<s\le1-a$ is attained
because $D_{\mathrm{bin}}(s+a\Vert s)\to\infty$ as $s\downarrow0$.
Conversely, choose $s\in(0,1-a]$ attaining the minimum, set $x=s+a$,
and form $\rho_{d,x},M_d$ as above. Since $\Tr(M_d\rho_{d,x})-\hsep(M_d)=a$,
equation~\eqref{eq:sep-distance} gives $\operatorname{dist}_1(\rho_{d,x},\Sep)\ge\delta$.
By continuity along the segment from $I/D$ to $\rho_{d,x}$, there is a real
state $\widetilde\rho_d$ with $\operatorname{dist}_1(\widetilde\rho_d,\Sep)=\delta$.
By convexity of relative entropy,
$\log D-S(\widetilde\rho_d)=D(\widetilde\rho_d\Vert I/D)\le D(\rho_{d,x}\Vert I/D)
\to D_{\mathrm{bin}}(s+a\Vert s)$,
so equations~\eqref{eq:cemi-trivial-upper} and~\eqref{eq:ree-real-upper} give
the reverse inequality in equation~\eqref{eq:cemi-exact-faith}.

Finally, \cref{thm:cemi_faithfulness} and $L_\beta\le Q$ give the lower
bound $1/4$ in the second identity of equation~\eqref{eq:cemi-exact-faith}.
For $0<\delta\le1$, choosing $s=1/2$ in the first identity gives
\[
 \inf_{\operatorname{dist}_1(\rho,\Sep)=\delta}\frac{Q(\rho)}{\delta^2}
 \le\frac{D_{\mathrm{bin}}(1/2+\delta/2\,\Vert\,1/2)}{2\delta^2}
 =\frac14+O(\delta^2),
\]
and letting $\delta\downarrow0$ proves sharpness of $1/4$.
\end{proof}

\section{Discussion and open problems}\label{sec:open}

Pairing multipartite operators or quantum channels with their complex conjugates restores exact multiplicativity for $\hsep$ and for integer-order output norms, controlling parallel repetition, channel output moments, dimension-free CEMI faithfulness, and the additive entanglement measure $B$.
The two sharpest boundaries of the method remain open.

\paragraph{1. Minimum output entropy.}
For $\Lambda=\N\otimes\overline\N$, equation~\eqref{eq:paired-entropy} gives
exact additivity at every integer $p\ge2$ and at $p=\infty$.
At $p=1$, Hastings' conjecture fails even for two copies of $\Lambda$.
In fact, the gap $2s_p(\Lambda)-s_p(\Lambda^{\otimes2})$ can be arbitrarily
large simultaneously for $1\le p\le1+\delta$ (\cref{cor:two-letter}).
It remains open which non-integer orders above $1+\delta$ admit exact
additivity for all conjugate pairs.

For arbitrary channel families,
\cref{thm:moments} gives $\alpha_p\le c_p^*\le1/2$ for $p>1$, with
equality throughout at integer orders and at infinity. For $1<p<2$ our lower
bound $\alpha_p=(p-1)/p$ tends to zero as $p\downarrow1$. The question
is whether $c_p^*=1/2$ for every $p>1$. For each fixed family, this
would give the same bound at $p=1$ by continuity.

\begin{conjecture}[A weak R\'enyi form of Hastings' two-letter conjecture]\label{conj:hastings}
For every quantum channel $\N$ and every integer $n\ge1$,
\[
 s_p\bigl((\N\otimes\overline\N)^{\otimes n}\bigr)
 \ge \frac n2\,s_p(\N\otimes\overline\N)
 \qquad (1\le p\le\infty).
\]
More generally, for every finite family of quantum channels $\N_1,\ldots,\N_m$,
\[
 s_p\Bigl(\bigotimes_{i=1}^m\N_i\Bigr)
 \ge \frac12\sum_{i=1}^m s_p(\N_i)
 \qquad (1\le p\le\infty).
\]
\end{conjecture}

\paragraph{2. Relative entropy of entanglement.}
Our proof of $E_I\ge\tfrac12\ER^\infty$ in \cref{cor:cemi-regularized} factors through the additive measure $B\le\ER^\infty$, and $\EC\ge\ER^\infty$ in \cref{cor:joint} likewise involves regularization.
On the two-qubit amplitude-damping states of \cref{prop:damping-separation}, $\ER^\infty/\ER$ tends to zero and therefore $B/\ER$ tends to zero as well, so a single-copy bound comparing $E_I$ with $\ER$ cannot proceed through $B$.
Whether $\EC$ and $E_I$ nonetheless obey the same bounds with $\ER^\infty$ replaced by single-copy $\ER$ remains open.
A Bell pair gives $\EC/\ER=1$ and the antisymmetric states satisfy $E_I(\alpha_{d,2})/\ER(\alpha_{d,2})\to1/2$, so neither constant could be improved.

\begin{conjecture}[Single-copy relative entropy of entanglement]\label{conj:single-copy-ree}
For every finite-dimensional bipartite state $\rho_{AB}$, let
$\ER(\rho)=\min_{\sigma\in\Sep(A:B)}D(\rho\Vert\sigma)$. Then
\[
 \EC(\rho)\ge\ER(\rho),\qquad E_I(\rho)\ge\tfrac12\ER(\rho).
\]
\end{conjecture}

\section*{Acknowledgments}

The authors also acknowledge the use of Gemini Neon and GPT Astra~6.3
for assistance in exploring ideas, verifying proofs, cross-checking calculations,
and polishing the exposition. The authors take full responsibility for
the correctness of all mathematical results and proofs.

\clearpage
\appendix

\section{Proof of the strip-boundary estimate (\texorpdfstring{\cref*{lem:quarter}}{Lemma \getrefnumber{lem:quarter}})}\label[appendix]{app:cemi}

Let $A=A_1\cdots A_k$ and $X=X_1\cdots X_k$. For a full-rank state
$\omega_{AX}$, set
\[
  \eta:=\omega_X,\qquad
  P:=\bigotimes_{\ell=1}^k\omega_{A_\ell X_\ell},\qquad
  R:=\bigotimes_{\ell=1}^k\omega_{X_\ell}=\Tr_A P.
\]
Since $P$ and $R$ are product states, for every $z\in\mathbb C$ we have
\[
  V(z)=(I_A\otimes R^{-z})P^z
  =\bigotimes_{\ell=1}^k
    \bigl[(I_{A_\ell}\otimes\omega_{X_\ell}^{-z})\omega_{A_\ell X_\ell}^z\bigr].
\]

Let $V=\bigotimes_{\ell=1}^k V_\ell$ be any product operator with
$V_\ell$ acting on $A_\ell X_\ell$. For $M\succeq0$ on $A$, define
a map from operators on $AX$ to operators on $X$ by
\[
  \Theta_M(Z):=\Tr_A\!\left[(M\otimes I_X)VZV^\dagger\right].
\]
Write $\Theta_M^\dagger$ for its Hilbert--Schmidt adjoint and
$\|\Theta_M\|_{2\to2}:=\sup_{\|Z\|_2=1}\|\Theta_M(Z)\|_2$ for the
induced norm. For $V=V(z)$, the trace in \cref{lem:quarter} becomes
\[
  \Tr\!\left[(M\otimes\sqrt\eta)V(z)\sqrt\omega\,V(z)^\dagger\right]
  =\Tr\!\left[\sqrt\eta\,\Theta_M(\sqrt\omega)\right].
\]

\begin{lemma}\label{lem:memory}
For any product operator $V$ and any $M\succeq0$,
\[
  \|\Theta_M\|_{2\to2}\le\beta(M)\|\Theta_I\|_{2\to2}.
\]
\end{lemma}
\begin{proof}
Expand each local operator in the output basis of $A_\ell$,
\[
  V_\ell=\sum_i\ket{i}_{A_\ell}\otimes C_\ell(i),\qquad
  C_\ell(i)\colon A_\ell X_\ell\longrightarrow X_\ell.
\]
For a basis label $p=(p_1,\ldots,p_k)$ of $A$, put
$C_p=\bigotimes_{\ell=1}^k C_\ell(p_\ell)$. The map and its adjoint are
\[
  \Theta_M(Z)=\sum_{p,q}M_{qp}C_p ZC_q^\dagger,\qquad
  \Theta_M^\dagger(W)=\sum_{p,q}\overline{M_{qp}}C_p^\dagger W C_q.
\]
Composing them pairs each entry of $M$ with one of $\overline M$.
\[
  (\Theta_M^\dagger\Theta_M)(Z)=
  \sum_{p,q,p',q'}
  \underbrace{M_{qp}\overline{M_{q'p'}}}_{K_{(q,q'),(p,p')}}
  C_{p'}^\dagger C_p Z C_q^\dagger C_{q'},\qquad K=M\otimes\overline M.
\]
For $r\ge1$ and each party $\ell$, define
$\ket{a_{\ell,r}}\in A_\ell^{\otimes 2r}$ by
\[
  \langle i_1,\ldots,i_{2r}\mid a_{\ell,r}\rangle
  :=\Tr\!\left[C_\ell(i_{2r})^\dagger C_\ell(i_{2r-1})\cdots
         C_\ell(i_2)^\dagger C_\ell(i_1)\right].
\]
Put $\ket{a_r}=\bigotimes_{\ell=1}^k\ket{a_{\ell,r}}$.
Write $\Tr_{\mathrm{HS}}$ for the Hilbert--Schmidt trace of a linear map on the matrix
space. For $Z\mapsto C Z D^\dagger$ it equals $\Tr(C)\overline{\Tr(D)}$.
Applying this identity term by term and factoring each $C_p$ gives
\begin{align*}
  \Tr_{\mathrm{HS}}\!\left[(\Theta_M^\dagger\Theta_M)^r\right]
    &=\mel{a_r}{K^{\otimes r}}{a_r}\\
    &\leq\beta(M)^{2r}\prod_{\ell=1}^k\|a_{\ell,r}\|^2\\
    &=\beta(M)^{2r}\Tr_{\mathrm{HS}}\!\left[(\Theta_I^\dagger\Theta_I)^r\right].
\end{align*}
The inequality uses the product form of $\ket{a_r}$ and
$\hsep(K^{\otimes r})=\beta(M)^{2r}$ from \cref{lem:paired_hsep}.
The last equality is the first identity with $M=I$.
Taking $2r$th roots and letting $r\to\infty$ gives the claim since
$\big(\Tr_{\mathrm{HS}}[(\Theta^\dagger\Theta)^r]\big)^{1/(2r)}\to\|\Theta\|_{2\to2}$.
\end{proof}

\begin{proof}[Proof of \cref{lem:quarter}]
Let $z$ satisfy $\operatorname{Re}z=1/4$ and set $V=V(z)$.
We first show that $\|\Theta_I\|_{2\to2}=1$.
Since $z+\bar z=1/2$ and $\Tr_A P=R$,
\[
  \Theta_I(\sqrt P)=R^{-z}(\Tr_AP)R^{-\bar z}=\sqrt R,\qquad
  \Theta_I^\dagger(\sqrt R)=P^{\bar z}(I_A\otimes R^{-\bar z}\sqrt R\,R^{-z})P^z=\sqrt P.
\]
Thus $S=\Theta_I^\dagger\Theta_I$ preserves positivity and fixes $\sqrt P\succ0$.
Let $L$ be a nonzero Hermitian eigenmatrix for its largest eigenvalue
$\lambda$. Such a choice is possible since $S$ preserves adjoints.
Choose $c>0$ with $-c\sqrt P\preceq L\preceq c\sqrt P$. Applying $S^n$
gives $-c\sqrt P\preceq\lambda^n L\preceq c\sqrt P$ for every $n$.
Hence $\|\Theta_I\|_{2\to2}^2=\lambda=1$. By Cauchy--Schwarz and
\cref{lem:memory},
\[
  \Tr\!\left[\sqrt\eta\,\Theta_M(\sqrt\omega)\right]
  \leq\|\sqrt\eta\|_2\,\|\Theta_M\|_{2\to2}\,\|\sqrt\omega\|_2
  \leq\beta(M). \qedhere
\]
\end{proof}

\begin{remark}[Petz recovery]
For $z\in\mathbb C$, write $\Theta_{M,z}$ for $\Theta_M$ with $V=V(z)$.
For any operator $W$ on $X$,
\[
  \Theta_{M,z}^\dagger(W)=V(z)^\dagger(M\otimes W)V(z)
  =P^{\bar z}\bigl(M\otimes R^{-\bar z}WR^{-z}\bigr)P^z.
\]
Thus $\Theta_{I,1/2}^\dagger$ is the Petz map for $\Tr_A$ with reference
state $P$~\cite[Eq.~(3.4)]{Wilde15Recovery}. For $u_t=(1-it)/2$, $t\in\mathbb R$,
$\Theta_{I,u_t}^\dagger$ is the rotated Petz map with parameter $t/2$
in Wilde's convention~\cite[Eqs.~(3.11)--(3.12)]{Wilde15Recovery}.
The product structure of $P$ and $R$ gives local maps with a common
rotation parameter as in Berta and Tomamichel~\cite[Prop.~8 and
Appendix~A, Eqs.~(165)--(166)]{BT24},
\[
  \mathcal R_t:=\Theta_{I,u_t}^\dagger
  =\bigotimes_{\ell=1}^k\mathcal R^{[t]}_{X_\ell\to A_\ell X_\ell}.
\]
Shifting $u_t$ to the line $\operatorname{Re}z=1/4$ gives
\[
  \Theta_{I,u_t-1/4}^\dagger(W)
  =P^{-1/4}\mathcal R_t\bigl(R^{1/4}WR^{1/4}\bigr)P^{-1/4}.
\]
\end{remark}

\section{Counterexample to Hastings' two-letter conjecture}\label[appendix]{app:hastings}

Regard the Hayden--Winter pair as a single channel $\Lambda=\N\otimes\overline\N$.
For $1<p\le\infty$, exact multiplicativity of $\nu_p$ on powers of $\Lambda$ is equivalent to additivity of $s_p$ on those powers.
By equation~\eqref{eq:moment-pair}, for every channel $\N$ we have
\[ s_p(\Lambda^{\otimes n})=n\,s_p(\Lambda)
 \qquad(n\ge1,\quad p=2,3,\ldots,\infty), \]
as recorded in equation~\eqref{eq:paired-entropy}.
Hastings' conjecture asks whether equation~\eqref{eq:paired-entropy} extends to
$p=1$~\cite{FN18}. At this endpoint $\nu_1(\Lambda)=1$
for every channel, and the entropy is determined by the right derivative
\[
 s_1(\Lambda)=-\left.\frac{d}{dp}\log\nu_p(\Lambda)\right|_{p=1^+},
\]
since the output R\'enyi entropies converge uniformly to the von Neumann
entropy in fixed dimension as $p\downarrow1$. Thus exact multiplicativity
along any sequence of orders decreasing to one would suffice. Wang's
construction gives counterexamples throughout an interval containing one.
Write $\chi$ for the maximum Holevo information over input ensembles.

\begin{corollary}\label{cor:two-letter}
There is an absolute $0<\delta<1$ such that for every integer $g\ge1$
there is a finite-dimensional channel $\N=\overline\N$ for which
$\Lambda=\N\otimes\overline\N$ satisfies
\[
 2s_p(\Lambda)-s_p(\Lambda^{\otimes2})\ge 8g\log 2
 \qquad(1\le p\le1+\delta).
\]
For the Weyl extension $\widetilde\N$ of this channel,
the pair $\widehat\Lambda=\widetilde\N\otimes\overline{\widetilde\N}$
satisfies
\[
 \chi(\widehat\Lambda^{\otimes2})-2\chi(\widehat\Lambda)\ge 8g\log 2.
\]
\end{corollary}
\begin{proof}
Take the auxiliary channel $E$ in Wang's proof of
Theorem~1~\cite[Sec.~II, Eqs.~(3)--(4)]{WangDelay} with $N=\Delta=2$,
so that the two blocklengths are $2$ and $4$. Converting bits to nats
gives, for some integer $t$,
\[
 s_{1+\delta}(E^{\otimes2})\ge 2t\log 2,\qquad
 s_0(E^{\otimes4})\le (4t-8g)\log 2,
\]
where $s_0$ is the logarithm of the minimum output rank. One branch
of $E$ prepares the maximally mixed state of rank $2^t$. Using it
twice gives the matching upper bound at every order. By monotonicity
of R\'enyi entropy in its order, for $1\le p\le1+\delta$ we obtain
\[
 s_p(E^{\otimes2})=2t\log 2,\qquad
 s_p(E^{\otimes4})\le(4t-8g)\log 2.
\]

It remains to check that $E=\overline E$. Write $J(X)$ for the Choi
matrix of a channel $X$. In Wang's construction~\cite[Secs.~III.A and III.C]{WangDelay},
let $q$ denote the prime dimension of the control register. Each
$X\in\{P,Q\}$ measures this register in the Fourier basis
$(f_r)_{r\in\mathbb Z_q}$ and applies $X_r$ on outcome
$r\ne0$. Outcome zero selects a nonzero label uniformly. Thus
\[
 J(X)=\sum_{r\ne0}
 \left(\pr{f_r}+\frac{\pr{f_0}}{q-1}\right)^{\!T}\otimes J(X_r).
\]
Only the Weyl phases in $X_r$ depend on $r$, so
$\overline{X_r}=X_{-r}$. Since $\bar f_r=f_{-r}$, conjugation
permutes the summands and $J(X)$ is real. The direct sum
measurement, maximally mixed ancillas and zero padding used to form
$E$ preserve this property. Taking $\N=E$ gives
$\Lambda=E^{\otimes2}$ and $\Lambda^{\otimes2}=E^{\otimes4}$.

Following Shor~\cite{Shor}, extend $E$ by a classical input
label $(a,b)$ choosing a Weyl unitary $X^aZ^b$ on its $d$-dimensional
output, where $X$ and $Z$ are the cyclic shift and phase operators.
Apply the unitary and discard the label. The resulting channel
$\widetilde E$ satisfies
\[
 \chi(\widetilde E^{\otimes n})=n\log d-s_1(E^{\otimes n}).
\]
Indeed, each output is a mixture of unitary conjugates of outputs of
$E^{\otimes n}$, so its entropy is at least $s_1(E^{\otimes n})$.
An entropy-minimizing input with independent uniform Weyl labels as
messages attains the bound, since the average output is maximally mixed.
As $E=\overline E$, conjugation just relabels $(a,b)$ as $(a,-b)$.
The cases $n=2,4$ therefore give
\[
 \chi(\widehat\Lambda^{\otimes2})-2\chi(\widehat\Lambda)
 =2s_1(\Lambda)-s_1(\Lambda^{\otimes2})\ge 8g\log 2. \qedhere
\]
\end{proof}

For $1<p\le1+\delta$ the same example gives
$\nu_p(\Lambda^{\otimes2})/\nu_p(\Lambda)^2\ge 2^{8g(p-1)/p}>1$.
The weak bound in equation~\eqref{eq:norm-list} still holds in this range.

\section{Sharp constants and separations for entanglement measures}\label[appendix]{app:ratios}

For the measures $X$ and $Y$ in \cref{tab:ratios}, we use
\[
 c(X,Y)=\inf_{\rho\notin\Sep}\frac{X(\rho)}{Y(\rho)},\qquad
 \sup_{\rho\notin\Sep}\frac{X(\rho)}{Y(\rho)}=\frac{1}{c(Y,X)} .
\]
We allow all finite dimensions and set $1/0=\infty$.
Positivity on entangled states follows from
\cref{thm:unified-opt,cor:joint,cor:cemi-regularized}
and the faithfulness of $E_{\mathrm{sq}}$~\cite[p.~805]{BCY11}.

\begin{table}[!ht]
\centering
\caption{$(\inf,\sup)$ of $X/Y$ (row over column).
Subscripts identify states and superscripts give sources.
Question marks denote open cases, and parenthesized counts tally the labeled infima.}
\label{tab:ratios}
\smallskip
\begingroup
\hypersetup{linkcolor=black}
\newcommand{\ratioUnknown}{\hyperref[conj:single-copy-ree]{\textcolor{red!80!black}{\text{\bfseries ?}}}}
\newcommand{\rt}[2]{\ensuremath{(#1,\,#2)}}
\newcommand{\rf}[1]{_{\hyperref[prop:flower-separation]{\mathsf F}}^{\mathrm{#1}}}
\newcommand{\ra}[1]{_{\hyperref[app:anti]{\mathsf A}}^{\mathrm{#1}}}
\newcommand{\rw}{_{\hyperref[prop:wang-separation]{\mathsf W}}^{\dagger}}
\newcommand{\rd}{_{\hyperref[prop:damping-separation]{\mathsf D}}^{\star}}
\newcommand{\rv}{_{\hyperref[prop:sharp-ree]{\mathsf V}}^{\star}}
\renewcommand{\arraystretch}{1.56}
\begin{tabular*}{\linewidth}{@{\extracolsep{\fill}}l*{6}{c}@{}}
\toprule
$X/Y$ & $B$ & $E_I$ & $\EC$ & $E_{\mathrm{sq}}$ & $\ER^\infty$ & $\ER$\\
\midrule
$B$ & \rt{1}{1} & \rt{0\rf{\dagger}}{1} & \rt{0\rf{\dagger}}{1} &
 \rt{0\rf{\dagger}}{\infty\ra{\dagger}} & \rt{{\tfrac{1}{2}}\rv}{1} & \rt{0\rd}{1}\\
$E_I$ & \rt{1}{\infty\rf{\dagger}} & \rt{1}{1} & \rt{0\rw}{1} &
 \rt{1}{\infty\ra{d}} & \rt{{\tfrac{1}{2}}\rv}{\infty\rf{\dagger}} & \rt{\ratioUnknown}{\infty\rf{\dagger}}\\
$\EC$ & \rt{1}{\infty\rf{\dagger}} & \rt{1}{\infty\rw} & \rt{1}{1} &
 \rt{1}{\infty\ra{c}} & \rt{1}{\infty\rf{a}} & \rt{\ratioUnknown}{\infty\rf{\dagger}}\\
$E_{\mathrm{sq}}$ & \rt{0\ra{\dagger}}{\infty\rf{\dagger}} & \rt{0\ra{d}}{1} & \rt{0\ra{c}}{1} &
 \rt{1}{1} & \rt{0\ra{b}}{\infty\rf{b}} & \rt{0\ra{\dagger}}{\infty\rf{a}}\\
$\ER^\infty$ & \rt{1}{2\rv} & \rt{0\rf{\dagger}}{2\rv} & \rt{0\rf{a}}{1} &
 \rt{0\rf{b}}{\infty\ra{b}} & \rt{1}{1} & \rt{0\rd}{1}\\
$\ER$ & \rt{1}{\infty\rd} & \rt{0\rf{\dagger}}{\ratioUnknown} & \rt{0\rf{\dagger}}{\ratioUnknown} &
 \rt{0\rf{a}}{\infty\ra{\dagger}} & \rt{1}{\infty\rd} & \rt{1}{1}\\
\bottomrule
\end{tabular*}
\endgroup
\par\smallskip
{\footnotesize
\begin{tabular*}{\linewidth}{@{\extracolsep{\fill}}ccccc@{}}
$\mathsf A$~antisymmetric & $\mathsf D$~amplitude damping & $\mathsf F$~flower & $\mathsf V$~cubic Weyl & $\mathsf W$~Wang\\
\cite{CSW12} & \cite{Pir26} & \cite{CW05Lock,YHW07} & \cite{SLR26} & \cite{WangCost26}
\end{tabular*}\par\smallskip
\makebox[\linewidth]{%
 $\star$~New construction or limit (4)\hfill
 $\dagger$~Adapted examples (9)\hfill
 $\mathrm{a}$--$\mathrm{d}$~Explicit in the literature (6)}\par
\makebox[\linewidth]{%
 $\mathrm{a}$~\cite{LW14}\hfill
 $\mathrm{b}$~\cite[p.~412]{CSW12}\hfill
 $\mathrm{c}$~\cite{CSW12,LR24}\hfill
 $\mathrm{d}$~\cite{QHG26,Yang26}}\par}
\end{table}

\noindent
All positive lower bounds in the table follow from
\[
 \EC\ge E_I\ge E_{\mathrm{sq}},\qquad
 E_I\ge B\ge\tfrac12\ER^\infty,\qquad
 \min\{\EC,\ER\}\ge\ER^\infty\ge B .
\]
Indeed, convexity and additivity of $E_I$~\cite[Prop.~1 and preceding
discussion]{YHW08} give $E_I\le\EF^\infty=\EC$~\cite[Thm.~1]{HHT}.
The chain rule gives $E_I\ge E_{\mathrm{sq}}$. The remaining inequalities
follow from subadditivity of $\ER$ and
\cref{thm:joint,cor:joint,cor:cemi-regularized}. For a Bell pair, purity gives $E_{\mathrm{sq}}=\log 2$ and
$\EC\le\EF=\log 2$, \cref{lem:flags} gives $B=\log 2$, and Schmidt
dephasing gives $\ER\le\log 2$. Thus all six measures equal $\log 2$,
attaining every endpoint equal to one.

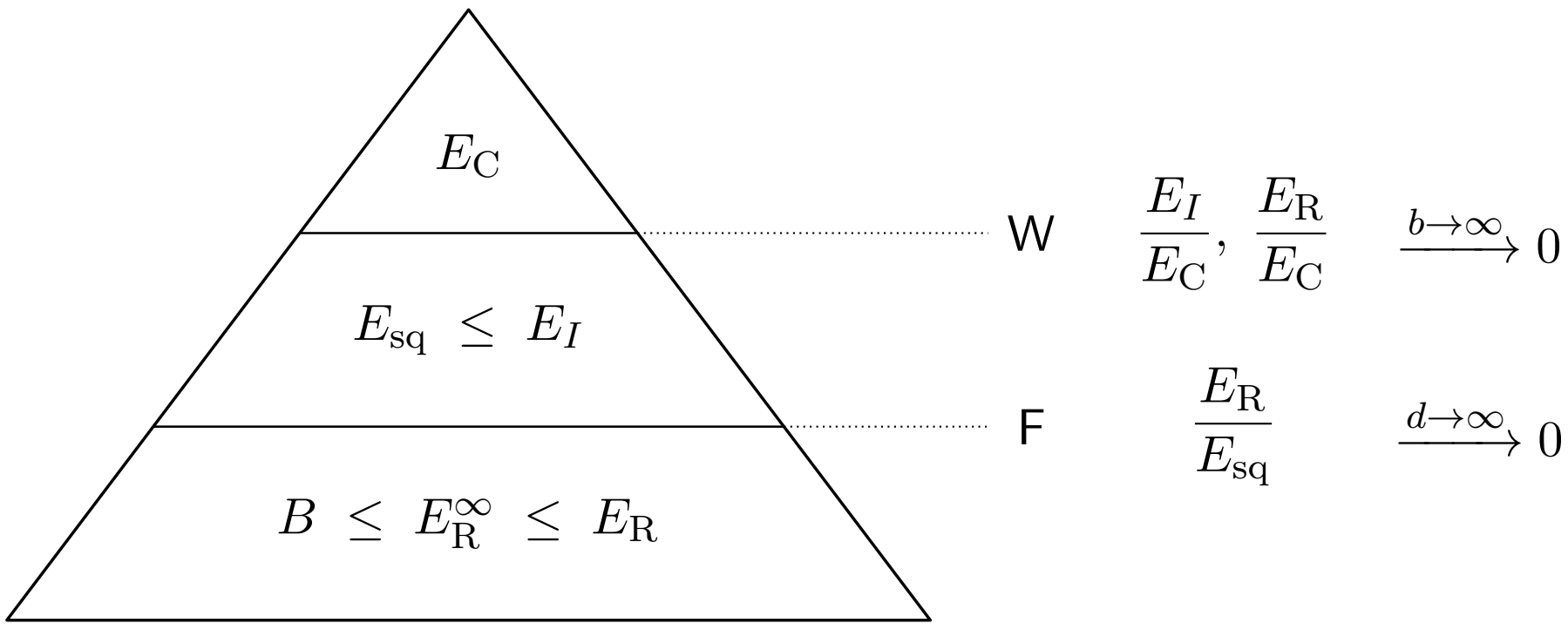
\begin{figure}[!ht]
\centering
\begin{tikzpicture}[x=1.095mm,y=1.13mm,line join=round]
 \draw[line width=.65pt] (-32,0)--(0,41)--(32,0)--cycle;
 \draw[line width=.48pt] (-11.707,26)--(11.707,26)
                         (-21.854,13)--(21.854,13);
 \node at (0,31.2) {$\EC$};
 \node at (0,19.5) {$E_{\mathrm{sq}}\;\le\;E_I$};
 \node at (0,6.5) {$B\;\le\;\ER^\infty\;\le\;\ER$};
 \draw[thin,densely dotted] (11.7,26)--(36,26) (21.85,13)--(36,13);
 \node at (39,26) {$\mathsf W$};
 \node at (39,13) {$\mathsf F$};
 \node at (53,26) {$\displaystyle\frac{E_I}{\EC},\;\frac{\ER}{\EC}$};
 \node at (53,13) {$\displaystyle\frac{\ER}{E_{\mathrm{sq}}}$};
 \node at (70,26) {$\xrightarrow{b\to\infty}0$};
 \node at (70,13) {$\xrightarrow{d\to\infty}0$};
\end{tikzpicture}
\caption{By the inequalities within each level and $E_I\le\EC$, the limits
shown give $c(X,Y)=0$ for any $X$ below the corresponding cut and $Y$ above
it. Wang's states $\omega_b$ give five such ratios and flower states $\rho_d$
give nine, with three in common.}\label{fig:ratio-cuts}
\end{figure}

\clearpage

\begin{proposition}[Wang states]\label{prop:wang-separation}
For every even integer $b\ge6$, Wang's bipartite state
$\omega_b=V_b(I/2^{5b})V_b^\dagger$ satisfies
\[
 \EC(\omega_b)\ge \frac{b}{1656}\log 2,
 \qquad
 X(\omega_b)\le 4\log 2+\log 3
 \qquad\bigl(X\in\{B,E_I,E_{\mathrm{sq}},\ER^\infty,\ER\}\bigr).
\]
In particular, $c(X,\EC)=0$ for all five measures $X$, establishing the
upper cut in \cref{fig:ratio-cuts}.
\end{proposition}
\begin{proof}
Let $V_b$ be a Stinespring isometry of the channel $P_b$
in~\cite[Lemma~5]{WangCost26}. By~\cite[Eq.~(7) and Appendix~A.2]{WangCost26},
we have, in nats,
\[
 \EC(\omega_b)\ge \frac{b}{1656}\log 2,\qquad
 I(A:B)_{\omega_b}=4\log 2+\log 3 .
\]
All five other measures are at most $I(A:B)$, by taking trivial memories
for $E_I$ and the product of the marginals for $\ER$.
\end{proof}

\begin{proposition}[Flower states]\label{prop:flower-separation}
For every integer $d\ge2$, the $2d\times 2d$ bipartite flower state
$\rho_d$ of Christandl and Winter~\cite{CW05Lock}
satisfies
\[
 \EC(\rho_d)=E_I(\rho_d)=E_{\mathrm{sq}}(\rho_d)=\log 2+\tfrac12\log d,
 \qquad
 B(\rho_d)=\ER^\infty(\rho_d)=\ER(\rho_d)=\log 2.
\]
In particular,
$E_I(\rho_d)/B(\rho_d)=E_I(\rho_d)/\ER^\infty(\rho_d)
=1+\tfrac12\log_2 d\to\infty$,
and $c(X,Y)=0$ for all $X\in\{B,\ER^\infty,\ER\}$ and
$Y\in\{E_{\mathrm{sq}},E_I,\EC\}$, establishing the lower cut in
\cref{fig:ratio-cuts}.
\end{proposition}
\begin{proof}
Let $\rho_d$ be the $AB$ marginal of the purification
of Christandl and Winter~\cite{CW05Lock},
\[
 \ket{\Upsilon_d}_{ABC}
 =\frac1{\sqrt{2d}}\sum_{i=0}^{d-1}\sum_{j=0}^1
 \ket{ij}_A\otimes\ket{ij}_B\otimes(U_j\ket i)_C,
 \qquad U_0=I_d,\quad U_1=F_d ,
\]
where $F_d$ is the discrete Fourier transform. Measuring $C$ in the
computational basis gives pure states with Schmidt probabilities
$1/2$ once and $1/(2d)$ repeated $d$ times. Together
with~\cite{CW05Lock} this gives
\[
 \log 2+\tfrac12\log d
 = E_{\mathrm{sq}}(\rho_d)\le E_I(\rho_d)\le\EC(\rho_d)
 \le\EF(\rho_d)\le\log 2+\tfrac12\log d .
\]
Since $\Tr_{AB}\pr{\Upsilon_d}=I_d/d$, $P=d\rho_d$ is a projector.
Indexing the local basis by $a=(i,j)$ gives $P=\sum_{a,b}Q_{ab}\ket{aa}\bra{bb}$.
Each diagonal entry of $Q\succeq0$ equals $1/2$, so $|Q_{ab}|\le1/2$.
For $P\otimes\overline P$ the coefficient matrix becomes
$Q\otimes\overline Q$. Hence for unit vectors $u,v$,
\[
 \mel{u\otimes v}{P\otimes\overline P}{u\otimes v}
 \le\tfrac14\Big(\sum_{a,a'} |u_{aa'}v_{aa'}|\Big)^2\le\tfrac14 .
\]
Thus $\beta(P)\le1/2$.
Using equation~\eqref{eq:support-state} and the separable state $\sigma_d=(2d)^{-1}\sum_a\pr{aa}$,
\[
 \log 2\le B(\rho_d)\le\ER^\infty(\rho_d)\le\ER(\rho_d)
 \le D(\rho_d\Vert\sigma_d)=\log(2d)-\log d=\log 2 .
\]
This proves both equalities and the lower cut.
\end{proof}

\begin{proposition}[Amplitude-damping states]\label{prop:damping-separation}
For $t\downarrow0$, set $L=\log(1/t)$, $b=L^{-2}$ and $a=1-b-t$. The
two-qubit state
\[
 \rho=\pr v+b\pr{10},\qquad \ket v=\sqrt a\,\ket{00}+\sqrt t\,\ket{11},
\]
satisfies $\ER(\rho)\sim tL$ and $B(\rho)\le\ER^\infty(\rho)=o(tL)$.
In particular, $c(B,\ER)=c(\ER^\infty,\ER)=0$.
\end{proposition}
\begin{proof}
This is Pirandola's amplitude-damping output with $x=b+t$ and
$\gamma=b/(b+t)$. By~\cite[Thm.~8, Eqs.~(E10)--(E13)]{Pir26},
\[
 B(\rho)\le\ER^\infty(\rho)
 = b\log b-(b+t)\log(b+t)-(1-t)\log(1-t)
 \le t\log(1/b)=o(tL).
\]
Put $q=a+t$. Dephasing gives $\ER(\rho)\le q\Hbin(t/q)\sim tL$.
For a minimizing separable $\sigma$, testing $\pr{01}$ gives
$\ER(\rho)\ge-\log(1-\sigma_{01,01})\ge\sigma_{01,01}$.
By Pinsker's inequality $\sigma_{10,10}=b+O(\sqrt{tL})$.
Positivity of the partial transpose now gives
\[
 |\sigma_{00,11}|^2\le\sigma_{01,01}\sigma_{10,10}=o(t).
\]
Compress $\sigma$ to $\operatorname{span}\{\ket{00},\ket{11}\}$ and
normalize to obtain $T$. Write $\lambda$ for its smaller eigenvalue
and $\ket e$ for a corresponding unit eigenvector. Since $T\to\pr{00}$,
the first row of $T\ket e=\lambda\ket e$ gives
$|\langle00|e\rangle|=o(\sqrt t)$, whence $|\langle e|v\rangle|^2\sim t$.
Measuring the block label and retaining the conditional state gives
\[
 \ER(\rho)\ge qD(\pr v/q\Vert T)
 \ge\max\{q\lambda,\,|\langle e|v\rangle|^2\log(1/\lambda)\}.
\]
Hence $0<\lambda=O(tL)$ and $\log(1/\lambda)\ge L-o(L)$.
Thus $\ER(\rho)\sim tL$, and both $B/\ER$ and $\ER^\infty/\ER$ tend to zero.
\end{proof}

\begin{proposition}[Cubic Weyl states and optimal constants for $\ER^\infty$]\label{prop:sharp-ree}
For every fixed $m\ge2$, with $\rho_i=\Omega_{A_iB_i}$,
\begin{equation}\label{eq:sharp-ree}
 \begin{gathered}
   \inf_\Omega\frac{\ER^\infty(\Omega)}{\sum_{i=1}^m \ER^\infty(\rho_i)}
   =\inf_{\rho_1,\ldots,\rho_m}
     \frac{\ER^\infty(\bigotimes_{i=1}^m\rho_i)}{\sum_{i=1}^m \ER^\infty(\rho_i)}
   =\frac12,\\
   \sup_{\rho}\frac{\ER^\infty(\rho)}{B(\rho)}
   =\sup_{\rho}\frac{\ER^\infty(\rho)}{E_I(\rho)}
   =2 .
 \end{gathered}
\end{equation}
All extrema range over finite-dimensional bipartite systems with
positive denominators. Moreover, for every fixed $k\ge2$ and $m\ge2$,
both infima in equation~\eqref{eq:sharp-ree} remain $1/2$ even when restricted to
genuinely $k$-party entangled marginals $\rho_1,\ldots,\rho_m$ (with
$\ER^\infty$ taken relative to fully separable states).
\end{proposition}
\begin{proof}
The bounds in one direction follow from equations~\eqref{eq:joint} and~\eqref{eq:comparison-B} together with \cref{cor:cemi-regularized}. For any
positive definite bipartite operator $T$ of total dimension $D$, put
$\rho=T/\Tr T$, $\mu=\Tr(T)/D$ and $Q=T/\mu=D\rho$. Using $Q^{\otimes n}$
in the variational formula for $L_{\hsep}$ and passing to the limit in
equation~\eqref{eq:B-limit} gives
\[
 \ER^\infty(\rho)\ge \Tr(\rho\log Q)-\log h_\infty(Q)
 =\log D-S(\rho)-\log\frac{h_\infty(T)}{\mu},
\]
while local partial trace and~\cite[Thm.~3]{SLR26} give
$\ER^\infty(\rho)\le\ER^\infty(\rho\otimes\overline\rho)\le\log D-S(\rho)$
(on the joint bipartition $AA':BB'$). Whereas~\cite[Eq.~(125)]{SLR26}
uses $T^2/\Tr(T^2)$, choosing $\rho=T/\Tr T$ for the same operators $T$
forces $\ER^\infty(\rho\otimes\overline\rho)/\ER^\infty(\rho)\to1$.

Specifically, let $j$ run through the positive integers coprime to $6$.
On two systems of dimension $11^{2j}$ each, the Hermitian cubic Weyl
operators $V_j$ of~\cite[Lemmas~2 and~3]{SLR26} satisfy, with
$D_j=11^{4j}$,
\[
 \|V_j\|_\infty\le2,\qquad
 \Tr V_j=\sqrt{D_j},\qquad \Tr V_j^2=D_j .
\]
There also exist $\gamma_j\to0$ such that for every $\ell\ge1$
and every $\sigma$ separable across $A^\ell:B^\ell$,
$|\Tr(\sigma V_j^{\otimes\ell})|\le\gamma_j^\ell$.
Set
\[
 a_j=2+1/j,\quad T_j=a_j I+V_j\succeq I/j,\quad
 \rho_j=\frac{T_j}{\Tr T_j},\quad
 \mu_j=\frac{\Tr T_j}{D_j}=a_j+D_j^{-1/2},
\]
and write $L_j=\log D_j-S(\rho_j)$. In the expansion of $T_j^{\otimes n}$,
each term with $\ell$ copies of $V_j$ tests a separable marginal. The
binomial formula gives $\hsep(T_j^{\otimes n})\le(a_j+\gamma_j)^n$, and
the maximally mixed input gives the lower bound, so
\[
 \mu_j\le h_\infty(T_j)\le a_j+\gamma_j,\qquad
 \log\frac{h_\infty(T_j)}{\mu_j}\longrightarrow0.
\]
Hence $L_j-o(1)\le\ER^\infty(\rho_j)\le\ER^\infty(\rho_j\otimes\overline{\rho_j})\le L_j$.
Now $Q_j=T_j/\mu_j$ has spectrum in $(0,2]$ and trace $D_j$. On this
interval $x\log x-x+1\ge(x-1)^2/4$ by the second derivative bound
$1/x\ge1/2$, whence
\[
 L_j=\frac{\Tr(Q_j\log Q_j)}{D_j}
 \ge\frac{\Tr[(Q_j-I)^2]}{4D_j}
 =\frac{1-D_j^{-1}}{4\mu_j^2}\longrightarrow\frac1{16},
\]
using the two trace identities for $V_j$. In particular
$\liminf_{j\to\infty} L_j\ge 1/16$. By \cref{cor:cemi-regularized} and the trivial
extension,
\begin{equation}\label{eq:weyl-ratios}
 L_j-o(1)\le\ER^\infty(\rho_j)\le 2B(\rho_j)\le 2E_I(\rho_j)
 \le I(A:B)_{\rho_j}\le L_j .
\end{equation}
Thus both $B(\rho_j)/\ER^\infty(\rho_j)$ and
$E_I(\rho_j)/\ER^\infty(\rho_j)$ tend to $1/2$, establishing the two
suprema in equation~\eqref{eq:sharp-ree}.

Since complex conjugation preserves the separable set and relative
entropy, $\ER^\infty(\overline{\rho_j})=\ER^\infty(\rho_j)$, so
\[
 \frac{\ER^\infty(\rho_j\otimes\overline{\rho_j})}
 {\ER^\infty(\rho_j)+\ER^\infty(\overline{\rho_j})}\longrightarrow\frac12 .
\]
These product states suffice for both infima at $m=2$, and appending
$m-2$ separable pairs covers $m>2$. Finally, for any fixed $k\ge2$ and
$m\ge2$, embed $\rho_j$ on the first two parties (with trivial spaces on
the remaining $k-2$ parties when $k\ge3$) and tensor it with the
$k$-party GHZ state
$\ket{\psi_\epsilon}=\sqrt{1-\epsilon}\ket{0}^{\otimes k}
+\sqrt{\epsilon}\ket{1}^{\otimes k}$ ($0<\epsilon<1/2$).
Since $\pr{\psi_\epsilon}$ is pure and entangled across every
bipartition, tracing out the $\rho_j$ register rules out any
biseparable decomposition of
$\tilde\rho_{j,\epsilon}:=\rho_j\otimes\pr{\psi_\epsilon}$, so each
$\tilde\rho_{j,\epsilon}$ is genuinely $k$-party entangled. Dephasing
$\pr{\psi_\epsilon}$ in the computational basis gives
$\ER^\infty(\pr{\psi_\epsilon})\le\ER(\pr{\psi_\epsilon})\le\Hbin(\epsilon)$.
By local partial trace and subadditivity of $\ER^\infty$,
\[
 \ER^\infty(\rho_j)
 \le\ER^\infty(\tilde\rho_{j,\epsilon})
 \le\ER^\infty(\rho_j)+\Hbin(\epsilon),
 \qquad
 \ER^\infty(\tilde\rho_{j,\epsilon}\otimes\overline{\tilde\rho_{j,\epsilon}})
 \le\ER^\infty(\rho_j\otimes\overline{\rho_j})+2\Hbin(\epsilon).
\]
Appending $m-2$ copies of $\pr{\psi_\epsilon}$ for $m>2$, sending
$\epsilon\downarrow0$ and then $j\to\infty$ yields the limit $1/2$ over
genuinely $k$-party entangled marginals.
\end{proof}

\paragraph{Antisymmetric states.}\label{app:anti}
On $\alpha_{d,2}=(I-S_{AB})/[d(d-1)]$, \cref{cor:antisymmetric_multi,cor:antisymmetric}
and~\cite[Prop.~19]{ZCH10} give
\[
 E_{\mathrm{sq}}\sim\frac2d,\qquad
 B=E_I=\ER^\infty=\frac12\log\frac{2d}{d-1},\qquad \ER=\log 2 .
\]
Indeed, equation~\eqref{eq:support-state} gives $B\ge-\log\beta(P_{d,2})=E_I$
and \cref{cor:cemi-regularized} gives the reverse inequality.
Thus $E_{\mathrm{sq}}$ divided by any of the other five measures tends
to zero, while $E_I/\ER\to1/2$.

\clearpage
\begingroup
\small
\raggedright
\interlinepenalty=10000
\setlength{\bibsep}{3pt}
\renewcommand{\bibsection}{%
  \phantomsection
  \addcontentsline{toc}{section}{\refname}%
  \section*{\refname}}
\bibliographystyle{plain}
\bibliography{hsep}

@preamble{"\providecommand{\href}[2]{#2}"}

@article{Mont,
  author        = {Montanaro, Ashley},
  title         = {Weak multiplicativity for random quantum channels},
  journal       = {Commun. Math. Phys.},
  volume        = {319},
  number        = {2},
  pages         = {535--555},
  year          = {2013}
}

@article{AHW00,
  author        = {Amosov, G. G. and Holevo, A. S. and Werner, R. F.},
  title         = {On the additivity conjecture in quantum information theory},
  journal       = {Probl. Inf. Transm.},
  volume        = {36},
  number        = {4},
  pages         = {305--313},
  year          = {2000},
  note          = {Russian original, {\em Probl. Peredachi Inf.}, 36(4):25--34, 2000}
}

@misc{Hayden07,
  author        = {Hayden, Patrick},
  title         = {The maximal {$p$}-norm multiplicativity conjecture is false},
  howpublished  = {\href{https://arxiv.org/abs/0707.3291v1}{arXiv:0707.3291v1}},
  year          = {2007}
}

@article{WH02,
  author        = {Werner, R. F. and Holevo, A. S.},
  title         = {Counterexample to an additivity conjecture for output purity of quantum channels},
  journal       = {J. Math. Phys.},
  volume        = {43},
  number        = {9},
  pages         = {4353--4357},
  year          = {2002}
}

@misc{Winter07,
  author        = {Winter, Andreas},
  title         = {The maximum output {$p$}-norm of quantum channels is not multiplicative for any {$p>2$}},
  howpublished  = {\href{https://arxiv.org/abs/0707.0402v3}{arXiv:0707.0402v3}},
  year          = {2007}
}

@article{HW08,
  author        = {Hayden, Patrick and Winter, Andreas},
  title         = {Counterexamples to the maximal {$p$}-norm multiplicativity conjecture for all {$p>1$}},
  journal       = {Commun. Math. Phys.},
  volume        = {284},
  number        = {1},
  pages         = {263--280},
  year          = {2008}
}

@article{Hastings,
  author        = {Hastings, M. B.},
  title         = {Superadditivity of communication capacity using entangled inputs},
  journal       = {Nat. Phys.},
  volume        = {5},
  number        = {4},
  pages         = {255--257},
  year          = {2009}
}

@article{CN10,
  author        = {Collins, Beno{\^i}t and Nechita, Ion},
  title         = {Eigenvalue and entropy statistics for products of conjugate random quantum channels},
  journal       = {Entropy},
  volume        = {12},
  number        = {6},
  pages         = {1612--1631},
  year          = {2010}
}

@article{CFN12,
  author        = {Collins, Beno{\^i}t and Fukuda, Motohisa and Nechita, Ion},
  title         = {Towards a state minimizing the output entropy of a tensor product of random quantum channels},
  journal       = {J. Math. Phys.},
  volume        = {53},
  number        = {3},
  pages         = {032203},
  year          = {2012}
}

@article{FN14,
  author        = {Fukuda, Motohisa and Nechita, Ion},
  title         = {Asymptotically well-behaved input states do not violate additivity for conjugate pairs of random quantum channels},
  journal       = {Commun. Math. Phys.},
  volume        = {328},
  number        = {3},
  pages         = {995--1021},
  year          = {2014}
}

@article{FN18,
  author        = {Fukuda, Motohisa and Nechita, Ion},
  title         = {On the minimum output entropy of random orthogonal quantum channels},
  journal       = {IEEE Trans. Inf. Theory},
  volume        = {64},
  number        = {2},
  pages         = {1374--1384},
  year          = {2018}
}

@misc{WangDelay,
  author        = {Wang, Jinzhao},
  title         = {Arbitrarily delayed violations of additivity of classical capacity},
  howpublished  = {\href{https://hexagonmath.org/2612.01559v1}{Hexagon~preprint~2612.01559v1}},
  year          = {2026}
}

@article{Shor,
  author        = {Shor, Peter W.},
  title         = {Equivalence of additivity questions in quantum information theory},
  journal       = {Commun. Math. Phys.},
  volume        = {246},
  number        = {3},
  pages         = {453--472},
  year          = {2004}
}

@article{LW17,
  author        = {Lancien, C{\'e}cilia and Winter, Andreas},
  title         = {Flexible constrained de {Finetti} reductions and applications},
  journal       = {J. Math. Phys.},
  volume        = {58},
  number        = {9},
  pages         = {092203},
  year          = {2017}
}

@article{VW01,
  author        = {Vollbrecht, K. G. H. and Werner, R. F.},
  title         = {Entanglement measures under symmetry},
  journal       = {Phys. Rev. A},
  volume        = {64},
  number        = {6},
  pages         = {062307},
  year          = {2001}
}

@misc{Harrow13,
  author        = {Harrow, Aram W.},
  title         = {The church of the symmetric subspace},
  howpublished  = {\href{https://arxiv.org/abs/1308.6595v1}{arXiv:1308.6595v1}},
  year          = {2013}
}

@inproceedings{Gurvits03,
  author        = {Gurvits, Leonid},
  title         = {Classical deterministic complexity of {Edmonds}' problem and quantum entanglement},
  booktitle     = {Proceedings of the Thirty-Fifth Annual ACM Symposium on Theory of Computing},
  pages         = {10--19},
  publisher     = {ACM},
  year          = {2003}
}

@article{SV09,
  author        = {Sperling, J. and Vogel, W.},
  title         = {Necessary and sufficient conditions for bipartite entanglement},
  journal       = {Phys. Rev. A},
  volume        = {79},
  number        = {2},
  pages         = {022318},
  year          = {2009}
}

@article{KMY09,
  author        = {Kobayashi, Hirotada and Matsumoto, Keiji and Yamakami, Tomoyuki},
  title         = {Quantum {Merlin--Arthur} proof systems: Are multiple {Merlins} more helpful to {Arthur}?},
  journal       = {Chicago J. Theoret. Comput. Sci.},
  volume        = {2009},
  pages         = {Article~3},
  year          = {2009}
}

@article{HM,
  author        = {Harrow, Aram W. and Montanaro, Ashley},
  title         = {Testing product states, quantum {Merlin--Arthur} games and tensor optimization},
  journal       = {J. ACM},
  volume        = {60},
  number        = {1},
  pages         = {Article~3},
  year          = {2013}
}

@article{Fekete1923,
  author        = {Fekete, Michael},
  title         = {{\"U}ber die {Verteilung} der {Wurzeln} bei gewissen algebraischen {Gleichungen} mit ganzzahligen {Koeffizienten}},
  journal       = {Math. Z.},
  volume        = {17},
  number        = {1},
  pages         = {228--249},
  year          = {1923}
}

@article{Jung08,
  author        = {Jung, Eylee and Hwang, Mi-Ra and Kim, Hungsoo and Kim, Min-Soo and Park, DaeKil and Son, Jin-Woo and Tamaryan, Sayatnova},
  title         = {Reduced state uniquely defines the {Groverian} measure of the original pure state},
  journal       = {Phys. Rev. A},
  volume        = {77},
  number        = {6},
  pages         = {062317},
  year          = {2008}
}

@article{WG03,
  author        = {Wei, Tzu-Chieh and Goldbart, Paul M.},
  title         = {Geometric measure of entanglement and applications to bipartite and multipartite quantum states},
  journal       = {Phys. Rev. A},
  volume        = {68},
  number        = {4},
  pages         = {042307},
  year          = {2003}
}

@article{ZCH10,
  author        = {Zhu, Huangjun and Chen, Lin and Hayashi, Masahito},
  title         = {Additivity and non-additivity of multipartite entanglement measures},
  journal       = {New J. Phys.},
  volume        = {12},
  number        = {8},
  pages         = {083002},
  year          = {2010}
}

@article{ZCH11,
  author        = {Zhu, Huangjun and Chen, Lin and Hayashi, Masahito},
  title         = {Corrigendum: Additivity and non-additivity of multipartite entanglement measures},
  journal       = {New J. Phys.},
  volume        = {13},
  number        = {1},
  pages         = {019501},
  year          = {2011}
}

@article{Hadamard1893,
  author        = {Hadamard, Jacques},
  title         = {R{\'e}solution d'une question relative aux d{\'e}terminants},
  journal       = {Bull. Sci. Math. (2)},
  volume        = {17},
  pages         = {240--246},
  year          = {1893}
}

@article{DJ,
  author        = {Dobes, Isaac and Jing, Naihuan},
  title         = {{Cayley}'s first hyperdeterminant is an entanglement measure},
  journal       = {Phys. Scr.},
  volume        = {101},
  number        = {30},
  pages         = {305102},
  year          = {2026}
}

@article{Dobes26,
  author        = {Dobes, Isaac},
  title         = {New identity for {Cayley}'s first hyperdeterminant with applications to symmetric tensors and entanglement},
  journal       = {Electron. J. Linear Algebra},
  volume        = {42},
  pages         = {399--410},
  year          = {2026}
}

@article{Sion,
  author        = {Sion, Maurice},
  title         = {On general minimax theorems},
  journal       = {Pacific J. Math.},
  volume        = {8},
  number        = {1},
  pages         = {171--176},
  year          = {1958}
}

@article{SBW15,
  author        = {Seshadreesan, Kaushik P. and Berta, Mario and Wilde, Mark M.},
  title         = {{R\'enyi} squashed entanglement, discord, and relative entropy differences},
  journal       = {J. Phys. A: Math. Theor.},
  volume        = {48},
  number        = {39},
  pages         = {395303},
  year          = {2015}
}

@misc{GA26,
  author        = {Gao, Yuan and Adesso, Gerardo},
  title         = {Gaussian is all you need: {R\'enyi} optimizers and optical channel simulation},
  howpublished  = {\href{https://arxiv.org/abs/2611.33955v1}{arXiv:2611.33955v1}},
  year          = {2026}
}

@article{BFT,
  author        = {Berta, Mario and Fawzi, Omar and Tomamichel, Marco},
  title         = {On variational expressions for quantum relative entropies},
  journal       = {Lett. Math. Phys.},
  volume        = {107},
  number        = {12},
  pages         = {2239--2265},
  year          = {2017}
}

@article{HY25,
  author        = {Hayashi, Masahito and Yamasaki, Hayata},
  title         = {The generalized quantum {Stein}'s lemma and the second law of quantum resource theories},
  journal       = {Nat. Phys.},
  volume        = {21},
  pages         = {1988--1993},
  year          = {2025}
}

@article{Lami25,
  author        = {Lami, Ludovico},
  title         = {A solution of the generalised quantum {Stein}'s lemma},
  journal       = {IEEE Trans. Inf. Theory},
  volume        = {71},
  number        = {6},
  pages         = {4454--4484},
  year          = {2025}
}

@article{HHHO05,
  author        = {Horodecki, Karol and Horodecki, Micha{\l} and Horodecki, Pawe{\l} and Oppenheim, Jonathan},
  title         = {Secure key from bound entanglement},
  journal       = {Phys. Rev. Lett.},
  volume        = {94},
  number        = {16},
  pages         = {160502},
  year          = {2005}
}

@article{HHHO09,
  author        = {Horodecki, Karol and Horodecki, Micha{\l} and Horodecki, Pawe{\l} and Oppenheim, Jonathan},
  title         = {General paradigm for distilling classical key from quantum states},
  journal       = {IEEE Trans. Inf. Theory},
  volume        = {55},
  number        = {4},
  pages         = {1898--1929},
  year          = {2009}
}

@article{WTB,
  author        = {Wilde, Mark M. and Tomamichel, Marco and Berta, Mario},
  title         = {Converse bounds for private communication over quantum channels},
  journal       = {IEEE Trans. Inf. Theory},
  volume        = {63},
  number        = {3},
  pages         = {1792--1817},
  year          = {2017}
}

@misc{SLR26,
  author        = {Sen, Samrat and Lami, Ludovico and Rubboli, Roberto},
  title         = {The regularised relative entropy of entanglement is not additive},
  howpublished  = {\href{https://zenodo.org/records/25251362}{Zenodo, record~25251362, version~1}},
  year          = {2026}
}

@article{HHT,
  author        = {Hayden, Patrick M. and Horodecki, Micha{\l} and Terhal, Barbara M.},
  title         = {The asymptotic entanglement cost of preparing a quantum state},
  journal       = {J. Phys. A: Math. Gen.},
  volume        = {34},
  number        = {35},
  pages         = {6891--6898},
  year          = {2001}
}

@article{YHW08,
  author        = {Yang, Dong and Horodecki, Micha{\l} and Wang, Z. D.},
  title         = {An additive and operational entanglement measure: {Conditional} entanglement of mutual information},
  journal       = {Phys. Rev. Lett.},
  volume        = {101},
  number        = {14},
  pages         = {140501},
  year          = {2008}
}

@article{Beigi13,
  author        = {Beigi, Salman},
  title         = {Sandwiched {R\'enyi} divergence satisfies data processing inequality},
  journal       = {J. Math. Phys.},
  volume        = {54},
  number        = {12},
  pages         = {122202},
  year          = {2013}
}

@article{BT24,
  author        = {Berta, Mario and Tomamichel, Marco},
  title         = {Entanglement monogamy via multivariate trace inequalities},
  journal       = {Commun. Math. Phys.},
  volume        = {405},
  number        = {2},
  pages         = {29},
  year          = {2024}
}

@article{FR15,
  author        = {Fawzi, Omar and Renner, Renato},
  title         = {Quantum conditional mutual information and approximate {Markov} chains},
  journal       = {Commun. Math. Phys.},
  volume        = {340},
  number        = {2},
  pages         = {575--611},
  year          = {2015}
}

@article{Wilde15CEMI,
  author        = {Wilde, Mark M.},
  title         = {Multipartite quantum correlations and local recoverability},
  journal       = {Proc. R. Soc. A},
  volume        = {471},
  number        = {2177},
  pages         = {20140941},
  year          = {2015}
}

@article{Wilde15Recovery,
  author        = {Wilde, Mark M.},
  title         = {Recoverability in quantum information theory},
  journal       = {Proc. R. Soc. A},
  volume        = {471},
  number        = {2182},
  pages         = {20150338},
  year          = {2015}
}

@article{CW04,
  author        = {Christandl, Matthias and Winter, Andreas},
  title         = {``{Squashed} entanglement''---{An} additive entanglement measure},
  journal       = {J. Math. Phys.},
  volume        = {45},
  number        = {3},
  pages         = {829--840},
  year          = {2004}
}

@misc{QHG26,
  author        = {Qiu, Xingze and Han, Yunguang and Gu, Jinfu},
  title         = {Separating squashed entanglement from conditional entanglement of mutual information},
  howpublished  = {\href{https://arxiv.org/abs/2612.39274v1}{arXiv:2612.39274v1}},
  year          = {2026}
}

@article{CSW12,
  author        = {Christandl, Matthias and Schuch, Norbert and Winter, Andreas},
  title         = {Entanglement of the antisymmetric state},
  journal       = {Commun. Math. Phys.},
  volume        = {311},
  number        = {2},
  pages         = {397--422},
  year          = {2012}
}

@misc{Wilde26,
  author        = {Wilde, Mark M.},
  title         = {Squashed entanglement, {PPT} distillation, and the antisymmetric state},
  howpublished  = {\href{https://hexagonmath.org/2612.00097v1}{Hexagon~preprint~2612.00097v1}},
  year          = {2026}
}

@article{BCY11,
  author        = {Brand{\~a}o, Fernando G. S. L. and Christandl, Matthias and Yard, Jon},
  title         = {Faithful squashed entanglement},
  journal       = {Commun. Math. Phys.},
  volume        = {306},
  pages         = {805--830},
  year          = {2011}
}

@article{Winter16,
  author        = {Winter, Andreas},
  title         = {Tight uniform continuity bounds for quantum entropies: Conditional entropy, relative entropy distance and energy constraints},
  journal       = {Commun. Math. Phys.},
  volume        = {347},
  pages         = {291--313},
  year          = {2016}
}

@article{Lock05,
  author        = {Horodecki, Karol and Horodecki, Micha{\l} and Horodecki, Pawe{\l} and Oppenheim, Jonathan},
  title         = {Locking entanglement with a single qubit},
  journal       = {Phys. Rev. Lett.},
  volume        = {94},
  pages         = {200501},
  year          = {2005}
}

@article{CW05Lock,
  author        = {Christandl, Matthias and Winter, Andreas},
  title         = {Uncertainty, monogamy, and locking of quantum correlations},
  journal       = {IEEE Trans. Inf. Theory},
  volume        = {51},
  number        = {9},
  pages         = {3159--3165},
  year          = {2005}
}

@misc{WangCost26,
  author        = {Wang, Jinzhao},
  title         = {Entanglement cost is extensively nonadditive},
  howpublished  = {\href{https://hexagonmath.org/2612.01377v1}{Hexagon~preprint~2612.01377v1}},
  year          = {2026}
}

@misc{Nilsson26,
  author        = {Nilsson, Willy},
  title         = {Two tests at a time. {Sharp} repetition bounds for separable quantum inputs},
  howpublished  = {\href{https://certxiv.org/abs/certxiv:2612.00141v2}{certXiv:2612.00141v2}},
  year          = {2026}
}

@misc{Yang26,
  author        = {Yang, Dong},
  title         = {Conditional entanglement of mutual information is dimension-independent faithful},
  howpublished  = {\href{https://arxiv.org/abs/2612.41308v1}{arXiv:2612.41308v1}},
  year          = {2026}
}

@misc{Pir26,
  author        = {Pirandola, Stefano},
  title         = {Improved two-way capacity upper bounds for amplitude-damping channels},
  howpublished  = {\href{https://arxiv.org/abs/2611.29650v3}{arXiv:2611.29650v3}},
  year          = {2026}
}

@article{LW14,
  author        = {Li, Ke and Winter, Andreas},
  title         = {Relative entropy and squashed entanglement},
  journal       = {Commun. Math. Phys.},
  volume        = {326},
  number        = {1},
  pages         = {63--80},
  year          = {2014}
}

@article{LR24,
  author        = {Lami, Ludovico and Regula, Bartosz},
  title         = {Distillable entanglement under dually non-entangling operations},
  journal       = {Nat. Commun.},
  volume        = {15},
  pages         = {10120},
  year          = {2024}
}

@misc{YHW07,
  author        = {Yang, Dong and Horodecki, Micha{\l} and Wang, Z. D.},
  title         = {Conditional entanglement},
  howpublished  = {\href{https://arxiv.org/abs/quant-ph/0701149v3}{arXiv:quant-ph/0701149v3}},
  year          = {2007}
}

@article{Wat60,
  author        = {Watanabe, S.},
  title         = {Information theoretical analysis of multivariate correlation},
  journal       = {IBM J. Res. Dev.},
  volume        = {4},
  number        = {1},
  pages         = {66--82},
  year          = {1960}
}

@article{KW04,
  author        = {Koashi, Masato and Winter, Andreas},
  title         = {Monogamy of quantum entanglement and other correlations},
  journal       = {Phys. Rev. A},
  volume        = {69},
  number        = {2},
  pages         = {022309},
  year          = {2004}
}

@article{Lancien16,
  author        = {Lancien, C{\'e}cilia and Di Martino, Sara and Huber, Marcus and Piani, Marco and Adesso, Gerardo and Winter, Andreas},
  title         = {Should entanglement measures be monogamous or faithful?},
  journal       = {Phys. Rev. Lett.},
  volume        = {117},
  number        = {6},
  pages         = {060501},
  year          = {2016}
}

@article{VP98,
  author        = {Vedral, V. and Plenio, M. B.},
  title         = {Entanglement measures and purification procedures},
  journal       = {Phys. Rev. A},
  volume        = {57},
  number        = {3},
  pages         = {1619--1633},
  year          = {1998}
}

@article{MW05,
  author        = {Marriott, Chris and Watrous, John},
  title         = {Quantum {Arthur--Merlin} games},
  journal       = {Comput. Complex.},
  volume        = {14},
  number        = {2},
  pages         = {122--152},
  year          = {2005}
}

@misc{BGH26,
  author        = {Bostanci, John and Grewal, Sabee and Haferkamp, Jonas and Huang, Andrew and Hwang, Yeongwoo and Natarajan, Anand and Nirkhe, Chinmay},
  title         = {A quantum oracle separation between {QMA(2)} and {QMA}},
  howpublished  = {\href{https://arxiv.org/abs/2609.02865v1}{arXiv:2609.02865v1}},
  year          = {2026}
}

@misc{GMT26,
  author        = {Grewal, Sabee and Mutreja, Saachi and Tomer, Kabir},
  title         = {A classical oracle separation between {QMA} and {QMA(2)}},
  howpublished  = {\href{https://arxiv.org/abs/2610.06760v2}{arXiv:2610.06760v2}},
  year          = {2026}
}
\endgroup

\end{document}